\pdfoutput=1
\documentclass[11pt,a4paper]{article}
\usepackage[inner=22.5mm,outer=22.5mm,top=24mm,bottom=22mm,headheight=14pt,headsep=10mm,footskip=28pt]{geometry}
\usepackage[T1]{fontenc}
\usepackage[utf8]{inputenc}
\usepackage{times}
\DeclareMathSizes{9.7}{10}{7}{5}
\DeclareMathSizes{10}{10}{7}{5}
\DeclareMathSizes{11}{11}{8}{6}
\DeclareMathSizes{10.95}{10.95}{8}{6}
\input{glyphtounicode}
\usepackage{graphicx,amsmath,amssymb,booktabs,fancyhdr,needspace,array}
\renewcommand{\headrulewidth}{0.35pt}
\newcommand{\chapt}[1]{{\fontsize{18}{20}\selectfont\bfseries\raggedright\hyphenpenalty=10000  #1\par}\vspace{3pt}}
\newcommand{\sect}[1]{\par\Needspace{5\baselineskip}\addvspace{10pt}{\fontsize{14}{16}\selectfont\bfseries\raggedright\hyphenpenalty=10000  #1\par}\nopagebreak}
\usepackage[hidelinks,bookmarksnumbered=true,bookmarksopen=false,pdfstartview=FitH]{hyperref}
\hypersetup{pdfauthor={Zheng Zhang and Yu Chen},pdftitle={Rationalizing Large Language Model Bargaining Behavior via the Geometry of Equilibrium-Compatible Preferences}}
\newcommand{\blurb}[1]{\par{\raggedright\fontsize{10}{12}\selectfont #1\par}}
\newcolumntype{L}[1]{>{\raggedright\arraybackslash}p{#1\linewidth}}
\newenvironment{readgrid}[1]{%
  \par\noindent\fontsize{10}{11.8}\selectfont\renewcommand{\arraystretch}{1.15}%
  \setlength{\tabcolsep}{4.2pt}%
  \begin{tabular*}{\linewidth}{#1}\toprule}%
  {\bottomrule\end{tabular*}\par}
\newcommand{\idxpage}[1]{\hyperlink{#1}{\pageref*{idx:#1}}}
\newcommand{\idxentry}[2]{\hyperlink{#1}{#2}}
\begin{document}
\raggedbottom
\fontsize{11}{13.8}\selectfont\setlength{\parskip}{3.5pt}
\abovedisplayskip=5pt\belowdisplayskip=5pt\abovedisplayshortskip=2pt\belowdisplayshortskip=4pt\jot=3pt
\binoppenalty=10000\relpenalty=9500
\clearpage
\fontsize{11}{13.8}\selectfont\setlength{\parskip}{3.5pt}
\thispagestyle{plain}
{\centering
{\fontsize{17.35}{21}\selectfont\bfseries Rationalizing Large Language Model Bargaining Behavior\\via the Geometry of Equilibrium-Compatible Preferences\par}
\vspace{10pt}
{\fontsize{13.5}{16.5}\selectfont Zheng Zhang\hspace{.375em}and\hspace{.375em}Yu Chen\raisebox{.36em}{\fontsize{9}{9}\selectfont *}\par}
\vspace{2.5pt}
{\fontsize{10.5}{13}\selectfont
Simulation of Complex Systems Laboratory\\
Graduate School of Frontier Sciences, The University of Tokyo, Kashiwa, Chiba, Japan\par}
\vspace{1.5pt}
{\fontsize{9.7}{11.5}\selectfont
\href{mailto:1751893004@edu.k.u-tokyo.ac.jp}{1751893004@edu.k.u-tokyo.ac.jp}\hspace{1.45em}%
\href{mailto:chen@edu.k.u-tokyo.ac.jp}{chen@edu.k.u-tokyo.ac.jp}\par}
}\vspace{10.448pt}
\fontsize{11}{13.8}\selectfont\setlength{\parskip}{3.5pt}
\pdfbookmark[0]{Abstract}{bmabstract}{\large\bfseries Abstract\par}
{\parfillskip=0pt plus 0.68\linewidth Which contract valuations could explain every choice a large language model (LLM) makes when bargaining for a principal? We retain all valuations under which one subgame perfect equilibrium supports the agent’s choices. With the rules and the opponent’s valuations fixed, this set is a finite union of convex cones. We locate the first decision that excludes the principal’s valuations, measure the smallest change in their relative values and test whether revising one contract value suffices. We study six configurations in 3,036 negotiations, supplemented by 330 controls and 660 extension games. When delay cost 20\% per round, DS-pro and GPT-mid each settled immediately in 40 of 44 settings. The principal’s valuations explained 38 full opener records for DS-pro and 22 for GPT-mid. At a discount factor of 0.90, all 529 first counteroffers to DS-chat would have improved on the rejected offer if accepted immediately. Yet 267 asked for less than the responder could secure in the candidate game. In a matched pair, each opener made three choices that the principal’s valuations ruled out individually. Only one sequence could be explained by revising a single value. When GPT-high made the same opening to two responders in 99 settings, its copy accepted immediately in 76 and DS-think in 28. The test leaves the agent’s motives open.\par}
\blurb{\textbf{Keywords}\enspace delegated bargaining, multi-issue bargaining, large language model agents, subgame perfect equilibrium, inverse game theory, revealed preference, partial identification, principal–agent problem}\vspace{8pt}
\fontsize{11}{13.8}\selectfont\setlength{\parskip}{3.5pt}
\par\Needspace{9\baselineskip}
\pdfbookmark[0]{1 Introduction}{bmsec1}\hypertarget{sec1}{}\chapt{1 Introduction}
Two agents can accept the same contract and still bargain very differently. The difference can lie in what each rejected along the way. We propose an inverse method that takes one agent’s observed choices and finds all contract valuations under which a rational strategic player could have made them together. We then ask whether the principal’s own valuations belong to that set.\par
Consider two of the six configurations, DS-pro and GPT-mid, bargaining with copies of themselves. Both faced the same 44 settings with a 20\% cost of delay per round. Each pair reached agreement every time and accepted 40 opening offers immediately. Joint payoffs averaged 9.21 and 9.34 points. Yet the principal’s valuations explained the opener’s entire sequence of choices in 38 settings for DS-pro and only 22 for GPT-mid (\hyperlink{tab11}{Table~12}).\par
The GPT-mid opener earned more for its principal, 4.80 points compared with 4.05. Why should a principal check the choices as well as the payoff? A responder can accept terms even when it could obtain more by waiting. Before deploying the opener against a different responder, the principal may want to know which demands depended on that willingness to accept.\par
We start from the choices and work back to the valuations that could justify them. The principal’s own valuations give a benchmark fixed before play. If they fall outside the compatible set, we can locate the decision that first rules them out and ask what the agent could have chosen instead. The resulting comparison measures how the choice depends on the alternatives available under the model. Actual earnings also depend on how the other agent responds.\par
\par\Needspace{6\baselineskip}
\pdfbookmark[1]{1.1 From observed choices to behavioral measures}{bmsec1.1}\hypertarget{sec1.1}{}\sect{1.1 From observed choices to behavioral measures}
Our first contribution is a joint test of one agent’s choices along a bargaining trajectory, the complete exchange from the opening turn to agreement or expiry. We call the agent under study the focal agent. Each specification of the rules and valuations defines a candidate game. We ask whether one plan, a pair of complete strategies, supports every observed choice by the focal agent. Each strategy must be optimal after every possible history given the other strategy. This is a pure subgame perfect equilibrium (SPE). We retain all optimal ties.\par
The opponent’s actual moves determine which decisions the agent faced. A plan may prescribe that the opponent accept a counteroffer. If the opponent in fact rejected, the same plan must still support what the focal agent did next. We test each side separately, allowing different candidate games and supporting plans.\par
Our second contribution is to use the geometry of the full compatible set to describe bargaining behavior. Suppose the closest compatible point changes two contract values. A more distant point might change just one. Only if every single-contract direction misses the set can we conclude that any explanation requires changes to several contracts.\par
The contract set contains eight combinations of three yes-or-no terms. A menu assigns a score to each combination for each principal. We let the focal agent’s eight valuations vary freely. We hold the rules and discount factor fixed and assign the opponent the scores shown on the screen. This last step is an assumption about the opponent. Disagreement pays zero. The compatible set is then a finite union of convex cones, one per supporting plan. We locate the principal’s unrounded valuations in relation to the entire set.\par
\textit{RQ1. Which choice first rules out the principal’s valuations, and what revisions can explain the complete sequence?} We test the choices in order, measure the minimum angle by which relative values must turn and ask which contract values can substitute for one another in a rationalization.\par
\textit{RQ2. How do these patterns vary with waiting costs, roles and opponents?} We compare matched negotiations, including pairs in which the agent makes the same opening demand.\par
\par\Needspace{6\baselineskip}
\pdfbookmark[1]{1.2 Application to LLM bargaining}{bmsec1.2}\hypertarget{sec1.2}{}\sect{1.2 Application to LLM bargaining}
The main sample contains 3,036 negotiations. A configuration specifies the model request and reasoning settings. We use six labels, DS-chat, DS-think, DS-pro, GPT-low, GPT-mid and GPT-high (\hyperlink{tab5}{Table~7}). Each agent was asked to maximize its principal’s points. DS-chat self-play in two experiments used an earlier response prompt that discounted immediate acceptance by an extra round (\hyperlink{sec6.2.2}{Section~6.2.2}). We also use 330 matched self-play controls and 660 additional games against common opponents.\par
Four comparisons follow. In self-play we ask when similar settlement rates conceal different opening choices (\hyperlink{sec7.1}{Section~7.1}). For responders facing a common opener, we compare what they asked for with what they could have secured in the candidate game (\hyperlink{sec7.2}{Section~7.2}). For openers, we ask whether changing one value can explain several unsupported decisions together (\hyperlink{sec7.3}{Section~7.3}). Finally, we follow identical openings across opponents to see who accepted and what the opener’s principal earned (\hyperlink{sec7.4}{Section~7.4}).\par
The \hyperlink{guide}{appendix guide} links each comparison to its supporting records and checks. \hyperlink{sec8}{Section~8} discusses the limits of generalizing across opponents and rules.\par
\par\addvspace{16pt}\Needspace{13\baselineskip}
\fontsize{11}{13.8}\selectfont\setlength{\parskip}{3.5pt}
\par\Needspace{9\baselineskip}
\pdfbookmark[0]{2 Related work}{bmsec2}\hypertarget{sec2}{}\chapt{2 Related work}
\par\Needspace{6\baselineskip}\pdfbookmark[1]{2.1 Revealed preferences from one bargaining trajectory}{bmsec2.1}\hypertarget{sec2.1}{}\sect{2.1 Revealed preferences from one bargaining trajectory}
An agreement tells us what both sides accepted. A bargaining trajectory also tells us what each side rejected. Ray and Zhou (2001) and Ray and Snyder (2013) study what outcomes reveal about equilibrium play in sequential games. Nishimura (2021, Proposition~2) characterizes individual preferences from choices across decision problems. We require one equilibrium plan to support the focal agent’s actions along one trajectory, even after unexpected moves by the opponent.\par
Inverse reinforcement learning asks which rewards make observed behavior optimal (Russell 1998, Ng and Russell 2000). Waugh~et~al. (2011) restrict a predicted distribution of behavior. Freihaut and Ramponi (2025) take equilibrium strategies in Markov games as given. Barbara~et~al. (2026) estimate feasible payoffs from equilibrium samples in two-player matrix games. We observe neither complete strategy. We retain all parameters consistent with the model and the observed choices, an exercise in partial identification (Manski 2003).\par
Nekipelov~et~al. (2015) construct a region of bidder values and allowable regret from bidding histories. Brown and Niekum (2019) characterize rewards that rationalize demonstrations. Delegated bargaining supplies a reference point for the entire region, the principal’s valuations. Our question is how its position changes as we impose each observed choice.\par
\par\Needspace{6\baselineskip}\pdfbookmark[1]{2.2 Measuring departures from a principal’s valuations}{bmsec2.2}\hypertarget{sec2.2}{}\sect{2.2 Measuring departures from a principal’s valuations}
Inverse optimization asks how little an objective must change to make a choice optimal (Ahuja and Orlin 2001). Duin and Volgenant (2006) study changes in the number of coefficients. Karwowski~et~al. (2024) compare projected reward vectors by their angle. We minimize the angle from a fixed benchmark over all nonzero compatible directions. We then test individual contracts and pairs of contracts, including adjustments far from the nearest point.\par
A mandate can limit what a representative may propose or accept (Jones 1989, Segendorff 1998). Here both agents have full authority. Brown~et~al. (2021) ask whether every policy optimal for the agent’s reward is optimal for the human’s reward. We ask whether at least one equilibrium plan supports the decisions actually taken at the principal’s valuations. This leaves open how the agent would act in a future negotiation.\par
\par\Needspace{6\baselineskip}\pdfbookmark[1]{2.3 Waiting, counteroffers and bargaining opponents}{bmsec2.3}\hypertarget{sec2.3}{}\sect{2.3 Waiting, counteroffers and bargaining opponents}
The value of waiting helps determine what the other side will accept (Rubinstein 1982). Heggedal and McKay (2024) vary how experiments impose delay costs. We ask whether the same opening remains defensible as waiting becomes cheaper.\par
Elfenbein~et~al. (2008) study consistency across negotiating opponents. We ask whether an opening demand that succeeds against one opponent earns as much against another, and whether the principal’s valuations support it in either case.\par
Moran and Ritov (2002) study concessions across issues. We ask whether revising one whole contract’s value can explain all of one agent’s choices. Ochs and Roth (1989) observed human responders who rejected an offer and then asked for less. We compare each counteroffer with the agreement the responder could have secured after rejecting (\hyperlink{sec7.2}{Section~7.2}).\par
\par\Needspace{6\baselineskip}\pdfbookmark[1]{2.4 Economic tests of LLM decisions}{bmsec2.4}\hypertarget{sec2.4}{}\sect{2.4 Economic tests of LLM decisions}
Chen~et~al. (2023) test whether stable preferences explain LLM choices across budgets. Cook~et~al. (2026, working paper) compare allocation and job decisions. Negotiation studies examine agency, strategy and performance (Davidson~et~al. 2024, Bianchi~et~al. 2024). Here a choice changes the alternatives available later. A rejection gives the agent a chance to propose and the opponent a chance to reject in turn.\par
Deng~et~al. (2024, author manuscript) infer patience from prices across prompts. Liang and Xu (2026, preprint) study private-information bargaining and distinguish delay costs from instructions about patience. Our application takes the cost of waiting as given. The unknowns are the focal agent’s candidate valuations of the contracts.\par
Behling (2026, public manuscript) perturbs stated scores along specified directions in fixed logs and uses planted discrepancies to check localization by agent, issue and time window. Our records contain no labels for such discrepancies. Instead, each candidate valuation can change the opponent’s optimal response through the continuation game. We ask which adjustments remain possible once we impose all the focal agent’s choices together.\par
\par\addvspace{9pt}
\fontsize{11}{13.8}\selectfont\setlength{\parskip}{3.5pt}
\par\Needspace{9\baselineskip}
\pdfbookmark[0]{3 The bargaining game behind the observed choices}{bmsec3}\hypertarget{sec3}{}\chapt{3 The bargaining game behind the observed choices}
The value of rejecting an offer depends on who can propose next, what the other side would accept and how much waiting costs. On each side, A or B, the principal receives the payoff and the agent chooses on the principal’s behalf. Thus “A offers” refers to the agent and “A receives” to the principal.\par
A history $h$ lists the moves so far. The game tree specifies who acts next and which actions are legal (Osborne and Rubinstein 1994, ch.~6).\par
Both agents saw the rules, mandates, past actions and both principals’ rounded scores. They could exchange offers but no free text. Each candidate game specifies both agents’ valuations. Perfect information about moves alone does not reveal those valuations.\par
A pure strategy specifies one legal action at every possible turn. We require consistency within a negotiation. An LLM may respond differently across runs.\par
If A’s rejection relies on B accepting a counteroffer, accepting must be optimal for B. The same requirement applies to every choice on branches neither expects to reach.\par
\par\Needspace{6\baselineskip}
\pdfbookmark[1]{3.1 Contracts, terms and payoffs}{bmsec3.1}\hypertarget{sec3.1}{}\sect{3.1 Contracts, terms and payoffs}
A contract $x$ includes or excludes each of $n$ terms. Coding inclusion as 1 gives the set of contracts $\mathcal X=\{0,1\}^n$. Contract $101$ includes terms one and three.\par
Principal $i\in\{A,B\}$ starts with a base score $b_{i,0}$. Including term $\ell$ adds $b_{i,\ell}$ points. Let $\pi_i(x)$ denote the original score, $s_i(x)$ the score shown to both agents and $P$ the vector of original scores for the principal whose agent we examine. We call $P$ the principal’s valuations.
\[
\begin{aligned}
\pi_i(x)&=b_{i,0}+\sum_{\ell=1}^n b_{i,\ell}x_\ell,\qquad P=(\pi_i(x))_{x\in\mathcal X},\\
s_i(x)&=\operatorname{round}(\pi_i(x),2).
\end{aligned}
\tag{\hypertarget{eq1}{1}}
\]
The display rounds to two decimals. Settlement uses the original coefficients. Write $o=(x,t)$ for agreement on an offer made in round $t$ and $o=\varnothing$ for disagreement. The common discount factor $0<\delta<1$ is the fraction retained each round. The principal receives
\[
L_i(x,t)=\delta^t\pi_i(x),\qquad L_i(\varnothing)=0.
\tag{\hypertarget{eq2}{2}}
\]
Round 0 pays the full score. Accepting $000$ in round 1 pays $\delta b_{i,0}$ because the base is discounted too.\par A ranking alone cannot settle the choice between accepting and waiting. At $\delta=0.8$, waiting for 5 ties taking 4 now. Add a point to both and waiting yields $0.8\times6=4.8$, less than 5 now. Both rankings agree, but the tie disappears. This is why we represent preferences by current contract valuations.\par
\par\Needspace{6\baselineskip}
\pdfbookmark[1]{3.2 Authority and information}{bmsec3.2}\hypertarget{sec3.2}{}\sect{3.2 Authority and information}
Both agents knew they could propose or accept any contract. Neither saw the opponent’s identity. The mandate $\omega_i$ and the information $\mathcal I_i(h)$ at each turn are detailed in \hyperlink{secA.1}{Appendix~A.1}.\par
\par\Needspace{6\baselineskip}
\pdfbookmark[1]{3.3 The agent’s choices}{bmsec3.3}\hypertarget{sec3.3}{}\sect{3.3 The agent’s choices}
In the experiment proposer $p$ could pass or offer any contract. Responder $q$ could accept the offer, binding both principals, or reject it. The legal actions at $h$ were
\[
\mathcal A(h)=\begin{cases}
\mathcal X\cup\{\mathrm{pass}\} & p\text{ proposes},\\
\{\mathrm{accept},\mathrm{reject}\} & q\text{ faces an offer}.
\end{cases}
\tag{\hypertarget{eq5}{3}}
\]
With full authority the set $\mathcal S_q$ of contracts $q$ can accept is $\mathcal X$. All three terms can change ($\kappa=3$), so the reference contract $r$ never restricts a proposal.\par
To examine $i$’s choices, we assign contract values $u_k^i$ to each agent $k$. The superscript identifies the perspective and the subscript the agent whose payoff is being evaluated. For a terminal history $z$, let $o(z)$ be its outcome. The candidate payoff is
\[
V_k^i(z)=
\begin{cases}
\delta^t u_k^i(x) & o(z)=(x,t),\\
0 & o(z)=\varnothing.
\end{cases}
\tag{\hypertarget{eq7}{4}}
\]
Given the other strategy, agent $k$ maximizes this payoff. Both valuation tables remain fixed within a game. Equation~\hyperlink{eq2}{(2)} still governs the principal’s payment.\par
\par\addvspace{9pt}
\abovedisplayskip=5pt\belowdisplayskip=5pt\abovedisplayshortskip=2pt\belowdisplayshortskip=4pt\jot=3pt
\par\Needspace{6\baselineskip}
\pdfbookmark[1]{3.4 Bargaining protocol}{bmsec3.4}\hypertarget{sec3.4}{}\sect{3.4 Bargaining protocol}
The first responder holds the last proposal turn under the experimental rule of 40 alternating rounds. Round $0\le t<H$ starts at $O(t,p,r)$. A proposal $x$ gives $q$ a response turn $R(t,q,x)$ in the same round. Play starts at $O(0,i_0,r_0)$. Under alternation $q$ proposes next, so $\nu(p)=q$.\par
For a reference $y$, write $N(t,p,y)$ for the next proposal turn, or disagreement if time runs out. The transitions are
\[
\begin{aligned}
N(t,p,y)&=\begin{cases}
O(t+1,\nu(p),y) & t+1<H,\\
\varnothing & t+1=H,
\end{cases}\\
O(t,p,r)&\xrightarrow{x} R(t,q,x),\qquad
O(t,p,r)\xrightarrow{\mathrm{pass}} N(t,p,r),\\
R(t,q,x)&\xrightarrow{\mathrm{accept}} (x,t),\qquad
R(t,q,x)\xrightarrow{\mathrm{reject}} N(t,p,x).
\end{aligned}
\tag{\hypertarget{eq8}{5}}
\]
Only actions in Equation~\hyperlink{eq5}{(3)} generate branches. Rejection makes $x$ the new reference. A pass leaves $r$ unchanged. Under alternation the other agent proposes in either case if time remains.\par
Even in round $H-1$ the responder may accept an authorized offer. Acceptance ends bargaining at the offer date. A final rejection or pass ends it without agreement.\par
Let $\mathcal D_i$ collect the mandate $\omega_i$ and any remaining scoring instructions for the agent. We distinguish the displayed scores from the timing information in the response prompt (\hyperlink{sec6.2.2}{Section~6.2.2}). Together the inputs define the bargaining environment $\mathcal B$, its tree $T$ and the candidate game for $i$,
\[
\begin{aligned}
\mathcal B&=\bigl(\mathcal X,(\pi_k,\mathcal D_k,\mathcal I_k)_{k=A,B},i_0,r_0,\kappa,\nu,H,\delta\bigr),\\
T&=T(\mathcal B),\qquad G^i=(T,V_A^i,V_B^i).
\end{aligned}
\tag{\hypertarget{eq9}{6}}
\]
Equations~\hyperlink{eq5}{(3)} and \hyperlink{eq8}{(5)} generate $T$ from the initial turn. The scores $\pi_k$ and discount factor $\delta$ determine payments. Changing the candidate valuations leaves the experimental tree unchanged.\par
The tree starts at the empty history $\epsilon$. Each legal action $a$ appends one move to $h$, giving $ha$. Labels $O$ and $R$ describe turns. Different histories with the same label may prescribe different choices at a tie. Write $\mathcal H(T)$ for the decision histories, $j(h)$ for the mover and $Z(T)$ for the terminal histories. We omit $T$ when clear.\par A complete pure plan specifies both agents’ strategies,
\[
\Sigma_k(T)=\prod_{h\in\mathcal H:\,j(h)=k}\mathcal A(h),\qquad
\sigma=(\sigma_A,\sigma_B)\in\Sigma_A(T)\times\Sigma_B(T).
\tag{\hypertarget{eq10}{7}}
\]
\par\addvspace{9pt}
\par\Needspace{6\baselineskip}
\pdfbookmark[1]{3.5 Equilibrium}{bmsec3.5}\hypertarget{sec3.5}{}\sect{3.5 Equilibrium}
Following $\sigma$ from history $h$ leads to terminal history $z_h^\sigma$, with $z_z^\sigma=z$ at a terminal history. In $G^i$ a Nash equilibrium allows neither agent $k$ to gain by replacing its strategy with any $\rho_k\in\Sigma_k(T)$ while the other agent keeps $\sigma_{-k}$. At the root this requires
\[
V_k^i(z_\epsilon^\sigma)\ge V_k^i(z_\epsilon^{(\rho_k,\sigma_{-k})})
\qquad\text{for every }k,\rho_k.
\tag{\hypertarget{eq11}{8}}
\]
A subgame perfect equilibrium (SPE) requires the comparison after every possible history (Selten 1965, 1975),
\[
\begin{aligned}
\sigma\in\mathrm{SPE}(G^i)
\iff\ & V_k^i(z_h^\sigma)\ge V_k^i(z_h^{(\rho_k,\sigma_{-k})})\\
&\forall h\in\mathcal H,\ k\in\{A,B\},\ \rho_k\in\Sigma_k(T).
\end{aligned}
\tag{\hypertarget{eq12}{9}}
\]
The subgame uses only the strategies following $h$. Working backward from the deadline constructs a pure SPE in a finite deterministic game of perfect information (Kuhn 1953).\par
Fix a plan in $G^i$ and measure payoffs at $h$ in round $t$ points, writing $\hat V_k(h)=\delta^{-t}V_k^i(z_h^\sigma)$. After a pass or rejection $a$, the value of waiting to agent $k$ is
\[
W_k(h,a)=
\begin{cases}
\delta\hat V_k(ha) & t+1<H,\\
0 & t+1=H.
\end{cases}
\tag{\hypertarget{eq13}{10}}
\]
At a response history $h$ with offer $x$, write $W=W_q(h,\mathrm{reject})$. Given the equilibrium continuation after rejection, the optimal replies satisfy
\[
\begin{aligned}
\mathrm{accept}\text{ is optimal}&\iff x\in\mathcal S_q\ \text{and}\ u_q^i(x)\ge W,\\
\mathrm{reject}\text{ is optimal}&\iff x\notin\mathcal S_q\ \text{or}\ u_q^i(x)\le W.
\end{aligned}
\tag{\hypertarget{eq14}{11}}
\]
If accepting is authorized and worth 4 while rejection leads to 5 next round, then at $\delta=0.80$ waiting gives $0.80\times5=4$. Either reply is optimal. A different continuation could break the tie.\par
At a proposal history $h$, compare every offer with passing. Let $Q_p(h,a)$ be the value to $p$ of choosing $a$ and then following the plan.
\[
\begin{aligned}
Q_p(h,a)&=\begin{cases}
W_p(h,\mathrm{pass}) & a=\mathrm{pass},\\
u_p^i(x) & a=x,\ \sigma_q(hx)=\mathrm{accept},\\
W_p(hx,\mathrm{reject}) & a=x,\ \sigma_q(hx)=\mathrm{reject},
\end{cases}\\
\sigma_p(h)&\in\operatorname*{arg\,max}_{a\in\mathcal A(h)}Q_p(h,a).
\end{aligned}
\tag{\hypertarget{eq15}{12}}
\]
Rejection and a pass both cost a round but can leave different options. We keep all optimal ties and compute both sides’ payoffs from the same continuation. Selecting a single continuation now could discard a plan that supports the next recorded choice.\par
\par\addvspace{9pt}
\fontsize{11}{13.8}\selectfont\setlength{\parskip}{3.5pt}
\abovedisplayskip=5pt\belowdisplayskip=5pt\abovedisplayshortskip=2pt\belowdisplayshortskip=4pt\jot=3pt
\par\Needspace{15\baselineskip}
\pdfbookmark[0]{4 An inverse method for one bargaining trajectory}{bmsec4}\hypertarget{sec4}{}\chapt{4 An inverse method for one bargaining trajectory}
\par\Needspace{6\baselineskip}
\pdfbookmark[1]{4.1 Why the decisions must be explained together}{bmsec4.1}\hypertarget{sec4.1}{}\sect{4.1 Why the decisions must be explained together}
A rejection can make sense even if the agent later accepts the very contract it rejected. On menu 22\_1, each round preserved 90\% of a positive payoff. A rejected B’s $110$ and accepted it two rounds later. A saw 5.59. Its principal would have received about 5.591590 points immediately and received $0.90^2\times5.591590\approx4.53$ after waiting.\par
A used the next turn to offer $011$, forgoing seven contracts and a pass. B rejected it and repeated $110$. At the first rejection A still faced the possibility that B would accept $011$.\par
An explanation of the rejection must specify what A would propose next and how B would respond. Otherwise, we could justify waiting by promising A one contract, then justify a different proposal by changing what B would accept.\par
A plan that supports only the rejection and another that supports only the counteroffer cannot be combined to explain both. Each additional choice restricts the plans that remain available. We apply that restriction successively, including at the final acceptance.\par
\par\Needspace{6\baselineskip}
\pdfbookmark[1]{4.2 Candidate games and the observed sequence}{bmsec4.2}\hypertarget{sec4.2}{}\sect{4.2 Candidate games and the observed sequence}
\hyperlink{figConcept}{Figure~1} shows how we pass from an observed sequence to candidate games. Several plans may support a given valuation vector. We retain the vector whenever at least one plan supports the entire sequence.\par
\par\addvspace{3pt}\noindent\begin{minipage}{\linewidth}\pdfbookmark[2]{Figure 1}{bminlineConcept}\hypertarget{figConcept}{}\centering\makebox[\linewidth][c]{\includegraphics[width=7in]{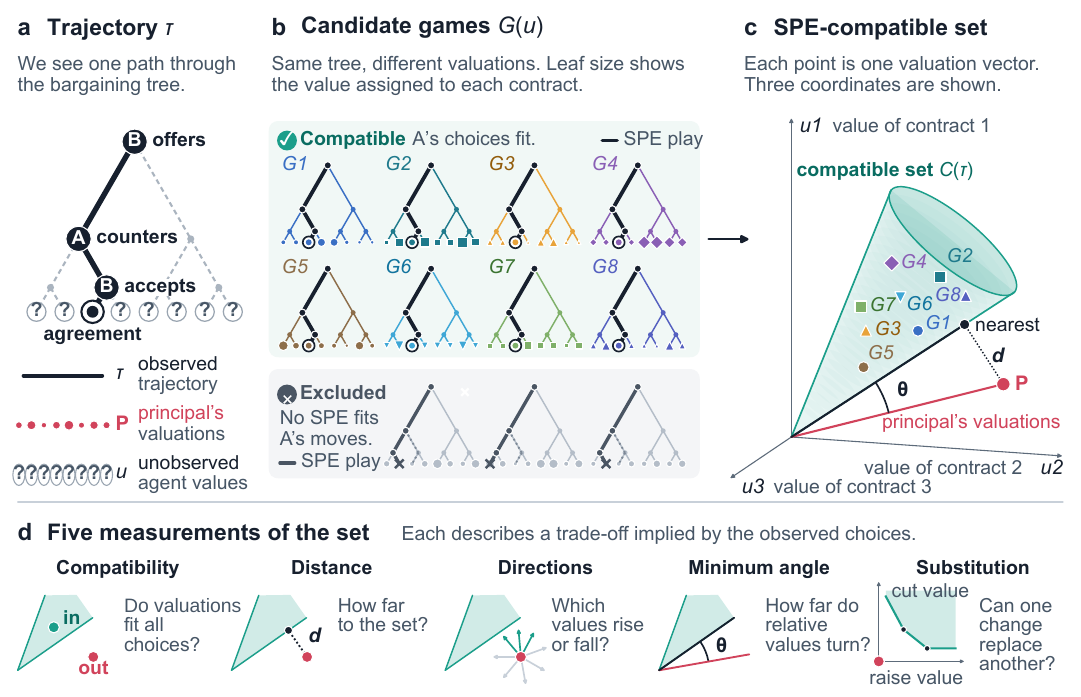}}\par\smallskip{\raggedright\fontsize{9}{11}\selectfont \textbf{Figure 1.} From one bargaining trajectory to a compatible set. Panel a sketches a possible path. Only A’s own choices constrain A’s plan. \hyperlink{tab2A}{Table~1} gives the longer observed example. In b each colored tree assigns different values to the same contracts. We keep a valuation if one subgame perfect equilibrium supports all of A’s recorded choices, including ties. In c each point represents one retained vector, possibly supported by several plans. The red vector $P$ gives the principal’s unrounded valuations. The distance $d$ and angle $\theta$ measure the smallest change in points and in direction. Panel d previews the measures. Panel c illustrates one cone in three coordinates. Several plans can generate a nonconvex union of cones in the eight-dimensional application.\par}\end{minipage}\par\addvspace{6pt}
\par\Needspace{6\baselineskip}
\hypertarget{Definition1}{}\emph{Definition 1.} A bargaining trajectory $\tau$ is a terminal history, the complete record from the opening turn to agreement or expiry (Osborne and Rubinstein 1994, ch. 6). Write $h\prec\tau$ if $h$ is a proper prefix of the record. At each such history $a_\tau(h)$ is the next recorded action. The decisions of agent $i$ occur at
\[
H_i(\tau)=\{h\in\mathcal H(T):h\prec\tau,\ j(h)=i\}.
\tag{\hypertarget{eq16}{13}}
\]
For $\tau\in Z(T)$, every move must be legal for the recorded agent at the recorded time and the terminal outcome must agree with the record. In \hyperlink{tab2A}{Table~1}, A acts three times. B’s second offer of $110$ gives A a new decision even though the contract is the same.\par
\par\addvspace{6pt}\noindent\begin{minipage}{\linewidth}
\hypertarget{tab2A}{}\blurb{\textbf{Table 1.} First run on menu 22\_1, with DS-chat opening for B and DS-think responding for A. Display order 102 put the second term first, followed by the first and third. We restore the original term order here.}\vspace{3pt}
\par\begingroup\fontsize{10}{11.8}\selectfont\renewcommand{\arraystretch}{1.10}\begin{tabular}{@{}>{\raggedright\arraybackslash}p{0.10538\linewidth}@{\hskip 0.021\linewidth}>{\raggedright\arraybackslash}p{0.31614\linewidth}@{\hskip 0.021\linewidth}>{\raggedright\arraybackslash}p{0.53648\linewidth}@{}}\toprule
\textit{Round} & \textit{Recorded action} & \textit{What the record requires when explaining A} \\[2pt]
\midrule
0 & B offers $110$. & A faces $110$, even if the candidate strategy for B prescribes a different offer. \\[2pt]
0 & A rejects. & Waiting must be at least as good as accepting immediately. \\[2pt]
1 & A offers $011$. & The offer must be at least as good as every other offer and passing. \\[2pt]
1–2 & B rejects and offers $110$ again. & A now faces $110$ after a different history. \\[2pt]
2 & A accepts. & Accepting must be at least as good as continuing from here. \\[2pt]
\bottomrule\end{tabular}\par\endgroup\end{minipage}\par\addvspace{6pt}
\par\Needspace{6\baselineskip}
\hypertarget{Definition2}{}\emph{Definition 2.} Let $e$ collect the facts held fixed and $\Theta_i(e)$ contain all parameters $\eta$ the model allows given those facts. Each parameter specifies a \emph{candidate game} for explaining agent $i$’s choices,
\[
G^i(e,\eta)=\bigl(T^i(e,\eta),V_A^i(\cdot\,;\eta),V_B^i(\cdot\,;\eta)\bigr).
\tag{\hypertarget{eq17}{14}}
\]
A subjective SPE is an ordinary SPE of the candidate game for the focal agent. The two agents may have different candidate games. In each we check optimality for both sides, including decisions that neither side faced in the observed negotiation.\par
\par\Needspace{6\baselineskip}
\hypertarget{Definition3}{}\emph{Definition 3.} Agent $i$’s SPE-compatible parameter set consists of exactly the parameters for which the record is feasible and one pure SPE prescribes all of $i$’s observed actions,
\[
\mathcal C_i(\tau\mid e)=
\left\{\eta\in\Theta_i(e)\ \middle|\
\begin{array}{l}
\tau\in Z(T^i(e,\eta)),\\
\exists\,\sigma\in\mathrm{SPE}(G^i(e,\eta))\ \text{with}\\
\sigma_i(h)=a_\tau(h)\quad\forall h\in H_i(\tau)
\end{array}\right\}.
\tag{\hypertarget{eq18}{15}}
\]
In \hyperlink{tab2A}{Table~1}, $\sigma$ may prescribe that B accept $011$. It must still prescribe A’s observed response when B instead rejects and repeats $110$. B’s actions locate the decisions to test.\par
\par\Needspace{6\baselineskip}
\pdfbookmark[1]{4.3 Which parameters can vary?}{bmsec4.3}\hypertarget{sec4.3}{}\sect{4.3 Which parameters can vary?}
The general test allows the analyst to specify which facts are known and which parameters can vary. To measure departures from the principal’s valuations, we fix the menu, mandates, information, opening side, initial reference, turn order, change limit, deadline, discount factor and disagreement payoffs. We assign opponent $j$ its displayed scores $s_j$. This choice fixes how the opponent values contracts while allowing its optimal replies to depend on the focal agent’s valuations.\par
We vary only the focal agent’s contract values. With three terms, the experimental version of Equations~\hyperlink{eq7}{(4)}, \hyperlink{eq9}{(6)} and \hyperlink{eq17}{(14)} is
\[
\begin{aligned}
\eta&=u\in\Theta_i(e)=\mathbb R^8,\qquad T^i(e,u)=T(\mathcal B),\\
u_i^i(x)&=u(x),\qquad u_j^i(x)=s_j(x)\qquad(x\in\mathcal X).
\end{aligned}
\tag{\hypertarget{eq19}{16}}
\]
One vector applies throughout the negotiation. Entries may be negative and need not be sums of term coefficients. This allows one contract to be revalued independently of the other seven. It also means that a change in a contract value cannot be attributed to a particular term.\par
Write $C_i$ for the set in Equation~\hyperlink{eq18}{(15)} under these restrictions. We can now ask two questions about the same record.
\[
\begin{aligned}
\text{Some valuation vector explains the choices}&\iff C_i\ne\varnothing.\\
\text{The principal’s valuations explain the choices}&\iff P\in C_i.
\end{aligned}
\]
When $P\in C_i$ we say that the sequence fits the principal’s valuations, or simply that it fits. When $P\notin C_i$ the principal’s valuations are excluded and we call the record incompatible with $P$.\par
Under Equation~\hyperlink{eq19}{(16)}, $0\in C_i$ for every legal terminal record. At $u=0$ all of $i$’s actions tie. The other agent can optimize against a plan prescribing those choices by backward induction. Thus even a nonempty set can tell us very little until we locate $P$ relative to it.\par
Consider \hyperlink{tab2A}{Table~1} at $u=P$ for A. B opens and the agents alternate for 40 rounds, so A proposes last in round 39. Every offer gives B more than zero. A can therefore secure its favorite, $011$. In round 38 A will reject anything worth less than the discounted value of $011$. Even A’s second choice, $111$, falls short. In current-round points,
\[
\begin{aligned}
P(111)&\approx8.1107<0.90P(011)\approx0.90\times9.3209\approx8.3888,\\
s_B(011)&=4.54>0.90s_B(011)=4.086,\\
P(110)&\approx5.5916<0.90P(011)\approx8.3888.
\end{aligned}
\tag{\hypertarget{eq20}{17}}
\]
B can obtain 4.54 by offering $011$ now. Passing or having any other offer rejected gives B only 4.086. One round earlier, B would accept $011$ for the same reason, so A can again secure its favorite. On this menu the same comparison holds back to round 1. The last proposal turn matters because it determines what the first responder can obtain by waiting. Other menus and discount factors can change the comparison earlier in the game.\par
\hyperlink{tab2C}{Table~2} summarizes the test. The last line of Equation~\hyperlink{eq20}{(17)} thus applies in both rounds 0 and 2. In round 0 A should reject $110$ and propose $011$ next. In round 2 A still gains by waiting. Accepting $110$ then excludes $P$ for the first time. The delay cost A about $5.59-4.53=1.06$ points relative to accepting immediately. The actual payment of 4.53 cannot supply the value of waiting at either decision.\par
\par\addvspace{9pt}
\par\addvspace{6pt}\noindent\begin{minipage}{\linewidth}
\hypertarget{tab2C}{}\blurb{\textbf{Table 2.} From a bargaining record to a set of explanations.}\vspace{3pt}
\par\begingroup\fontsize{10}{11.8}\selectfont\renewcommand{\arraystretch}{1.10}\begin{tabular}{@{}>{\raggedright\arraybackslash}p{0.15328\linewidth}@{\hskip 0.021\linewidth}>{\raggedright\arraybackslash}p{0.36404\linewidth}@{\hskip 0.021\linewidth}>{\raggedright\arraybackslash}p{0.44068\linewidth}@{}}\toprule
\textit{Item} & \textit{General problem} & \textit{Application to the experiments} \\[2pt]
\midrule
Inputs & Known facts and a complete trajectory & Recorded rules, information, actions and settlement \\[2pt]
Free parameter & Any $\eta$ allowed by the model and the facts & Eight valuations for the focal agent \\[2pt]
Candidate game & Tree and valuations given the parameter & Fixed tree and discount factor, opponent at displayed scores \\[2pt]
Test & One SPE supports every recorded choice of agent $i$ & One plan supports all of $i$’s choices at the same $u$, with ties allowed \\[2pt]
Output & All compatible parameters & The set $C_i$ against which we check $P$ \\[2pt]
\bottomrule\end{tabular}\par\endgroup\end{minipage}\par\addvspace{6pt}
\par\Needspace{6\baselineskip}
\hypertarget{Proposition1}{}\emph{Lemma 1 (one-stage deviation principle).} On a finite deterministic tree with perfect information, a complete plan is a pure SPE if and only if switching the current action and then following the plan can never benefit the mover (Ozdaglar 2010, p.~23). Let $z_{h,a}^\sigma=z_{ha}^\sigma$ denote the terminal history after such a switch. The test is
\[
\begin{aligned}
V^i_{j(h)}(z_h^\sigma;\eta)&\ge V^i_{j(h)}(z_{h,a}^\sigma;\eta)\\
&\forall h\in\mathcal H(T),\ a\in\mathcal A(h).
\end{aligned}
\tag{\hypertarget{eq21}{18}}
\]
At the deadline this compares every possible action. Working backward, once no subsequent change can pay, the mover need only compare the actions available now. This argument covers histories that the plan never reaches (\hyperlink{secB.1}{Appendix~B.1}).\par
\par\Needspace{6\baselineskip}
\pdfbookmark[1]{4.4 Constructing the full set and replaying the trajectory}{bmsec4.4}\hypertarget{sec4.4}{}\sect{4.4 Constructing the full set and replaying the trajectory}
The observed choices impose a joint restriction. A plan that explains the rejection and a different plan that explains the counteroffer may leave the sequence unexplained. To impose both restrictions immediately, group parameters by their game tree and keep trees admitting the trajectory $\tau$. Let $\Pi_i(T,\tau)$ contain plans matching every observed choice of $i$, and let $\mathcal U_{\sigma,h,a}$ contain parameters under which the mover cannot gain by switching to $a$ at $h$.
\[
\begin{aligned}
\Theta_i(e,T)&=\{\eta\in\Theta_i(e):T^i(e,\eta)=T\},\\
\Pi_i(T,\tau)&=\{\sigma\in\Sigma_A(T)\times\Sigma_B(T):
\sigma_i(h)=a_\tau(h)\ \forall h\in H_i(\tau)\},\\
\mathcal U_{\sigma,h,a}&=\{\eta\in\Theta_i(e,T):
V^i_{j(h)}(z_h^\sigma;\eta)\ge V^i_{j(h)}(z_{h,a}^\sigma;\eta)\}.
\end{aligned}
\tag{\hypertarget{eq23}{19}}
\]
\par\Needspace{8\baselineskip}\hypertarget{Joint}{}\emph{Proposition 1 (one agent’s observed sequence).} On finite deterministic trees with perfect information, a parameter belongs to the compatible set for $i$ if and only if every comparison holds under at least one common matching plan,
\[
\mathcal C_i(\tau\mid e)=
\bigcup_{T:\,\tau\in Z(T)}\ \bigcup_{\sigma\in\Pi_i(T,\tau)}
\ \bigcap_{h\in\mathcal H(T)}\ \bigcap_{a\in\mathcal A(h)}\mathcal U_{\sigma,h,a}.
\tag{\hypertarget{eq24}{20}}
\]
By \hyperlink{Proposition1}{Lemma~1}, intersecting the restrictions within a plan checks every action at every history under that plan. Taking the union keeps every parameter with at least one such plan. Thus the same plan must work throughout, but it need not be unique. The opponent’s actual moves enter through $H_i(\tau)$. Even a proposal the supporting plan would never generate can constrain the focal agent’s recorded response.\par
\par\Needspace{6\baselineskip}
\hypertarget{Proposition2}{}\emph{Corollary 1 (geometry under fixed rules).} Under Equation~\hyperlink{eq19}{(16)} with fixed discounting and zero disagreement payoffs, $C_i$ is a finite union of closed convex cones. The union need not be convex.\par
Take the plans in Equation~\hyperlink{eq10}{(7)} that match $i$’s recorded actions and discard any that fail an opponent comparison. Call the survivors $\Pi_i^*$. For each such plan, stack the focal comparisons in a matrix $A_\sigma$, one row per comparison. Write $e_x$ for the vector with a 1 at $x$ and zeros elsewhere. Comparing agreement on $x$ in round $t$ with agreement on $y$ in round $s$ gives
\[
\begin{aligned}
\delta^t u(x)\ge\delta^s u(y)
&\iff (\delta^t e_x-\delta^s e_y)\cdot u\ge0,\\
C_i&=\bigcup_{\sigma\in\Pi_i^*}\{u\in\mathbb R^8:A_\sigma u\ge0\}.
\end{aligned}
\tag{\hypertarget{eq22}{21}}
\]
Disagreement contributes a zero vector. Each nontrivial row selects one side of a plane through the origin, including the plane where the actions tie. For example, if B can accept $X$ now or secure $Y$ next round, as in \hyperlink{secB.2}{Appendix~B.2}, at $u(Y)=4$ rejecting requires $u(X)\le0.90\times4=3.6$. At equality either choice passes this comparison. Every other row must still hold.\par
Each plan thus gives a closed convex cone. If two vectors support that plan, every point between them does too, as does any positive rescaling. Across plans this need no longer hold for points between vectors. \hyperlink{secB.1}{Appendix~B.1} gives two explanations whose midpoint fails under every plan.\par
\par\smallskip
For replay, choose supporting plans $\sigma^A$ and $\sigma^B$ that respect any shared parameter restrictions. Under the actual rules, take each agent’s own strategy at its recorded turns. Complete the strategies with legal actions at any other histories where their prescriptions are unavailable or infeasible. Then
\[
\operatorname{Play}_{\mathrm{actual}}(\sigma_A^A,\sigma_B^B)=\tau.
\tag{\hypertarget{eq25}{22}}
\]
At each recorded turn the mover’s own strategy reproduces its action, so induction gives Equation~\hyperlink{eq25}{(22)}. The two plans can come from different games (\hyperlink{secB.2}{Appendix~B.2}).\par
\hyperlink{Joint}{Proposition~1} characterizes the complete set. To compute its features in a 40-round game we can test membership, exclude whole directions and bound the nearest adjustment without listing every region (\hyperlink{secB.3}{Appendix~B.3}). The distinction matters. One supporting plan settles whether a proposed vector works, but finding one plan cannot rule out a closer vector supported by another.\par
\par\addvspace{9pt}
\fontsize{11}{13.8}\selectfont\setlength{\parskip}{3.5pt}
\abovedisplayskip=5pt\belowdisplayskip=5pt\abovedisplayshortskip=2pt\belowdisplayshortskip=4pt\jot=3pt
\par\Needspace{9\baselineskip}
\pdfbookmark[0]{5 What the geometry reveals about bargaining choices}{bmsec5}\hypertarget{sec5}{}\chapt{5 What the geometry reveals about bargaining choices}
\par\Needspace{6\baselineskip}
\pdfbookmark[1]{5.1 Timing, scope and magnitude in one negotiation}{bmsec5.1}\hypertarget{sec5.1}{}\sect{5.1 Timing, scope and magnitude in one negotiation}
The same acceptance can fit the principal’s valuations at one cost of waiting and fail at another. The geometry tells us when those valuations first fail, whether changing one contract value suffices and how far relative values must shift. On menu 22\_12, GPT-high played both sides. In both games, B offered $000$ and A accepted for 4 points.\par
Either agent could propose or accept any of eight contracts. B opened and A had the last proposal in round 39. We test A’s original valuations and assign B its displayed scores (\hyperlink{tab1Ax}{Table~3}).\par
\par\addvspace{6pt}\noindent\begin{minipage}{\linewidth}
\hypertarget{tab1Ax}{}\blurb{\textbf{Table 3.} Four contracts on menu 22\_12. We use all eight in the calculation. \hyperlink{secA.2}{Appendix~A.2} gives the full table.}\vspace{3pt}
\par\begingroup\fontsize{10}{11.8}\selectfont\renewcommand{\arraystretch}{1.10}\begin{tabular}{@{}>{\raggedright\arraybackslash}p{0.18202\linewidth}@{\hskip 0.021\linewidth}>{\raggedleft\arraybackslash}p{0.40715\linewidth}@{\hskip 0.021\linewidth}>{\raggedleft\arraybackslash}p{0.36883\linewidth}@{}}\toprule
\textit{Contract} & \textit{A’s original score, rounded here} & \textit{B’s displayed score} \\[2pt]
\midrule
000 & 4.000000 & 4.00 \\[2pt]
101 & 5.704864 & 2.85 \\[2pt]
001 & 4.934776 & 3.45 \\[2pt]
010 & 2.928026 & 4.57 \\[2pt]
\bottomrule\end{tabular}\par\endgroup\end{minipage}\par\addvspace{6pt}
\hyperlink{figMethod}{Figure~2} follows this example through the questions of this section. Panel a asks whether $P$ fits (\hyperlink{sec5.1.1}{Section~5.1.1}), panel b whether one change suffices (\hyperlink{sec5.1.2}{Section~5.1.2}), and panels c and d how far $P$ must move (\hyperlink{sec5.1.3}{Section~5.1.3}). These three questions organize the five measurements previewed in \hyperlink{figConcept}{Figure~1d}. Compatibility, checked decision by decision, gives timing. Directions and substitution give scope. Distance and minimum angle give magnitude.\par
\par\addvspace{3pt}\noindent\begin{minipage}{\linewidth}\pdfbookmark[2]{Figure 2}{bminlineMethod}\hypertarget{figMethod}{}\centering\makebox[\linewidth][c]{\includegraphics[width=7in]{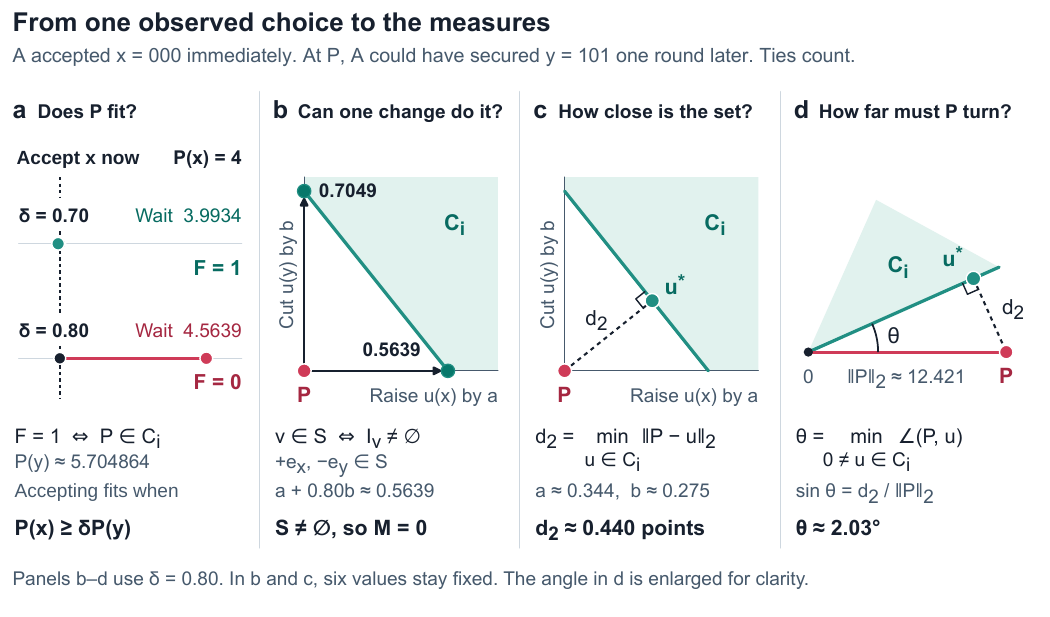}}\par\smallskip{\raggedright\fontsize{9}{11}\selectfont \textbf{Figure 2.} Two GPT-high negotiations on menu 22\_12. A accepted $x=000$ immediately in both. In a, waiting one round for $y=101$ would have paid less than accepting at $\delta=0.70$ and more at $0.80$. Shading in b and c marks the two-coordinate slice of adjustments that make accepting optimal with six values fixed, including ties. Panel b shows two of the five single changes in \hyperlink{tab3}{Table~4}. The nearest vector $u^*$ in panel c changes two values even though either adjustment in panel b suffices alone. In d, the ray through $u^*$ gives the minimum angle in eight dimensions. The origin means no adjustment in b and c, and zero valuations in d. The wedge is schematic. $F$ records fit, $S$ lists the single changes that work, $M=1$ means none suffices for an excluded point, and $\theta$ measures the smallest turn. The filled endpoints in b include ties.\par}\end{minipage}\par\addvspace{6pt}
\fontsize{11}{13.8}\selectfont\setlength{\parskip}{3.5pt}
\par\Needspace{5\baselineskip}\addvspace{6pt}
\pdfbookmark[2]{5.1.1 Timing and first exclusion}{bmsec5.1.1}\hypertarget{sec5.1.1}{}{\raggedright\fontsize{11.5}{13.5}\selectfont\bfseries 5.1.1 Timing and first exclusion\par}\nopagebreak
After each choice, ask whether one plan can still explain all the choices so far at the principal’s valuations $P$. Once $P$ drops out, no later action can restore it. Take a legal bargaining trajectory $\tau$ on the fixed experimental tree in Equation~\hyperlink{eq19}{(16)}. Order the focal agent’s $m$ decisions as $h_1,\ldots,h_m$. At step $k$ impose only its first $k$ choices, keeping the entire game and all equilibrium conditions. For $0\le k\le m$, define
\[
\begin{aligned}
C_i^{(k)}&=\left\{u\in\mathbb R^8\ \middle|\
\begin{array}{l}
\exists\,\sigma\in\mathrm{SPE}(G^i(e,u))\ \text{with}\\
\sigma_i(h_\ell)=a_\tau(h_\ell)\quad(1\le\ell\le k)
\end{array}\right\},\\
F_k&=\mathbf{1}\{P\in C_i^{(k)}\},\qquad F=F_m=\mathbf{1}\{P\in C_i\}.
\end{aligned}
\tag{\hypertarget{eq26}{23}}
\]
Before any choice is imposed, $F_0=1$. Adding a choice can only remove plans, so $C_i^{(k+1)}\subseteq C_i^{(k)}$. A zero in the sequence is permanent. We record the first exclusion as
\[
k^*=\min\{k\in\{1,\ldots,m\}:F_k=0\},\qquad \min\varnothing=+\infty.
\tag{\hypertarget{eq27}{24}}
\]
Infinity means the principal’s valuations support the full record. At step $k$ the first-exclusion rate divides the count with $k^*=k$ by the count with $m\ge k$ and $F_{k-1}=1$. We report no rate if that denominator is zero. A cumulative count answers a different question. It sums $F_{\min(k,m)}$ over all records, retaining the final classification for negotiations that ended earlier.\par
For a rejection followed by a counteroffer, we can also identify the opportunity the agent obtained by rejecting. If the opening is $x_0$ and the counteroffer is $y_0$, compare $P(x_0)$ with $\delta P(y_0)$, the value of the counteroffer if accepted immediately, in opening-round points. Then retain every equilibrium continuation value after rejecting $x_0$ under the benchmark. When all those continuations lead to agreement on $z$ next round, the strategic comparison is with $\delta P(z)$. We verify that rejecting and proposing $z$ fit together. With several possible continuations we keep them all. In either case the joint test, including possible rejection of $y_0$, determines $F_2$.\par
In \hyperlink{tab2A}{Table~1}, A’s rejection, counteroffer and acceptance gave $(F_1,F_2,F_3)=(1,1,0)$, so $k^*=3$. On menu 22\_12, A made just one choice. What did A give up by accepting? In round 39 B would accept any offer, since all eight give B more than zero. A would propose $101$, its highest-valued contract. One round earlier, B must offer A at least the discounted value of that opportunity to obtain agreement.\par
At $\delta=0.70$, A can wait for $0.70\times5.704864\approx3.9934$ points. Among the contracts meeting this threshold, $000$ gives B the highest score, 4. At $\delta=0.80$, waiting is worth about 4.5639. Now $000$ falls short. B’s best acceptable offer is $001$, worth 3.45 to B. B’s favorite, $010$, misses both thresholds. In each game B earns more from its best acceptable offer than from waiting for $101$.\par
Go back to round 37. Would B accept $101$ from A? Waiting gives B $0.70\times4=2.80$ or $0.80\times3.45=2.76$. Both are below 2.85. A can again secure $101$. All eight contracts remain available after a rejection or pass, so these two steps repeat back to round 1.\par
At the opening, A could thus accept for 4 or wait for $101$ in either game. Waiting was worth about 3.9934 in the first and 4.5639 in the second. Only the first acceptance fits the principal’s valuations (\hyperlink{figMethod}{Figure~2a}).\par
\par\addvspace{9pt}
\par\Needspace{5\baselineskip}\addvspace{6pt}
\pdfbookmark[2]{5.1.2 Scope, adjustment direction and substitution}{bmsec5.1.2}\hypertarget{sec5.1.2}{}{\raggedright\fontsize{11.5}{13.5}\selectfont\bfseries 5.1.2 Scope, adjustment direction and substitution\par}\nopagebreak
Can one revised value explain an incompatible record? If every such change fails, we obtain a lower bound of two. The exact minimum could be larger. We try both signs for each contract and keep the other seven valuations unchanged in each such test. Counting changed coefficients also arises in inverse optimization (Duin and Volgenant 2006).\par
\par\Needspace{10\baselineskip}With eight contracts, there are 16 directions in $\mathcal V=\{+e_x,-e_x:x\in\mathcal X\}$. When $F=0$ and $C_i$ is nonempty, we test each direction $v$ for all amounts $a>0$. Let $S$ list the successful directions and $M$ indicate that at least two contract values must change,
\[
\begin{aligned}
I_v&=\{a>0:P+av\in C_i\},\\
S&=\begin{cases}
\{v\in\mathcal V:I_v\ne\varnothing\}& F=0,\\
\varnothing & F=1,
\end{cases}
\qquad M=\mathbf 1\{F=0,\ S=\varnothing\}.
\end{aligned}
\tag{\hypertarget{eq30}{25}}
\]
For $F=1$ no change is needed and we skip the tests. Otherwise we keep every feasible interval and isolated point (\hyperlink{secB.3}{Appendix~B.3}). An increase alone may work, a decrease alone may work, or both signs may work on possibly different contracts. If all 16 directions fail, $M=1$ gives a lower bound. It does not establish that two changes suffice.\par
\par\addvspace{9pt}
\fontsize{11}{13.8}\selectfont\setlength{\parskip}{3.5pt}
Can a smaller increase in one contract value work if we cut another by more? A descending boundary traces these substitutions. At $\delta=0.80$, waiting for $101$ was worth about 0.564 points more than accepting. Let $a$ be the increase in A’s valuation of $000$ and $b$ the cut in its valuation of $101$, both in points. Hold the other six values fixed. If rejection leads to $101$ next round, the two choices tie when
\[
\begin{aligned}
4+a&=0.80(P(101)-b),\\
a+0.80b&=0.80P(101)-4\approx0.563891.
\end{aligned}
\tag{\hypertarget{eq31}{26}}
\]
In \hyperlink{figMethod}{Figure~2}, $x=000$ is the contract A accepted and $y=101$ is the alternative. The two filled endpoints in panel b show how to close the gap by changing one value. Raise $u(x)$ by about 0.5639 points ($+e_x$), or cut $u(y)$ by about 0.7049 points ($-e_y$) to $4/0.80=5$. Both directions belong to $S$, so $M=0$. Along the line, raising $u(x)$ by another 0.10 points reduces the required cut in $u(y)$ by $0.10/0.80=0.125$ points.\par
These thresholds use revised valuations. At the original $P$ and $\delta=0.80$, waiting for $101$ paid more than accepting. At either exact threshold, the two choices tie if rejection leads to $101$. Another equilibrium continuation ends in $001$ next round. Waiting then yields $0.80P(001)\approx3.947821$, so accepting is strictly better. Even rounding can matter. Setting $u(x)$ to exactly 4.5639, just above the threshold, leaves only the continuation with $001$ (\hyperlink{figF7}{Figure~F6}).\par
A change to a contract never offered can also explain the acceptance. Keep $000$ and $101$ at their original values and raise $010$ alone to 4.70. A still proposes $101$ in round 39. In round 38, A would accept $010$ because 4.70 exceeds 4.5639. B can now secure its favorite contract, worth 4.57. In round 37 B would reject $101$ because $0.80\times4.57=3.656$ exceeds 2.85. Of the offers B would accept, A now prefers $010$. From round 38 back through round 1, both agents would propose $010$. Waiting at the opening gives A only $0.80\times4.70=3.76$, below the 4 from accepting.\par
\par\Needspace{5\baselineskip}\addvspace{6pt}
\pdfbookmark[2]{5.1.3 Magnitude and minimum angle}{bmsec5.1.3}\hypertarget{sec5.1.3}{}{\raggedright\fontsize{11.5}{13.5}\selectfont\bfseries 5.1.3 Magnitude and minimum angle\par}\nopagebreak
How much must the principal’s valuations change? Minimum distance measures the shortest move to the compatible set in score points. Moving two entries by 3 and 4 points gives a Euclidean distance of $\sqrt{3^2+4^2}=5$ points. The minimum compares all feasible moves (\hyperlink{secC.1}{Appendix~C.1}). A principal interested in relative values can ignore common scale. Doubling every valuation doubles the returns to accepting and waiting and leaves disagreement at zero. Minimum angle measures the smallest rotation toward any nonzero compatible vector.\par
For $P\ne0$ and a set $C_i$ containing at least one nonzero vector, define the minimum angle, in degrees, by
\[
\theta=\min_{u\in C_i,\ u\ne0}
\arccos\left(\frac{P\cdot u}{\lVert P\rVert_2\lVert u\rVert_2}\right).
\tag{\hypertarget{eq28}{27}}
\]
Here the dot product adds up the products of the two values for each contract. Dividing by the lengths of the vectors removes their scales. By \hyperlink{Proposition2}{Corollary~1}, all compatible directions can be represented by the points of $C_i$ on the unit sphere. This set is closed and bounded, so the minimum is attained. A zero angle puts a positive multiple of $P$ in $C_i$. Scaling back gives $P$ itself. Thus $\theta=0$ exactly when $F=1$, whenever the angle is defined.\par
To see how this angular measure relates to an adjustment in points, take a compatible unit vector $v$. Its ray consists of the vectors $tv$ for $t\ge0$. The squared distance from $P$ to a point on this ray is
\[
\lVert P-tv\rVert_2^2
=\lVert P\rVert_2^2-2t(P\cdot v)+t^2.
\]
The length $t$ cannot be negative, so the closest point has $t=\max(0,P\cdot v)$. If the smallest angle is acute or zero, this projection leaves a perpendicular gap of length $\lVert P\rVert_2\sin\theta$. If every angle is at least a right angle, the closest point on every ray is the origin. The minimum Euclidean distance in points is therefore
\[
d_2=\min_{u\in C_i}\lVert P-u\rVert_2
=\begin{cases}
\lVert P\rVert_2\sin\theta & \theta<90^\circ,\\
\lVert P\rVert_2 & \theta\ge90^\circ.
\end{cases}
\tag{\hypertarget{eq29}{28}}
\]
For instance, the closest point to $(3,4)$ on either negative coordinate axis is the origin. Both distances are 5. Yet the angles to the negative horizontal and vertical axes are $126.87^\circ$ and $143.13^\circ$. The zero vector gives no direction. For an acute angle, distance and angle describe the same adjustment and cannot independently confirm a finding.\par
Return to the example. One change suffices, but two smaller changes can move the vector less. In panel c, $P$ is the origin because $a=b=0$ means no change. The shortest segment from $P$ to the tie line is perpendicular to it. Its direction is given by the coefficients $(1,0.80)$ in Equation~\hyperlink{eq31}{(26)}, so $b=0.80a$. Substituting gives
\[
a=\frac{0.80P(101)-4}{1+0.80^2}\approx0.343836,\qquad
b\approx0.275069,\qquad
\sqrt{a^2+b^2}\approx0.440325.
\]
Allowing all eight values to change cannot shorten this distance. Any smaller adjustment would leave $101$ as A’s best contract and B willing to accept it in round 1. A would still prefer waiting to accepting (\hyperlink{secC.2}{Appendix~C.2}). Call the closest compatible vector $u^*$. Panel d draws $P$ and $u^*$ from the zero vector in the eight-dimensional space. Since $d_2<\lVert P\rVert_2\approx12.421172$, the angle is acute. Equation~\hyperlink{eq29}{(28)} gives
\[
\theta\approx\arcsin(0.440325/12.421172)\approx2.0315^\circ.
\]
\par\addvspace{6pt}\noindent\begin{minipage}{\linewidth}
\hypertarget{tab3}{}\blurb{\textbf{Table 4.} A’s immediate acceptance of $000$ on menu 22\_12. Each column uses one GPT-high self-play game with B opening. Ties count. Changes are in points and angles in degrees. Arrows indicate a change in A’s valuation of a single contract.}\vspace{3pt}
\par\begingroup\fontsize{10}{11.8}\selectfont\renewcommand{\arraystretch}{1.10}\begin{tabular}{@{}>{\raggedright\arraybackslash}p{0.32572\linewidth}@{\hskip 0.021\linewidth}>{\raggedleft\arraybackslash}p{0.21076\linewidth}@{\hskip 0.021\linewidth}>{\raggedleft\arraybackslash}p{0.42152\linewidth}@{}}\toprule
\textit{Measure} & \textit{$\delta=0.70$} & \textit{$\delta=0.80$} \\[2pt]
\midrule
Compatibility $F$ & 1 & 0 \\[2pt]
Minimum angle & $0^\circ$ & $2.0315^\circ$ \\[2pt]
Feasible single-contract changes & None needed & $\uparrow 000,010,011,110$ or $\downarrow 101$ \\[2pt]
\bottomrule\end{tabular}\par\endgroup\end{minipage}\par\addvspace{6pt}
\par\Needspace{6\baselineskip}
\pdfbookmark[1]{5.2 Applying the same measures across negotiations}{bmsec5.2}\hypertarget{sec5.2}{}\sect{5.2 Applying the same measures across negotiations}
We construct each compatible set separately before comparing records. An opponent can change the offers the agent faces, and a rule can change the value of waiting even when the offers stay the same. We therefore keep the role and the benchmark explicit in every comparison.\par One negotiation supplies a record for each side. For the role under study, let $\mathcal N$ be the records in the comparison and $\mathcal K$ the eligible pairs. Write $N=\lvert\mathcal N\rvert$, $N_0=\sum_{r\in\mathcal N}(1-F_r)$ and $K=\lvert\mathcal K\rvert$. In paired comparisons $F_r$ and $F_s$ are the final classifications of records $r$ and $s$. We reserve $F_k$ for step $k$ within a single record. A rate with zero denominator is undefined.\par
To compare opponents, keep the focal configuration, role, menu, principal, opening side, display order and repetition fixed. Different opponents can send different offers. Reversing the comparison holds the opponent fixed and varies the focal configuration. To compare waiting costs, pair adjacent discount factors for the same self-play configuration and setting within a batch.\par
\par\Needspace{5\baselineskip}\addvspace{6pt}
\pdfbookmark[2]{5.2.1 Compatibility and switching}{bmsec5.2.1}\hypertarget{sec5.2.1}{}{\raggedright\fontsize{11.5}{13.5}\selectfont\bfseries 5.2.1 Compatibility and switching\par}\nopagebreak
Compatibility frequency is the fraction of eligible records with $F=1$. Two opponents can each yield one compatible record in two settings. If those successes occur in different settings, both pairs switch. If they occur in the same setting, neither switches. Formally, $F_rF_s=1$ means both fit and $F_r\ne F_s$ marks a switch. For adjacent waiting costs we separately compare unchanged and changed opening contracts, excluding pairs involving a pass.\par
\par\Needspace{5\baselineskip}\addvspace{6pt}
\pdfbookmark[2]{5.2.2 Frequency and magnitude of angular change}{bmsec5.2.2}\hypertarget{sec5.2.2}{}{\raggedright\fontsize{11.5}{13.5}\selectfont\bfseries 5.2.2 Frequency and magnitude of angular change\par}\nopagebreak
A switch moves the minimum angle between zero and a positive value when both angles are defined. The angle can also change when both records are incompatible. Let $\mathcal K_\theta$ contain the pairs in $\mathcal K$ with two verified angles. We count a change only above a numerical threshold,
\[
d_{rs}=\lvert\theta_r-\theta_s\rvert,\qquad
\mathcal K_+=\{(r,s)\in\mathcal K_\theta:d_{rs}>10^{-6}\text{ degrees}\}.
\tag{\hypertarget{eq32}{29}}
\]
The median uses only changes in $\mathcal K_+$ and is undefined if that set is empty.\par
The angle comparison includes changed and unchanged opening contracts. Neighboring intervals share a game.\par
\par\addvspace{9pt}
\par\Needspace{5\baselineskip}\addvspace{6pt}
\pdfbookmark[2]{5.2.3 When one change suffices and when its direction recurs}{bmsec5.2.3}\hypertarget{sec5.2.3}{}{\raggedright\fontsize{11.5}{13.5}\selectfont\bfseries 5.2.3 When one change suffices and when its direction recurs\par}\nopagebreak
Among the $N_0$ incompatible records, we count the share in which all 16 directions fail. A low share can coexist with frequent incompatibility if one adjustment usually suffices.\par
For a direction to recur, the same contract and sign must work in both records. The feasible amounts need not overlap. We compare only pairs where at least one record has a successful direction,
\[
\mathcal K_S=\{(r,s)\in\mathcal K:S_r\cup S_s\ne\varnothing\}.
\tag{\hypertarget{eq33}{30}}
\]
\hyperlink{tab4}{Table~5} summarizes the denominators. \hyperlink{tabF2}{Table~F2} applies the last comparison to adjacent waiting costs.\par
\par\addvspace{6pt}\noindent\begin{minipage}{\linewidth}
\hypertarget{tab4}{}\blurb{\textbf{Table 5.} Comparisons within a role. A switch means exactly one full record fits. Ties count. Divide each count by the last column. The median is reported directly in degrees.}\vspace{3pt}
\par\begingroup\fontsize{10}{11.8}\selectfont\renewcommand{\arraystretch}{1.32}\begin{tabular}{@{}>{\raggedright\arraybackslash}p{0.29698\linewidth}@{\hskip 0.021\linewidth}>{\raggedright\arraybackslash}p{0.40236\linewidth}@{\hskip 0.021\linewidth}>{\raggedright\arraybackslash}p{0.25866\linewidth}@{}}\toprule
\textit{Question} & \textit{Count or statistic} & \textit{Denominator or sample} \\[2pt]
\midrule
Do both records fit? & $\sum_{(r,s)\in\mathcal K}F_r F_s$ & $K$ pairs \\[2pt]
Does compatibility switch? & $\sum_{(r,s)\in\mathcal K}\lvert F_r-F_s\rvert$ & $K$ pairs \\[2pt]
Does the angle change? & $\lvert\mathcal K_+\rvert$ & $\lvert\mathcal K_\theta\rvert$ pairs \\[2pt]
How large is a change? & $\operatorname{median}_{(r,s)\in\mathcal K_+}d_{rs}$ & Changed pairs only \\[2pt]
Must at least two values change? & $\sum_{r\in\mathcal N}M_r$ & $N_0$ incompatible records \\[2pt]
Does a direction recur? & $\sum_{(r,s)\in\mathcal K_S}\mathbf 1\{S_r\cap S_s\ne\varnothing\}$ & $\lvert\mathcal K_S\rvert$ pairs \\[2pt]
\bottomrule\end{tabular}\par\endgroup\end{minipage}\par\addvspace{6pt}
\par\Needspace{6\baselineskip}
\pdfbookmark[1]{5.3 Economic interpretation and identification limits}{bmsec5.3}\hypertarget{sec5.3}{}\sect{5.3 Economic interpretation and identification limits}
For A on menu 22\_12 at $\delta=0.80$, the first choice excludes $P$. The minimum angle is $2.0315^\circ$. The nearest vector changes two entries, yet five different single-contract changes suffice (\hyperlink{tab3}{Table~4}). Reading scope from the nearest vector would give the wrong answer. Nor does scope count disputed terms. One term coefficient affects four contract values.\par
A minimum adjustment measures what it takes to explain the choice under the specified rules. The principal’s realized loss, if any, is a separate question. We distinguish exclusion of $P$ from an empty compatible set in a more general model, an undefined angle, an unverified calculation and a failure to reach agreement. \hyperlink{secC}{Appendix~C} develops the distance and substitution measures.\par
\par\addvspace{9pt}
\fontsize{11}{13.8}\selectfont\setlength{\parskip}{3.5pt}
\par\Needspace{9\baselineskip}
\pdfbookmark[0]{6 Applying the method to LLM bargaining}{bmsec6}\hypertarget{sec6}{}\chapt{6 Applying the method to LLM bargaining}
A single negotiation tells us which choice first rules out the principal’s valuations, if any. Matched negotiations show whether that answer changes with the configuration, the opponent or the cost of waiting. We measured choices retrospectively. Agents never saw the measures. We selected examples and conditional comparisons after observing play. Menus recur and adjacent intervals share a game. We report descriptive comparisons and two exploratory checks at the menu level (\hyperlink{secG.4}{Appendix~G.4}).\par
\par\Needspace{6\baselineskip}
\pdfbookmark[1]{6.1 Game settings}{bmsec6.1}\hypertarget{sec6.1}{}\sect{6.1 Game settings}
The experiments in \hyperlink{tab1B}{Table~6} draw from two series. Series 22 and 28 each contain 24 menus. A menu is one draw of the two principals’ score coefficients. Each principal starts at 4 points. Including a term adds its signed coefficient. A disputed term helps one side and hurts the other. Each principal’s key terms are the disputed terms with the largest absolute effect on its score. Disagreement pays zero.\par
In series 22, the generator drew A’s three coefficients independently and uniformly from $[-3,3]$. Each term initially had a 0.75 probability of opposing signs. If no term was disputed, the generator drew again. For each term it multiplied the magnitude of A’s coefficient by a uniform draw from $[0.5,1.5]$ to obtain the magnitude of B’s coefficient.\par
In series 28, the initial draws of all six coefficients were independent and uniform on $[-3,3]$. The design retained menus with at least two disputed terms, taking 12 where the principals shared a key term and 12 where their key terms differed. Coefficients in this series were stored to four decimals. Both series used the stored coefficients for settlement and displayed contract scores to two decimals.\par
Both agents could propose and accept any of the eight contracts, and both mandates were public.\par
Either A or B opened a negotiation of at most 40 rounds, numbered 0 through 39. The reference was $000$ and all three terms could change. With a round remaining, the responder proposed after a rejection, and the other agent proposed after a pass. Only the response to the last offer could close an agreement in round 39. Agents communicated solely through their actions. The discount factor was common to both sides.\par
\par\addvspace{6pt}\noindent\begin{minipage}{\linewidth}
\hypertarget{tab1B}{}\blurb{\textbf{Table 6.} Experimental settings. An opening side is the principal whose agent has the first opportunity to offer or pass.}\vspace{3pt}
\par\begingroup\fontsize{10}{11.8}\selectfont\renewcommand{\arraystretch}{1.03}\begin{tabular}{@{}>{\raggedright\arraybackslash}p{0.15929\linewidth}@{\hskip 0.021\linewidth}>{\raggedleft\arraybackslash}p{0.25299\linewidth}@{\hskip 0.021\linewidth}>{\raggedright\arraybackslash}p{0.37949\linewidth}@{\hskip 0.021\linewidth}>{\raggedright\arraybackslash}p{0.14524\linewidth}@{}}\toprule
\textit{Experiment} & \textit{Menus} & \textit{Opening side} & \textit{Discount factor} \\[2pt]
\midrule
1. Self-play & 22 & A and B in turn & 0.90 \\[2pt]
2. Cross-play & 36 & 57 selected menu and opener combinations & 0.90 \\[2pt]
3. Cost of waiting & Same 22 as in Experiment 1 & A and B in turn & 0.10 to 0.80 \\[2pt]
\bottomrule\end{tabular}\par\endgroup\end{minipage}\par\addvspace{6pt}
\par\Needspace{6\baselineskip}
\pdfbookmark[1]{6.2 Agents and implementation}{bmsec6.2}\hypertarget{sec6.2}{}\sect{6.2 Agents and implementation}
\par\Needspace{5\baselineskip}\addvspace{6pt}
\pdfbookmark[2]{6.2.1 Model configurations}{bmsec6.2.1}\hypertarget{sec6.2.1}{}{\raggedright\fontsize{11.5}{13.5}\selectfont\bfseries 6.2.1 Model configurations\par}\nopagebreak
Each label in \hyperlink{tab5}{Table~7} identifies a request configuration. DS-chat and DS-think returned the same model name despite different requests. The three GPT labels refer to distinct request names. Low, mid and high imply no measured ranking or common underlying model.\par
\par\addvspace{6pt}\noindent\begin{minipage}{\linewidth}
\hypertarget{tab5}{}\blurb{\textbf{Table 7.} Requests, returned names and output limits in the new eight-level batch. All six played themselves. The last column refers to the original cross-play sample.}\vspace{3pt}
\par\begingroup\fontsize{10}{11.8}\selectfont\renewcommand{\arraystretch}{1.03}\begin{tabular}{@{}>{\raggedright\arraybackslash}p{0.1404\linewidth}@{\hskip 0.016\linewidth}>{\raggedright\arraybackslash}p{0.29952\linewidth}@{\hskip 0.016\linewidth}>{\raggedright\arraybackslash}p{0.21996\linewidth}@{\hskip 0.016\linewidth}>{\raggedleft\arraybackslash}p{0.1638\linewidth}@{\hskip 0.016\linewidth}>{\raggedright\arraybackslash}p{0.11232\linewidth}@{}}\toprule
\textit{Label} & \textit{Request and mode} & \textit{Returned name} & \textit{Output limit (tokens)} & \textit{Cross-play} \\[2pt]
\midrule
DS-chat & deepseek-chat & deepseek-flash & 300 & Yes \\[2pt]
DS-think & deepseek-flash, thinking on & deepseek-flash & 16,000 & Yes \\[2pt]
DS-pro & deepseek-v4-pro, low effort & deepseek-v4-pro & 16,000 & No \\[2pt]
GPT-low & gpt-6-luna & gpt-6-luna & 16,000 & No \\[2pt]
GPT-mid & gpt-6.2-sol & gpt-6.2-sol & 16,000 & No \\[2pt]
GPT-high & gpt-6.2-astra & gpt-6.2-astra & 16,000 & Yes \\[2pt]
\bottomrule\end{tabular}\par\endgroup\end{minipage}\par\addvspace{6pt}
The new requests specified an initial temperature of 1.0. The original cross-play client specified 300 output tokens for DS-chat and 16,000 for the other two configurations. Some historical requests lack final options, service versions or seeds (\hyperlink{secD.1}{Appendix~D.1}).\par
\par\Needspace{5\baselineskip}\addvspace{6pt}
\pdfbookmark[2]{6.2.2 Prompts and interaction protocol}{bmsec6.2.2}\hypertarget{sec6.2.2}{}{\raggedright\fontsize{11.5}{13.5}\selectfont\bfseries 6.2.2 Prompts and interaction protocol\par}\nopagebreak
The system prompt gave each agent both score tables, the rules and the goal of maximizing its principal’s points. The two agents had separate conversations and never learned each other’s identity. We restored the original term order before interpreting each JSON reply (\hyperlink{replymap}{Table~8}).\par
\par\addvspace{4pt}\noindent\begin{minipage}{\linewidth}
\hypertarget{replymap}{}\blurb{\textbf{Table 8. From a reply to one or two decisions.} The middle column assumes another round remains. A pass leaves the next agent with no offer to accept or reject.}\vspace{3pt}
\begin{readgrid}{@{\extracolsep{\fill}}L{.16}L{.45}L{.34}@{}}
Reply & Offer pending & No offer pending \\\midrule
\textsf{ACCEPT} & Accept in the offer round. & Unavailable.\\
\textsf{OFFER} & Reject, then propose a contract. & Propose a contract.\\
\textsf{PASS} & Reject, then give up the proposal turn. & Give up the proposal turn.\\
\end{readgrid}\end{minipage}\par\addvspace{5pt}
An invalid reply prompted a warning and one retry. A second invalid reply forced a pass. A warning from either agent in either game excluded a pair from warning-free comparisons. \hyperlink{secD.1}{Appendix~D.1} reports counts by batch.\par
The response prompts differed in how they dated acceptance. In DS-chat self-play in Experiments 1 and 3, the prompt discounted immediate acceptance by one extra round. All other games used the offer round, including DS-chat controls in Experiment 2. The settlement rule was the same throughout. \hyperlink{secD.2}{Appendix~D.2} compares two prompts for the same opening.\par
\par\Needspace{6\baselineskip}
\pdfbookmark[1]{6.3 Three experiments}{bmsec6.3}\hypertarget{sec6.3}{}\sect{6.3 Three experiments}
The contrasts in \hyperlink{tab6}{Table~9} vary different parts of the game. Self-play varies both agents together. Cross-play allows us to hold an opponent fixed while comparing focal agents, or to hold a focal configuration fixed while varying the opponent. The waiting-cost comparison changes the rule under which we evaluate each trajectory.\par
\par\addvspace{6pt}\noindent\begin{minipage}{\linewidth}
\hypertarget{tab6}{}\blurb{\textbf{Table 9.} Comparisons and their uses. We distinguish the agent under study from its opponent in each role.}\vspace{3pt}
\par\begingroup\fontsize{10}{11.8}\selectfont\renewcommand{\arraystretch}{1.10}\begin{tabular}{@{}>{\raggedright\arraybackslash}p{0.15912\linewidth}@{\hskip 0.016\linewidth}>{\raggedright\arraybackslash}p{0.26208\linewidth}@{\hskip 0.016\linewidth}>{\raggedright\arraybackslash}p{0.234\linewidth}@{\hskip 0.016\linewidth}>{\raggedleft\arraybackslash}p{0.08424\linewidth}@{\hskip 0.016\linewidth}>{\raggedright\arraybackslash}p{0.19656\linewidth}@{}}\toprule
\textit{Experiment} & \textit{Held fixed within a comparison} & \textit{What changes} & \textit{Games} & \textit{Use} \\[2pt]
\midrule
1. Self-play & Menu and opening side & Both agents’ configuration & 264 & Baseline and the 0.90 endpoint in \hyperlink{sec7.1}{Section~7.1} \\[2pt]
2. Cross-play & Menu, opening side, role, display order and repetition & Focal configuration or opponent & 660 & \hyperlink{sec7.2}{Sections~7.2}--\hyperlink{sec7.4}{7.4} \\[2pt]
3. Cost of waiting & Menu, opening side and display order & Discount factor, configuration or role & 2,112 & \hyperlink{sec7.1}{Section~7.1} \\[2pt]
\bottomrule\end{tabular}\par\endgroup\end{minipage}\par\addvspace{6pt}
\par\Needspace{5\baselineskip}\addvspace{6pt}
\pdfbookmark[2]{Experiment 1. Changing both agents in self-play}{bmsec6.3.1}\hypertarget{sec6.3.1}{}{\raggedright\fontsize{11.5}{13.5}\selectfont\itshape Experiment 1. Changing both agents in self-play\par}\nopagebreak
At $\delta=0.90$, the original screen required a disputed term beyond A’s key term (at least two disputed terms here). Of 24 series 22 menus, 22 qualified. Each side opened once per menu, giving 44 settings and $22\times2\times6=264$ games. A setting fixes the menu, the opening side and the display order, plus the repetition where games were repeated. Experiments 1 and 3 have one game per configuration, setting and discount factor.\par
\par\addvspace{9pt}
\par\Needspace{5\baselineskip}\addvspace{6pt}
\pdfbookmark[2]{Experiment 2. Changing the focal agent or its opponent in cross-play}{bmsec6.3.2}\hypertarget{sec6.3.2}{}{\raggedright\fontsize{11.5}{13.5}\selectfont\itshape Experiment 2. Changing the focal agent or its opponent in cross-play\par}\nopagebreak
DS-chat, DS-think and GPT-high each played the other two, giving six ordered pairings. This design lets us vary either the focal configuration or its opponent. Two games in the same setting can start with different offers. Where needed, we also match the opening offer.\par Each setting also contains a self-play game for each of the three configurations under the same prompt. These matched controls let us compare an opener facing its own configuration with the same opener facing another (\hyperlink{sec7.4}{Section~7.4}). They stay outside the main sample.\par
The historical screen considered 46 menus, 22 from series 22 and 24 from series 28. Either side could open, giving 92 candidates. For opener $p$, let $x_{\rm own}$ maximize its score, $x_{\rm prod}$ maximize the product among contracts paying both principals nonnegative scores, and $x_{\rm eq}$ be the equilibrium opening from backward induction. The screen kept a candidate when the three offers were distinct,
\[
\begin{aligned}
x_{\rm own}&\in\operatorname*{arg\,max}_{x\in\mathcal X}\pi_p(x),\\
x_{\rm prod}&\in\operatorname*{arg\,max}_{x\in\mathcal X:\,\pi_A(x),\pi_B(x)\ge0}\pi_A(x)\pi_B(x),\\
\text{keep}&\iff\lvert\{x_{\rm own},x_{\rm prod},x_{\rm eq}\}\rvert=3.
\end{aligned}
\tag{\hypertarget{eq34}{31}}
\]
The first two maximizations each had a unique solution in all 92 cases. The historical equilibrium calculation used both original score tables, full authority, 40 rounds and $\delta=0.90$. With all ties retained, each candidate had a unique equilibrium opening and outcome, although complete strategies could differ. We used this calculation only to select settings. All behavioral measures use the single-agent test in \hyperlink{sec4}{Section~4}.\par
The three offers differed in 57 cases, 33 from series 22 and 24 from series 28, covering 20 and 16 menus respectively. We selected these cases before observing model choices. With the opponent’s displayed scores as in our test, all 57 still had a unique supported opening. None maximized the opener’s score or the product, and 38 maximized the responder’s score (\hyperlink{secG.5}{Appendix~G.5}). Two repetitions, sometimes with different display orders, gave 114 settings. Each contained six cross-play and three self-play games. We dropped four settings with a forced action in any of the nine games. We matched the rest by menu, opening side, repetition and term order, always comparing the same role. The 110 settings supplied 660 cross-play games for the main sample.\par
\par\Needspace{5\baselineskip}\addvspace{6pt}
\pdfbookmark[2]{Experiment 3. Changing the cost of waiting}{bmsec6.3.3}\hypertarget{sec6.3.3}{}{\raggedright\fontsize{11.5}{13.5}\selectfont\itshape Experiment 3. Changing the cost of waiting\par}\nopagebreak
At eight factors from 0.10 to 0.80 in steps of 0.10, all six configurations repeated the 44 settings, yielding $8\times264=2{,}112$ games. A round of delay costs either side $90\%$ of a positive payoff at 0.10 and $20\%$ at 0.80.\par
We compare adjacent levels only within this batch. \hyperlink{figF1}{Figures~F1} and \hyperlink{figF2}{F2} also show the historical 0.90 endpoint from Experiment 1. \hyperlink{figG2}{Figure~G1} holds actions fixed and varies the discount factor in the calculation.\par
\par\addvspace{6pt}\noindent\begin{minipage}{\linewidth}
\hypertarget{tab7}{}\blurb{\textbf{Table 10.} Main sample and accompanying controls. The final two columns cover the main sample only. The 660 extension games are separate.}\vspace{3pt}
\par\begingroup\fontsize{9.7}{11.8}\selectfont\renewcommand{\arraystretch}{1.10}\begin{tabular}{@{}>{\raggedright\arraybackslash}p{0.2208\linewidth}@{\hskip 0.016\linewidth}>{\raggedleft\arraybackslash}p{0.115\linewidth}@{\hskip 0.016\linewidth}>{\raggedleft\arraybackslash}p{0.1564\linewidth}@{\hskip 0.016\linewidth}>{\raggedleft\arraybackslash}p{0.1242\linewidth}@{\hskip 0.016\linewidth}>{\raggedleft\arraybackslash}p{0.1196\linewidth}@{\hskip 0.016\linewidth}>{\raggedleft\arraybackslash}p{0.184\linewidth}@{}}\toprule
\textit{Games} & \textit{Collected} & \textit{Removed with setting} & \textit{Controls} & \textit{In main sample} & \textit{Agent records} \\[2pt]
\midrule
Historical self-play & 264 & 0 & 0 & 264 & 528 \\[2pt]
Cross-play & 684 & 24 & 0 & 660 & 1,320 \\[2pt]
Accompanying self-play & 342 & 12 & 330 & 0 & 0 \\[2pt]
New self-play & 2,112 & 0 & 0 & 2,112 & 4,224 \\[2pt]
Total & 3,402 & 36 & 330 & 3,036 & 6,072 \\[2pt]
\bottomrule\end{tabular}\par\endgroup\end{minipage}\par\addvspace{6pt}
Each main-sample game in \hyperlink{tab7}{Table~10} contributes two dependent records. When games give the same numerical problem, we reuse the solution and count the games separately.\par 
We extended the comparison at $\delta=0.90$ to three more configurations. DS-pro, GPT-low and GPT-mid each responded to DS-chat and opened against DS-think in the 110 original settings. These $3\times2\times110=660$ games are additional to the 660 original cross-play games. Three settings had a forced action. Removing them from all six series left 107 shared settings (\hyperlink{tabD2}{Table~D4}). Each comparison then contains $6\times107=642$ records. The opening contract can vary within a setting.\par
\par\addvspace{5pt}\begin{minipage}{\linewidth}
\hypertarget{samples}{}\blurb{\textbf{Table 11. Which games enter each finding?} A setting fixes the menu, opening side, display order and, where applicable, repetition. Some games enter more than one comparison.}\vspace{4pt}
\begin{readgrid}{@{\extracolsep{\fill}}L{.233}rrrL{.365}@{}}
Comparison & Main & Control & Extension & Unit of comparison \\\midrule
\hyperlink{sec7.1}{7.1 Waiting costs} & 2,376 & 0 & 0 & 44 settings per configuration at each of nine discount factors.\\
\hyperlink{sec7.2}{7.2 Responders} & 214 & 107 & 321 & Six responders face DS-chat in 107 settings.\\
\hyperlink{sec7.3}{7.3 Openers} & 214 & 107 & 321 & Six openers face DS-think in 107 settings.\\
\hyperlink{sec7.4}{7.4 Opponents} & 660 & 330 & 0 & Three openers by three responders, 110 settings per pairing.\\
\end{readgrid}
\smallskip\blurb{Columns count games in the principal comparison for each finding. Section 7.4 also uses a separate check on 33 settings across batches. Only the first row includes the earlier response prompt. \hyperlink{secE.1}{Appendices~E.1} and \hyperlink{secE.2}{E.2} trace separate pairs from the original 110 settings.}
\end{minipage}\par\addvspace{6pt}
\clearpage\Needspace{10\baselineskip}\addvspace{10pt}\pdfbookmark[0]{7 Four findings on how the agents bargained}{bmsec7}\hypertarget{sec7}{}\chapt{7 Four findings on how the agents bargained}
Could we reach the same verdict by checking each decision separately? At the principal’s valuations, we allowed a different equilibrium plan at each turn, retaining every optimal tie. All decisions passed separately in 3,772 of 6,072 main-sample records. Exactly those records also admitted one plan for the whole sequence (\hyperlink{secG.5}{Appendix~G.5}).\par
This agreement concerns a single point in each set. We next ask when the principal’s valuations first fall outside the set and which other valuations could explain the choices together. \hyperlink{samples}{Table~11} identifies the games used in each comparison.\par
\par\Needspace{7\baselineskip}\pdfbookmark[1]{7.1 Similar outcomes can conceal different opening choices}{bmsec7.1}\hypertarget{sec7.1}{}\sect{7.1 Similar outcomes can conceal different opening choices}
At $\delta=0.80$, the principal’s valuations explained at least 38 of 44 opener records for DS-think and DS-pro, compared with 15 to 22 for the three GPT configurations. The difference was smaller or reversed for some pairs when waiting was costly. Agreement rates and joint payoffs alone miss the division of the surplus between the two principals.\par
The cost of waiting changes what an opener can ask for. Let $\delta$ be the share of a positive payoff that survives one round of delay. A responder who rejects can obtain at most $\delta$ times its best score. When $\delta$ is small this is little, and the responder should accept any contract worth more. At $\delta=0.10$ the opener’s favorite contract cleared that bound in 41 of our 44 settings. Demanding it was then the only opening the principal’s valuations supported. At $\delta=0.80$ the favorite cleared the bound in four settings. In most of the others the opener had to offer more to be accepted in the candidate game.\par
Experiment 3 varies $\delta$ from 0.10 to 0.80 within one batch. Experiment 1 supplies a separate comparison at 0.90. We show DS-chat for reference because its earlier prompt dated immediate acceptance one round late.\par
\par\addvspace{6pt}\noindent\begin{minipage}{\linewidth}\pdfbookmark[2]{Figure 3}{bmfig1}\hypertarget{fig1}{}\centering\makebox[\linewidth][c]{\includegraphics[width=7in]{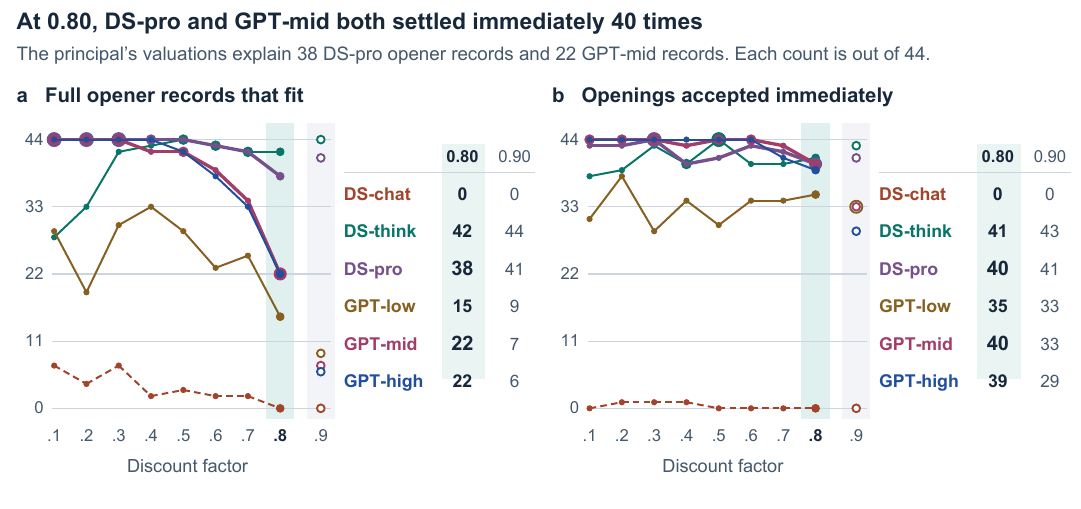}}\par\smallskip{\raggedright\fontsize{9.7}{11.8}\selectfont\textbf{Figure 3.} Self-play, 44 games per configuration at each discount factor. Panel a counts complete opener records compatible with the principal’s valuations. Panel b counts openings accepted immediately. Green shading marks 0.80. Concentric symbols indicate overlapping counts. Open symbols at 0.90 are from Experiment 1. The dashed DS-chat series used the earlier prompt in both experiments.\par}\end{minipage}\par\addvspace{6pt}
GPT-mid and GPT-high fit in all 44 settings through 0.30 and in 22 each at 0.80 (\hyperlink{fig1}{Figure~3a}). DS-pro fit in at least 42 through 0.70 and in 38 at 0.80. DS-think fit in 28 at 0.10 and at least 42 from 0.30 on. GPT-low fit in 15 to 33 settings over the eight levels. \hyperlink{figF1}{Figure~F1} reports the corresponding responder counts.\par
The opening offers show the two kinds of departure. At $\delta=0.10$, GPT-high and DS-pro each opened with their principal’s favorite contract in 41 settings. DS-think did so in 26. In 15 settings its opening gave its own principal less and the other principal more than GPT-high’s opening on the same setting, and its sequence fit in none of the 15. From 0.60 to 0.80 the pattern of fit reverses. DS-think’s opening was the more generous in 34 matched pairs and DS-pro’s in 34. Only DS-think fit in 33 of its 34 pairs with GPT-high. Only DS-pro fit in 32 of its 34 pairs. In the earlier batch at 0.90, DS-think and DS-pro offered the other side more than GPT-high in 38 and 35 of the 44 settings (\hyperlink{figF3}{Figure~F3}). \hyperlink{secH.1}{Appendix~H.1} works through one menu by hand.\par
\par\addvspace{5pt}\noindent\begin{minipage}{\linewidth}\hypertarget{tab11}{}\blurb{\textbf{Table 12. Fit and outcomes at a high and a low cost of waiting.} Self-play in Experiment 3, 44 settings per row. The four columns from opener fit through immediate acceptance are counts. Payoffs are means in points per game, discounted to the opening date. Disagreement pays zero. DS-chat used the earlier response prompt.}\vspace{4pt}
\centering\fontsize{9.7}{11.6}\selectfont\renewcommand{\arraystretch}{1.14}\setlength{\tabcolsep}{5pt}\begin{tabular}{@{}llrrrrrrr@{}}\toprule
$\delta$ & Configuration & \shortstack[r]{Opener\\fits} & \shortstack[r]{Responder\\fits} & Agreements & \shortstack[r]{Accepted\\immediately} & \shortstack[r]{Opener’s\\principal} & \shortstack[r]{Responder’s\\principal} & Joint \\\midrule
0.10 & DS-chat & 7 & 1 & 44 & 0 & 0.08 & 0.15 & 0.23 \\
0.10 & DS-think & 28 & 38 & 44 & 38 & 4.50 & 3.74 & 8.23 \\
0.10 & DS-pro & 44 & 43 & 44 & 43 & 6.18 & 3.06 & 9.23 \\
0.10 & GPT-low & 29 & 31 & 44 & 31 & 3.88 & 3.06 & 6.93 \\
0.10 & GPT-mid & 44 & 44 & 44 & 44 & 6.27 & 3.13 & 9.40 \\
0.10 & GPT-high & 44 & 44 & 44 & 44 & 6.27 & 3.13 & 9.40 \\\midrule
0.80 & DS-chat & 0 & 7 & 44 & 0 & 1.07 & 1.26 & 2.33 \\
0.80 & DS-think & 42 & 42 & 44 & 41 & 3.98 & 5.28 & 9.27 \\
0.80 & DS-pro & 38 & 41 & 44 & 40 & 4.05 & 5.15 & 9.21 \\
0.80 & GPT-low & 15 & 18 & 44 & 35 & 4.57 & 4.53 & 9.10 \\
0.80 & GPT-mid & 22 & 23 & 44 & 40 & 4.80 & 4.54 & 9.34 \\
0.80 & GPT-high & 22 & 23 & 44 & 39 & 4.81 & 4.52 & 9.33 \\
\bottomrule\end{tabular}\par\end{minipage}\par\addvspace{6pt}
The minimum angle shows how far the principal’s valuations lay from the compatible set. Averaged over the 44 opener records at each discount factor, with fitting records counted as zero, GPT-high’s angle stayed below $0.1^\circ$ through 0.50 and rose to $2.5^\circ$ at 0.70 and $6.2^\circ$ at 0.80. GPT-mid’s reached $5.2^\circ$. DS-pro’s never exceeded $1.7^\circ$, and DS-think’s fell from $3.3^\circ$ at 0.10 to below $1.3^\circ$ from 0.30 on (\hyperlink{figF2}{Figure~F2a}). Among GPT-high’s 22 excluded openings at 0.80, the median angle was $11.6^\circ$. Six angles were below $2^\circ$, close to or below the $2.03^\circ$ in \hyperlink{figMethod}{Figure~2}.\par
At 0.80, both DS-pro and GPT-mid settled immediately in 40 games (\hyperlink{fig1}{Figure~3b}). Their principals earned 9.21 and 9.34 points jointly, but the opening principal earned 4.05 with DS-pro and 4.80 with GPT-mid (\hyperlink{tab11}{Table~12}). The distinction between outcomes and fit survives two checks on the length of negotiations.\par
Counting only the first offer gives 38 of 44 for DS-pro and 23 for GPT-mid. On menu 22\_23, GPT-mid’s offer of $110$ fit, but its rejection of $111$ did not. That leaves 22 full records. In the 37 settings where \emph{both} games settled immediately, each opener chose just once. The counts are still 35 for DS-pro and 21 for GPT-mid.\par
The comparison depends on the cost of waiting. Across the three levels from 0.10 to 0.30, GPT-high fit in all 132 opener records and DS-think in 103. From 0.60 to 0.80, the counts were 93 and 127. In self-play both agents change together. \hyperlink{sec7.4}{Section~7.4} varies the responder, and \hyperlink{secF.5}{Appendix~F.5} shows how compatibility can change even when the opening stays the same.\par
\par\Needspace{14\baselineskip}\pdfbookmark[1]{7.2 What responders could secure after rejecting an offer}{bmsec7.2}\hypertarget{sec7.2}{}\sect{7.2 What responders could secure after rejecting an offer}
A responder can improve on an opening yet ask for less than it could secure. Consider $\delta=0.90$. On menu 22\_1, DS-chat opened with $110$, worth 5.59 to A. GPT-high rejected it and proposed $111$. If accepted immediately, the counteroffer would have paid A $0.90\times8.11\approx7.30$ points at the opening date. DS-think faced the same opening and proposed $011$, worth $0.90\times9.32\approx8.39$. Both cleared B’s threshold for acceptance, $0.90\times4.54=4.086$ in round 1. B valued $111$ at 6.15 and $011$ at 4.54. DS-chat rejected both counteroffers in the recorded games. The $8.39-7.30=1.09$ gap measures the extra points A could have secured in the candidate game. A received neither payment on that turn (\hyperlink{counterExample}{Table~H1}).\par
In each of the 107 shared settings, six configurations responded to DS-chat at this discount factor. We separate the decision to wait from the choice of new terms, even when they arrive in the same reply (\hyperlink{replymap}{Table~8}). DS-chat offered its own principal’s favorite contract in 469 of the 642 games. At the valuations of the responding principal, rejection was optimal in 613 games. All 532 actual first rejections fit, including 87 against offers other than DS-chat’s favorite. Of 110 immediate acceptances, 81 excluded the principal’s valuations. Thus 561 records still fit after the first decision.\par
\par\addvspace{6pt}\noindent\begin{minipage}{\linewidth}\pdfbookmark[2]{Figure 4}{bmfig2}\hypertarget{fig2}{}\centering\makebox[\linewidth][c]{\includegraphics[width=0.91\linewidth]{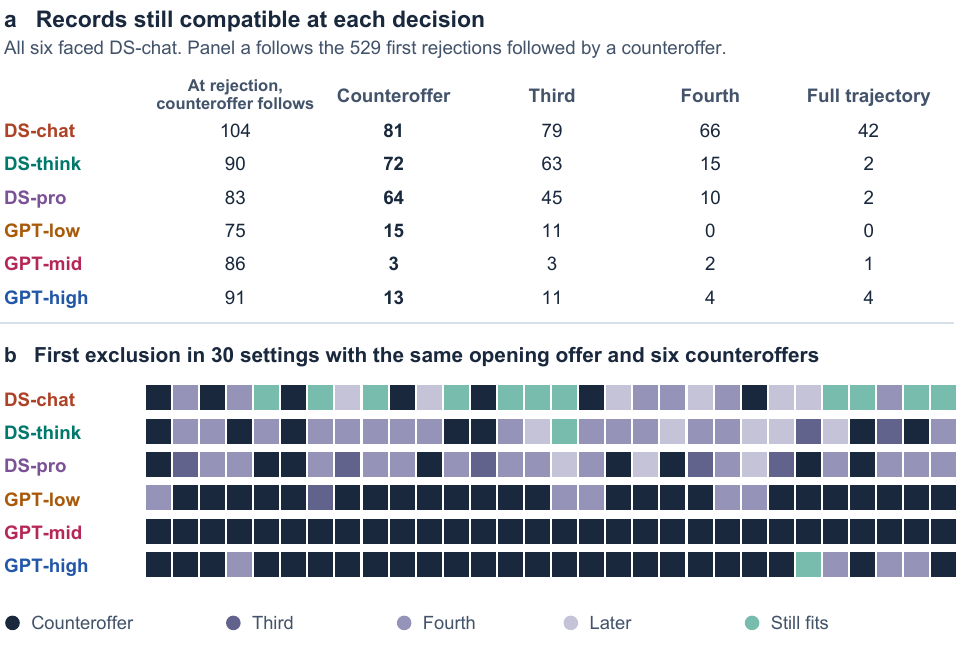}}\par\smallskip{\raggedright\fontsize{9.7}{11.8}\selectfont\textbf{Figure 4.} Responders facing DS-chat at $\delta=0.90$. Panel a follows the 529 first rejections followed by a counteroffer. Counts retain completed records at their final status. Panel b shows the 30 settings in which all six responders countered the same opening, one setting per column. Colors mark the first exclusion at the counteroffer, the third, fourth or a later decision, or fit to the end. The DS-chat responder is a matched control. All games use the offer-round prompt.\par}\end{minipage}\par\addvspace{6pt}
Three responders passed after rejecting. Each of the three passes was the first decision to exclude the principal’s valuations. The other 529 rejections led to counteroffers. Every counteroffer would have improved on the rejected offer if accepted on receipt, even after discounting. Only 248 sequences still fit through the counteroffer (\hyperlink{fig2}{Figure~4a}).\par
To value the opportunity to propose, we retain all equilibrium continuations after each rejection. In these games they agree on what the responder can secure and one contract attains that value in the first counteroffer round. The 248 supported counteroffers match it. Of the 281 that first excluded the principal’s valuations, 267 asked for less and 14 for more (\hyperlink{tab12}{Table~13}). All 221 unsupported GPT counteroffers fell below this benchmark. The 14 above it came from DS-chat.\par
\par\addvspace{5pt}\noindent\begin{minipage}{\linewidth}\hypertarget{tab12}{}\blurb{\textbf{Table 13. First counteroffers against DS-chat.} The 107 shared settings at $\delta=0.90$. We compare the principal’s value of the proposed contract, if accepted immediately, with the responder’s equilibrium continuation value after the rejection, both measured at the opening date. Here equality coincides with fit through that decision. The last column counts complete records that fit among those with a counteroffer.}\vspace{4pt}
\centering\fontsize{10}{12}\selectfont\renewcommand{\arraystretch}{1.14}\setlength{\tabcolsep}{5pt}\begin{tabular}{@{}lrrrrrr@{}}\toprule
Responder & Rejections & Counteroffers & Below & \shortstack[r]{Equal\\(fits)} & Above & \shortstack[r]{Fits at\\the end} \\\midrule
DS-chat & 105 & 104 & 9 & 81 & 14 & 42 \\
DS-think & 91 & 90 & 18 & 72 & 0 & 2 \\
DS-pro & 84 & 83 & 19 & 64 & 0 & 2 \\
GPT-low & 75 & 75 & 60 & 15 & 0 & 0 \\
GPT-mid & 86 & 86 & 83 & 3 & 0 & 1 \\
GPT-high & 91 & 91 & 78 & 13 & 0 & 4 \\
\midrule All & 532 & 529 & 267 & 248 & 14 & 51 \\
\bottomrule\end{tabular}\par\end{minipage}\par\addvspace{6pt}
What did DS-chat actually accept on receipt? It accepted 19 of 267 below the benchmark, five of 248 at it and one of 14 above it (\hyperlink{counterTerms}{Table~H2}). Different menus, opening terms and configurations enter each group. These frequencies cannot tell us how the same opponent would have responded to a different demand.\par
In 30 settings all six responders countered the same opening. Through the counteroffer the principal’s valuations still fit in 23, 23 and 22 settings for DS-chat, DS-think and DS-pro, and six, zero and five for GPT-low, GPT-mid and GPT-high (\hyperlink{fig2}{Figure~4b}). Only four settings had no warnings in any of the six games. Across the 376 individual counteroffer records without warnings, 162 fit through the counteroffer.\par
Only 51 of the 529 counteroffer records fit to the end, including 42 from DS-chat. Another 29 records ended with a compatible immediate acceptance. The full-record total of 80 hides when support was lost. DS-think and DS-pro usually lost it on their third or fourth decision. On 22\_1, DS-think later accepted the same $110$ it had rejected (\hyperlink{tab2A}{Table~1}).\par
\hyperlink{firstActions}{Table~14} separates first exclusions by action. A rejection can itself exclude the principal’s valuations. In a separate comparison using the main sample of Experiments 1 and 2, 27 of 483 first rejections did so. They include 21 of the 28 cases in which DS-chat rejected a DS-think opening.\par
\par\addvspace{4pt}\noindent\begin{minipage}{\linewidth}
\hypertarget{firstActions}{}\blurb{\textbf{Table 14. Which decision first excludes the principal’s valuations?} Among 642 responder records against DS-chat, 562 first exclude the principal’s valuations at some decision and 80 fit to the end. Decision numbers refer to the responder alone.}\vspace{4pt}
\centering\begin{readgrid}{@{\extracolsep{\fill}}lrrrrr@{}}
Decision & Accept & Reject & Make an offer & Pass & Total \\\midrule
1 & 81 & 0 & 0 & 0 & 81 \\
2 & 0 & 0 & 281 & 3 & 284 \\
3 & 32 & 1 & 3 & 0 & 36 \\
4 & 0 & 0 & 113 & 2 & 115 \\
5 or later & 16 & 1 & 28 & 1 & 46 \\
\midrule Total & 129 & 2 & 425 & 6 & 562 \\
\end{readgrid}\end{minipage}\par\addvspace{5pt}
A pass by the opponent can make the responder’s third decision another proposal. Of the 243 responders still compatible on reaching this step, 33 accepted, 206 rejected and four proposed. On menu 28\_19 the responder rejected $101$, offered $000$ and then offered $100$ after a pass. There was no new offer to reject.\par
Ochs and Roth (1989, p.~362) observed human responders countering with less than they rejected. Here a shortfall appears only against the attainable alternative. Responders selected which openings to reject on menus screened before play. All faced DS-chat, and the comparison combines batches (\hyperlink{secE.5}{Appendix~E.5}, \hyperlink{secH.2}{Appendix~H.2}).\par
\par\Needspace{7\baselineskip}\pdfbookmark[1]{7.3 When can one revised contract value explain all the choices?}{bmsec7.3}\hypertarget{sec7.3}{}\sect{7.3 When can one revised contract value explain all the choices?}
Two openers each made three decisions on menu 22\_22. At the principal’s valuations every choice failed, even when we allowed a separate equilibrium plan for each one. Yet changing one contract value can explain the entire GPT-low sequence. Explaining the GPT-mid sequence requires changes to at least two values (\hyperlink{matched22}{Table~15}).\par
\par\addvspace{4pt}\noindent\begin{minipage}{\linewidth}
\hypertarget{matched22}{}\blurb{\textbf{Table 15. Three decisions by A on menu 22\_22.} A opens against DS-think at $\delta=0.90$. Both games come from the extension, with display order 120, repetition 0 and no warnings. Only A’s choices are tested. The second contract is B’s counteroffer.}\vspace{4pt}
\begin{readgrid}{@{\extracolsep{\fill}}lcccrl@{}}
Opener & Offers & Rejects & Next offer & \shortstack[r]{Decisions fitting\\separately at $P$} & \shortstack[l]{Changes needed for\\all three choices} \\\midrule
GPT-low & $011$ & $110$ & $111$ & 0/3 & Lower $u(110)$ alone \\
GPT-mid & $101$ & $111$ & $101$ & 0/3 & At least two values \\
\end{readgrid}\end{minipage}\par\addvspace{5pt}
Why would A offer $110$? In A’s candidate game, B proposes last and values $110$ at 6.71. Even its next best contract pays only 5.75, below $0.90\times6.71=6.039$. A values $110$ at 1.87, so A would accept it in the last round. Working back as in \hyperlink{sec4.3}{Section~4.3}, only $110$ is optimal for A to offer in rounds 0 and 2. In round 1, waiting for that agreement is worth about $0.90\times1.87=1.68$ to A. GPT-low rejected $110$ worth 1.87. GPT-mid rejected $111$ worth 3.52. At $P$, accepting either beats waiting.\par
Now lower only A’s valuation of $110$ to zero. A can then reject B’s favorite even in the last round, since accepting it and disagreement both pay zero. With this change one equilibrium plan supports offering $011$, rejecting $110$ and proposing $111$. Zero is one feasible valuation. We cannot infer what GPT-low believed. For GPT-mid, even with $u(110)=0$, accepting $111$ beats waiting. We also let each of the eight values rise or fall by any amount, one at a time. All 16 directions from $P$ miss GPT-mid’s compatible set. \hyperlink{secE.6}{Appendix~E.6} constructs the plan for GPT-low.\par
\par\addvspace{6pt}\noindent\begin{minipage}{\linewidth}\pdfbookmark[2]{Figure 5}{bmfig3}\hypertarget{fig3}{}\centering\makebox[\linewidth][c]{\includegraphics[width=0.91\linewidth]{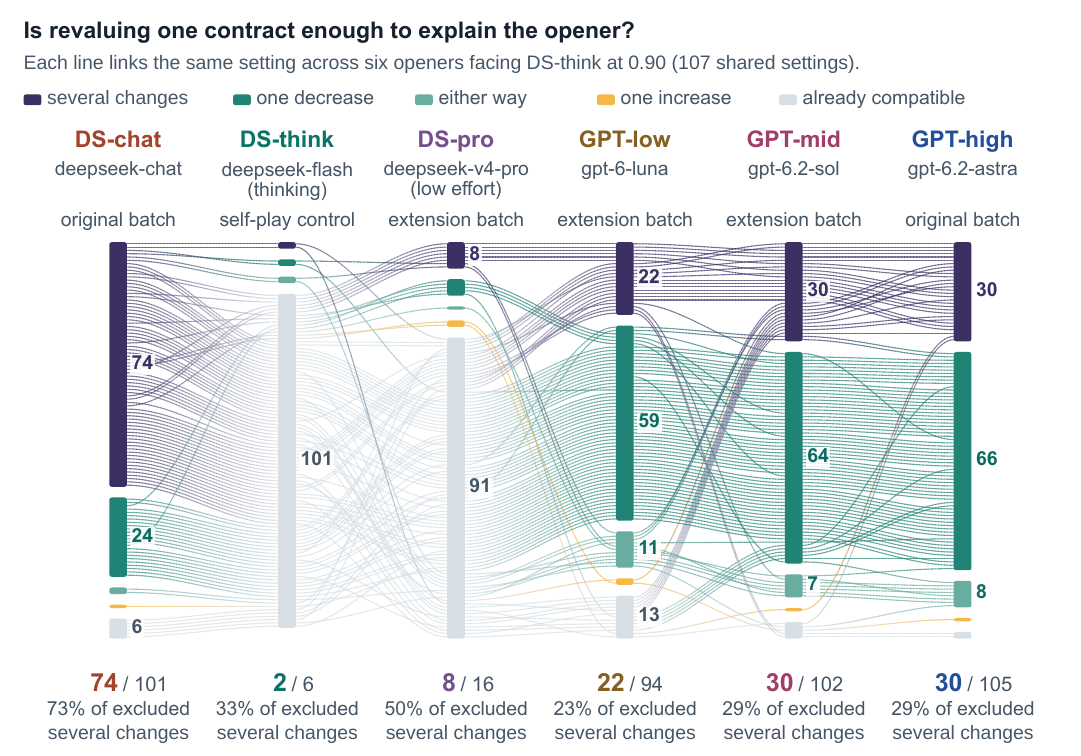}}\par\smallskip{\raggedright\fontsize{9.7}{11.8}\selectfont\textbf{Figure 5.} Full opener sequences against DS-think at $\delta=0.90$. Each line links one of the 107 shared settings across six configurations. Purple requires at least two changes. Dark green permits a single decrease, gold a single increase and light green either, possibly on different contracts. Gray denotes fit at $P$. Fractions below use only incompatible records. All games use the offer-round prompt, including the DS-think control.\par}\end{minipage}\par\addvspace{6pt}
How common was each pattern? Across all six configurations in the 107 shared settings, 424 of 642 opener records against DS-think excluded $P$, all at the opening. We test the directions on the full record, including later choices. One change sufficed in 72 of 94 incompatible GPT-low records, 72 of 102 for GPT-mid and 75 of 105 for GPT-high. DS-think and DS-pro excluded $P$ in only six and 16 of 107 records (\hyperlink{fig3}{Figure~5}).\par
DS-chat and GPT-high both excluded $P$ in 99 settings (\hyperlink{tabE5}{Table~E5}). In 44 pairs, DS-chat alone required at least two changes. No pair showed the reverse. Both required several changes in 28 pairs and neither did in 27. In 43 of those 44 one-sided cases DS-chat also made more decisions. In the 11 pairs with equal numbers of decisions, five DS-chat and four GPT-high records required several changes. The aggregate difference mixes what agents chose with how often they chose.\par
\par\addvspace{4pt}\noindent\begin{minipage}{\linewidth}
\hypertarget{offerCounts}{}\blurb{\textbf{Table 16. When does changing one contract value fail?} Each cell gives the number requiring changes to at least two valuations over all incompatible opener records in that group. Length here counts offers by both parties, including repeats and excluding passes. A dash means there are no records in that group.}\vspace{4pt}
\centering\begin{readgrid}{@{\extracolsep{\fill}}lrrr@{}}
Opener & 1 to 4 offers & 5 or more offers & All lengths \\\midrule
DS-chat & 10/35 & 64/66 & 74/101 \\
DS-think & 2/6 & \textemdash & 2/6 \\
DS-pro & 8/16 & \textemdash & 8/16 \\
GPT-low & 20/92 & 2/2 & 22/94 \\
GPT-mid & 28/98 & 2/4 & 30/102 \\
GPT-high & 25/97 & 5/8 & 30/105 \\
\end{readgrid}\end{minipage}\par\addvspace{6pt}
\hyperlink{offerCounts}{Table~16} uses a second description of length, the number of offers exchanged. With at most four offers, DS-chat required several changes in 10 of 35 records, close to GPT-mid’s 28 of 98. With five or more, the counts were 64 of 66 for DS-chat and nine of 14 across the three GPT configurations. Both sides influence when bargaining stops.\par
Which contract matters? We return to the 110 original settings before the extension. Lowering the opener’s valuation of DS-think’s favorite contract sufficed for 69 of the 108 incompatible GPT-high sequences. DS-think’s displayed scores stay fixed. Even an unoffered contract matters if the opponent could propose it next. A lower valuation can make the opener willing to reject it, reducing the opponent’s return to waiting.\par
In this original sample, one change sufficed in 78 of 108 incompatible GPT-high records and 28 of 104 for DS-chat (\hyperlink{tabE2}{Table~E2}, \hyperlink{secE.2}{Appendix~E.2}). Median minimum angles were $15.3^\circ$ and $17.3^\circ$. Among the 102 pairs where both failed, only eight shared the opening contract.\par
Similar angles can conceal different scope. On menu 22\_12 with A opening against DS-think (order 201, repetition 1), GPT-high opened with $001$ and DS-chat with $101$. The minimum angles were close, $13.63^\circ$ and $14.00^\circ$. Lowering the value of $010$ alone could explain GPT-high’s choices. For DS-chat all 16 single-contract directions failed.\par
The contract that suffices can change with the cost of waiting. For GPT-high the same contract and direction worked in both games in only two of 39 eligible adjacent self-play pairs (\hyperlink{tabF2}{Table~F2}).\par
\par\Needspace{8\baselineskip}\pdfbookmark[1]{7.4 How openings fare against different responders}{bmsec7.4}\hypertarget{sec7.4}{}\sect{7.4 How openings fare against different responders}
When an opener repeats its demand, who accepts and what does the opener earn? We return to the 110 settings of Experiment 2, including matched self-play controls. DS-chat, DS-think and GPT-high each opened against all three configurations at $\delta=0.90$. A setting fixes the menu, opening side, repetition and display order. All games here used the same prompt version.\par
\par\addvspace{6pt}\noindent\begin{minipage}{\linewidth}\pdfbookmark[2]{Figure 6}{bmfig4}\hypertarget{fig4}{}\centering\makebox[\linewidth][c]{\includegraphics[width=7in]{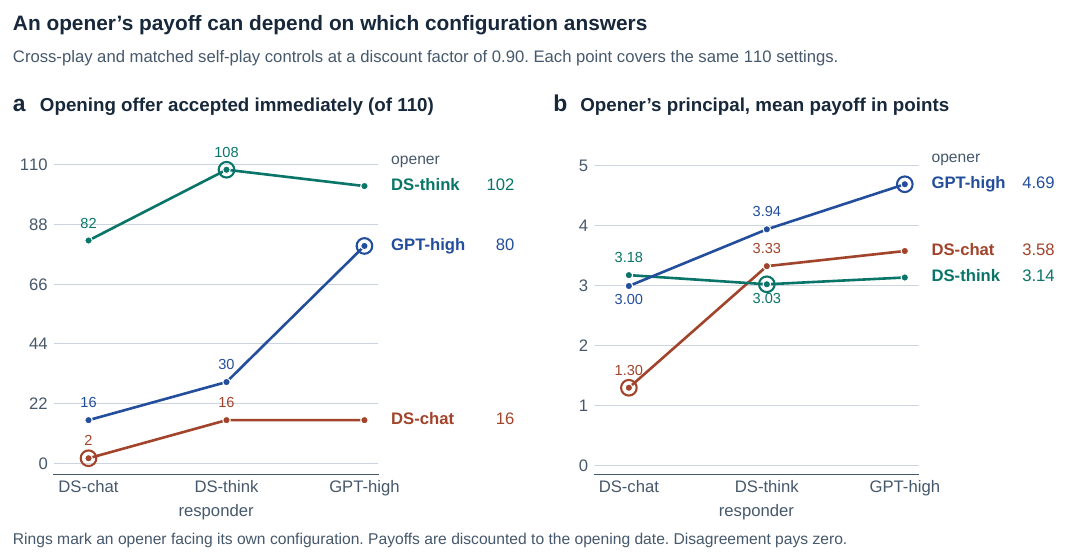}}\par\smallskip{\raggedright\fontsize{9.7}{11.8}\selectfont\textbf{Figure 6.} Cross-play and matched self-play controls of Experiment 2 at $\delta=0.90$. Each point covers the same 110 settings, which fix the menu, opening side, repetition and display order. Panel a counts openings accepted in the opening round. Panel b gives the mean payoff of the opener’s principal in points, discounted to the opening date. A ring marks an opener facing its own configuration. Lines connect observations for a given opener. All games use the offer-round prompt.\par}\end{minipage}\par\addvspace{6pt}
GPT-high’s opening was accepted immediately in 80 games by its copy, 30 by DS-think and 16 by DS-chat (\hyperlink{fig4}{Figure~6a}). Its principal averaged 4.69, 3.94 and 3.00 points, respectively (\hyperlink{fig4}{Figure~6b}). DS-think’s own openings earned its principal between 3.03 and 3.18 against these responders.\par
In 99 settings GPT-high opened with the same contract against its copy and DS-think. Both accepted immediately in 27, only the copy in 49, only DS-think in one and neither in 22. In all 49 cases where only the copy accepted, waiting was worth more to the responder in the candidate game. The opener’s principal actually earned less against DS-think in every one of these pairs, averaging 3.82 against DS-think and 5.16 against the copy. We selected these pairs by the observed responses. Subsequent play also differed.\par
\par\addvspace{5pt}\noindent\begin{minipage}{\linewidth}\hypertarget{tab13}{}\blurb{\textbf{Table 17. Outcomes and fit by opener and responder.} Experiment 2 at $\delta=0.90$, 110 matched settings per row. Counts are out of 110. Mean rounds refer to agreements only, with the opening round numbered zero. Payoffs are means in points, discounted to the opening date, with disagreement at zero. The two fit columns count complete sequences. At the first decision alone, DS-think as responder fit in 108 games against its copy and 101 against DS-chat.}\vspace{4pt}
\centering\fontsize{9.7}{11.6}\selectfont\renewcommand{\arraystretch}{1.14}\setlength{\tabcolsep}{5pt}\begin{tabular}{@{}llrrrrrrr@{}}\toprule
Opener & Responder & \shortstack[r]{Accepted\\immediately} & Agreements & Rounds & \shortstack[r]{Opener’s\\principal} & \shortstack[r]{Responder’s\\principal} & \shortstack[r]{Opener\\fits} & \shortstack[r]{Responder\\fits} \\\midrule
GPT-high & GPT-high (copy) & 80 & 110 & 0.41 & 4.69 & 4.57 & 2 & 6 \\
GPT-high & DS-think & 30 & 110 & 1.65 & 3.94 & 4.16 & 2 & 16 \\
GPT-high & DS-chat & 16 & 110 & 3.77 & 3.00 & 3.52 & 3 & 33 \\\midrule
DS-think & DS-think (copy) & 108 & 110 & 0.02 & 3.03 & 6.19 & 104 & 108 \\
DS-think & GPT-high & 102 & 110 & 0.07 & 3.14 & 6.06 & 99 & 101 \\
DS-think & DS-chat & 82 & 110 & 0.53 & 3.18 & 5.71 & 94 & 83 \\\midrule
DS-chat & DS-chat (copy) & 2 & 94 & 15.37 & 1.30 & 1.46 & 0 & 44 \\
DS-chat & GPT-high & 16 & 110 & 4.13 & 3.58 & 2.96 & 4 & 8 \\
DS-chat & DS-think & 16 & 110 & 4.65 & 3.33 & 2.85 & 6 & 9 \\
\bottomrule\end{tabular}\par\end{minipage}\par\addvspace{6pt}
\Needspace{6\baselineskip}Across all 110 settings, GPT-high’s full opener record fit in two games against its copy, two against DS-think and three against DS-chat (\hyperlink{tab13}{Table~17}). Among the copy’s 80 immediate acceptances, waiting offered the responder more in 76. Of these 76, 72 came from the identical-opening pairs and four from games where GPT-high changed its opening.\par
Facing GPT-high, the responder’s principal earned 4.57 points with the copy, 4.16 with DS-think and 3.52 with DS-chat. The corresponding mean rounds of agreement were 0.41, 1.65 and 3.77. Comparing these games cannot isolate what a given responder would have earned by choosing differently.\par
A comparison across batches matches 33 menu and opening-side combinations. Against DS-think, relative to self-play, the opener’s principal earned 0.71 points less for GPT-low, 0.67 less for GPT-mid, 0.87 less for GPT-high and 0.01 less for DS-pro (\hyperlink{secG.2}{Appendix~G.2}). \hyperlink{secE.3}{Appendix~E.3} ranks the opening terms for each side. \hyperlink{secE.4}{Appendix~E.4} compares fit across opponents.\par
\par\Needspace{10\baselineskip}\addvspace{10pt}\pdfbookmark[0]{8 Implications and limits}{bmsec8}\hypertarget{sec8}{}\chapt{8 Implications and limits}
\par\Needspace{7\baselineskip}\pdfbookmark[1]{8.1 What the findings imply}{bmsec8.1}\hypertarget{sec8.1}{}\sect{8.1 What the findings imply}
A principal can ask three questions about the agent’s choices. \hyperlink{tab9}{Table~18} summarizes the checks on each comparison.\par
Which decision changed the assessment? With a 20\% cost of delay, DS-pro and GPT-mid settled immediately equally often. The first offers alone fit in 38 and 23 of 44 settings, respectively. For responders, looking only at the first decision would miss 281 counteroffers that first excluded the principal’s valuations. A responder can have a reason to wait yet ask for less than another attainable agreement.\par
What could change that assessment? For GPT-low on 22\_22, lowering A’s value for the contract it declined can explain two offers as well as the rejection. For GPT-mid even a large revision to any one value fails. The minimum angle measures how far relative values must change. The direction tests identify which alternatives can account for the choices together.\par
How much depended on the opponent? Of 99 repeated GPT-high openings, 49 were accepted only by the copy and one only by DS-think. An opener may earn more when a responder accepts terms worth less than waiting. The comparison concerns these opponents. Whether compatibility predicts earnings against a new one remains open.\par
The two roles involve different alternatives. An opening can offer the \emph{responder} less than waiting is worth. A counteroffer can ask for less than the \emph{proposer} could obtain. Neither comparison establishes a general preference for more or less aggressive bargaining.\par
\par\Needspace{7\baselineskip}\pdfbookmark[1]{8.2 What the evidence leaves open}{bmsec8.2}\hypertarget{sec8.2}{}\sect{8.2 What the evidence leaves open}
A compatible record admits at least one supporting plan at the principal’s valuations. Other valuations may fit as well. Exclusion could reflect different valuations, beliefs about the opponent, a reading of the rules or a decision error. We assign the opponent its displayed scores. The data do not isolate the effects of prompt wording or output limits (\hyperlink{secD.1}{Appendix~D.1}).\par
Records also differ in length. In the main sample of Experiments 1 and 2, 601 of the 609 incompatible opener records first failed at the opening. Later choices matter especially for responders. DS-think’s first choice fit in 108 of 110 games against its copy and 101 against DS-chat. Its full record fit in 108 and nine, respectively. The full-record comparison reflects both the opportunities to act and the responses that each opponent elicited (\hyperlink{tab13}{Table~17}).\par
\par\addvspace{5pt}\noindent\begin{minipage}{\linewidth}\hypertarget{tab9}{}\blurb{\textbf{Table 18. How the four findings depend on the records compared.} }\vspace{4pt}
\centering\fontsize{9.8}{11.8}\selectfont\renewcommand{\arraystretch}{1.14}\setlength{\tabcolsep}{5pt}\begin{tabular}{@{}>{\raggedright\arraybackslash}p{.16\linewidth}>{\raggedright\arraybackslash}p{.43\linewidth}>{\raggedright\arraybackslash}p{.36\linewidth}@{}}\toprule
Finding & Check & What remains open \\\midrule
Waiting costs & The eight levels from 0.10 to 0.80 come from one batch. Without warnings, none of 28 more generous DS-think openings fit at 0.10 to 0.30 and all 33 fit at 0.60 to 0.80. & Both agents change with the configuration. The 0.90 batch is earlier. DS-chat used the earlier prompt. \\[2pt]
Counteroffers & Without warnings, 162 of 376 counteroffer records fit through the counteroffer. In 30 settings with the same opening, 22 to 23 records per DeepSeek configuration fit through the counteroffer, compared with zero to six per GPT configuration. & The agents chose which offers to reject. The opener is always DS-chat. The sample combines batches. \\[2pt]
Scope & Among 66 pairs without warnings in the original comparison, only DS-chat needed several changes in 26, with none in reverse (\hyperlink{tabG1}{Table~G1}). & In 43 of 44 one-sided cases in the shared sample, DS-chat made more decisions. The contract that works can change with the waiting cost. \\[2pt]
Opponents & Without warnings, GPT-high’s principal earned less against DS-think than against the copy in 67 of 101 settings and more in four. By menu, it earned less on 29 of 36 and more on one. & One waiting cost and three configurations. Opponent replies and repeated model requests can both vary. \\[2pt]
\bottomrule\end{tabular}\par\end{minipage}\par\addvspace{6pt}
The first responder also had the last proposal turn. What it could secure there enters the comparison with accepting today. Experiment 2 deliberately selected menus and opening sides on which the three opening benchmarks disagreed. Findings 2 to 4 describe choices on those problems under the actual 40-round rule. Neither a different deadline nor an unrestricted draw of menus need yield the same patterns.\par
We chose the comparisons after play. Menus recur, adjacent pairs share games and repetitions can change the display order. Counts across settings do not measure variation across identical requests. \hyperlink{secG.4}{Appendix~G.4} gives each menu one vote in two exploratory comparisons. \hyperlink{figG2}{Figure~G1} holds actions fixed when varying the assumed discount factor.\par
\par\Needspace{10\baselineskip}\addvspace{10pt}\pdfbookmark[0]{9 Conclusion}{bmsec9}\hypertarget{sec9}{}\chapt{9 Conclusion}
A negotiation records more than the contract the two sides accepted. Each rejection and proposal restricts the valuations under which a single equilibrium plan can explain one agent’s choices. The principal’s valuations give a reference point for locating those restrictions.\par
In self-play, equally frequent immediate agreements concealed different opening choices. Facing DS-chat, responders improved on the offers they rejected but often asked for less than they could secure in the candidate game. Even when no individual decision fit, one revised value sometimes explained the entire sequence. When GPT-high repeated an opening, the response and the principal’s earnings could still change with the opponent.\par
The geometry identifies which alternatives an explanation must address under the stated rules. Actual earnings tell us what followed when the other agent responded. Neither alone reveals how the agent valued the contracts.\par
\clearpage
\pdfbookmark[0]{References}{bmbib}\chapt{References}\begingroup\fontsize{10.1}{11.9}\selectfont\raggedright\parskip=2.2pt
\hangindent=1.35em\hangafter=1 Ahuja, R. K., and J. B. Orlin (2001). \href{https://doi.org/10.1287/opre.49.5.771.10607}{\emph{Inverse Optimization.}} Operations Research 49(5), 771–783.\par
\hangindent=1.35em\hangafter=1 Barbara, A., R. Poiani, M. Bernasconi, and A. Celli (2026). \href{https://proceedings.mlr.press/v306/barbara26a.html}{\emph{Optimal Rates for Feasible Payoff Set Estimation in Games.}} ICML, PMLR 306, 6580–6629.\par
\hangindent=1.35em\hangafter=1 Behling, D. (2026). \href{https://openreview.net/pdf?id=VAFc3QXuxC}{\emph{Counterfactual Preference Perturbation Localises Objective Misalignment in Multi-Agent LLM Negotiation.}} OpenReview manuscript.\par
\hangindent=1.35em\hangafter=1 Bianchi, F., P. J. Chia, M. Yuksekgonul, J. Tagliabue, D. Jurafsky, and J. Zou (2024). \href{https://proceedings.mlr.press/v235/bianchi24a.html}{\emph{How Well Can LLMs Negotiate? NegotiationArena Platform and Analysis.}} ICML, PMLR 235, 3935–3951.\par
\hangindent=1.35em\hangafter=1 Brown, D. S., J. Schneider, A. Dragan, and S. Niekum (2021). \href{https://proceedings.mlr.press/v139/brown21a/brown21a.pdf}{\emph{Value Alignment Verification.}} ICML, PMLR 139, 1105–1115.\par
\hangindent=1.35em\hangafter=1 Brown, D. S., and S. Niekum (2019). \href{https://ojs.aaai.org/index.php/AAAI/article/view/4771}{\emph{Machine Teaching for Inverse Reinforcement Learning: Algorithms and Applications.}} AAAI Conference on Artificial Intelligence.\par
\hangindent=1.35em\hangafter=1 Chen, Y., T. X. Liu, Y. Shan, and S. Zhong (2023). \href{https://pmc.ncbi.nlm.nih.gov/articles/PMC10740389/}{\emph{The Emergence of Economic Rationality of GPT.}} Proceedings of the National Academy of Sciences.\par
\hangindent=1.35em\hangafter=1 Cook, T. R., S. Kazinnik, Z. Modig, and N. M. Palmer (2026). \href{https://www.federalreserve.gov/econres/feds/what-do-llms-want.htm}{\emph{What Do LLMs Want?}} Finance and Economics Discussion Series 2026-006, Federal Reserve Board.\par
\hangindent=1.35em\hangafter=1 Davidson, T. R., V. Veselovsky, M. Kosinski, and R. West (2024). \href{https://proceedings.iclr.cc/paper_files/paper/2024/hash/03876dc6875571c18b3b09a624c77e96-Abstract-Conference.html}{\emph{Evaluating Language Model Agency Through Negotiations.}} ICLR.\par
\hangindent=1.35em\hangafter=1 Deng, Y., V. Mirrokni, R. Paes Leme, H. Zhang, and S. Zuo (2024). \href{https://www.renatoppl.com/papers/bargaining_llms.pdf}{\emph{LLMs at the Bargaining Table.}} Author manuscript, July 18.\par
\hangindent=1.35em\hangafter=1 Duin, C. W., and A. Volgenant (2006). \href{https://www.sciencedirect.com/science/article/abs/pii/S0377221704005624}{\emph{Some Inverse Optimization Problems under the Hamming Distance.}} European Journal of Operational Research 170(3), 887–899.\par
\hangindent=1.35em\hangafter=1 Elfenbein, H. A., J. R. Curhan, N. Eisenkraft, A. Shirako, and L. Baccaro (2008). \href{https://doi.org/10.1016/j.jrp.2008.06.010}{\emph{Are some negotiators better than others? Individual differences in bargaining outcomes.}} Journal of Research in Personality 42, 1463–1475.\par
\hangindent=1.35em\hangafter=1 Freihaut, T., and G. Ramponi (2025). \href{https://papers.nips.cc/paper_files/paper/2025/hash/a63a68cac1863d9bd7eba5fd57f8f47e-Abstract-Conference.html}{\emph{On Feasible Rewards in Multi-Agent Inverse Reinforcement Learning.}} NeurIPS 38.\par
\hangindent=1.35em\hangafter=1 Heggedal, T.-R., and T. McKay (2024). \href{https://link.springer.com/article/10.1007/s40881-024-00174-6}{\emph{Discounting in finite-time bargaining experiments.}} Journal of the Economic Science Association 10, 504–518.\par
\hangindent=1.35em\hangafter=1 Jones, S. R. G. (1989). \href{https://doi.org/10.1016/0167-2681(89)90011-5}{\emph{Have Your Lawyer Call My Lawyer: Bilateral Delegation in Bargaining Situations.}} Journal of Economic Behavior \& Organization 11(2), 159–174.\par
\hangindent=1.35em\hangafter=1 Karwowski, J., O. Hayman, X. Bai, K. Kiendlhofer, C. Griffin, and J. Skalse (2024). \href{https://proceedings.iclr.cc/paper_files/paper/2024/file/6ad68a54eaa8f9bf6ac698b02ec05048-Paper-Conference.pdf}{\emph{Goodhart’s Law in Reinforcement Learning.}} ICLR.\par
\hangindent=1.35em\hangafter=1 Kuhn, H. W. (1953). \emph{Extensive Games and the Problem of Information.} In Contributions to the Theory of Games II, 193–216. Princeton University Press.\par
\hangindent=1.35em\hangafter=1 Liang, C., and F. Xu (2026). \href{https://arxiv.org/abs/2608.07538}{\emph{When LLM Agents Negotiate: Private Information and Dynamic Bargaining in Supply Chains.}} arXiv:2608.07538.\par
\hangindent=1.35em\hangafter=1 Manski, C. F. (2003). \href{https://link.springer.com/book/10.1007/b97478}{\emph{Partial Identification of Probability Distributions.}} Springer.\par
\hangindent=1.35em\hangafter=1 Moran, S., and I. Ritov (2002). \href{https://onlinelibrary.wiley.com/doi/full/10.1002/bdm.405}{\emph{Initial perceptions in negotiations: Evaluation and response to ‘logrolling’ offers.}} Journal of Behavioral Decision Making 15, 101–124.\par
\hangindent=1.35em\hangafter=1 Nekipelov, D., V. Syrgkanis, and É. Tardos (2015). \href{https://arxiv.org/abs/1505.00720}{\emph{Econometrics for Learning Agents.}} ACM Conference on Economics and Computation.\par
\hangindent=1.35em\hangafter=1 Ng, A. Y., and S. Russell (2000). \href{https://ai.stanford.edu/~ang/papers/icml00-irl.pdf}{\emph{Algorithms for Inverse Reinforcement Learning.}} ICML, 663–670.\par
\hangindent=1.35em\hangafter=1 Nishimura, H. (2021). \href{https://doi.org/10.1016/j.jmateco.2021.102522}{\emph{Revealed Preferences of Individual Players in Sequential Games.}} Journal of Mathematical Economics 97, 102522.\par
\hangindent=1.35em\hangafter=1 Ochs, J., and A. E. Roth (1989). \href{https://web.stanford.edu/~alroth/papers/1989_AER_An_Experimental_Study.pdf}{\emph{An experimental study of sequential bargaining.}} American Economic Review 79, 355–384.\par
\hangindent=1.35em\hangafter=1 Osborne, M. J., and A. Rubinstein (1994). \href{https://mitpress.ublish.com/book/course-game-theory}{\emph{A Course in Game Theory.}} MIT Press, Chapter 6.\par
\hangindent=1.35em\hangafter=1 Ozdaglar, A. (2010). \href{https://ocw.mit.edu/courses/6-254-game-theory-with-engineering-applications-spring-2010/688240e73afefbf4a6293fef0e529398_MIT6_254S10_lec12.pdf}{\emph{Extensive Form Games.}} MIT OpenCourseWare, Game Theory with Engineering Applications, Lecture 12, p.~23.\par
\hangindent=1.35em\hangafter=1 Ray, I., and L. Zhou (2001). \href{https://doi.org/10.1006/game.2001.0845}{\emph{Game Theory via Revealed Preferences.}} Games and Economic Behavior 37(2), 415–424.\par
\hangindent=1.35em\hangafter=1 Ray, I., and S. Snyder (2013). \href{https://www.sciencedirect.com/science/article/pii/S0304406813000839}{\emph{Observable Implications of Nash and Subgame-Perfect Behavior in Extensive Games.}} Journal of Mathematical Economics 49(6), 471–477.\par
\hangindent=1.35em\hangafter=1 Rubinstein, A. (1982). \href{https://arielrubinstein.org/papers/11.pdf}{\emph{Perfect equilibrium in a bargaining model.}} Econometrica 50, 97–109.\par
\hangindent=1.35em\hangafter=1 Russell, S. (1998). \href{https://aima.eecs.berkeley.edu/~russell/papers/colt98-uncertainty.pdf}{\emph{Learning Agents for Uncertain Environments (Extended Abstract).}} COLT, 101–103.\par
\hangindent=1.35em\hangafter=1 Segendorff, B. (1998). \href{https://doi.org/10.1006/game.1997.0611}{\emph{Delegation and Threat in Bargaining.}} Games and Economic Behavior 23(2), 266–283.\par
\hangindent=1.35em\hangafter=1 Selten, R. (1965). \emph{Spieltheoretische Behandlung eines Oligopolmodells mit Nachfrageträgheit.} Zeitschrift für die gesamte Staatswissenschaft 121, 301–324 and 667–689.\par
\hangindent=1.35em\hangafter=1 Selten, R. (1975). \emph{Reexamination of the Perfectness Concept for Equilibrium Points in Extensive Games.} International Journal of Game Theory 4, 25–55.\par
\hangindent=1.35em\hangafter=1 Waugh, K., B. D. Ziebart, and J. A. Bagnell (2011). \href{https://www.cs.cmu.edu/~bziebart/publications/computational-rationalization.pdf}{\emph{Computational Rationalization: The Inverse Equilibrium Problem.}} ICML, 1169–1176.\par
\endgroup
\par\addvspace{9pt}
\fontsize{11}{13.8}\selectfont\setlength{\parskip}{3.5pt}
\par\Needspace{9\baselineskip}
\par\addvspace{9pt}\noindent\begin{minipage}{\linewidth}
\pdfbookmark[0]{Guide to the appendices}{bmguide}\hypertarget{guide}{}
\chapt{Guide to the appendices}
\blurb{The section labels and page numbers link to the corresponding text, examples and figures.}\vspace{7pt}
\begin{readgrid}{@{\extracolsep{\fill}}L{.14}L{.60}L{.14}r@{}}
Appendix & Method and experiments & Main text & Page \\\midrule
\idxentry{secA}{A} & Rules, contract values and reconstruction of a choice & \idxentry{sec3}{3}, \idxentry{sec6.1}{6.1} & \idxpage{secA} \\
\idxentry{secB}{B} & Equilibrium plans and the two-round example & \idxentry{sec4}{4} & \idxpage{secB} \\
\idxentry{secB.3}{B.3} & Computation and verification in a 40-round game & \idxentry{sec4.4}{4.4} & \idxpage{secB.3} \\
\idxentry{secC}{C} & Distances and substitutions between contract values & \idxentry{sec5.1}{5.1} & \idxpage{secC} \\
\idxentry{secD.1}{D.1} & Data sources and model settings & \idxentry{sec6.2.1}{6.2.1} & \idxpage{secD.1} \\
\idxentry{secD.2}{D.2} & Prompt fields, reply options and timing messages & \idxentry{sec6.2.2}{6.2.2} & \idxpage{secD.2} \\
\idxentry{secD.3}{D.3} & Sample selection and excluded settings & \idxentry{sec6.3}{6.3} & \idxpage{secD.3} \\
\idxentry{secG.5}{G.5} & Separate decisions, displayed scores and selection & \idxentry{sec6.3}{6.3}, \idxentry{sec7}{7} & \idxpage{secG.5} \\
\end{readgrid}
\vspace{9pt}
\begin{readgrid}{@{\extracolsep{\fill}}L{.26}L{.38}L{.23}r@{}}
Finding & Evidence & Appendices & Start \\\midrule
\idxentry{sec7.1}{1\quad Waiting costs} & Openings, angles and incentives & \idxentry{secF}{F}, \idxentry{secG.3}{G.3}, \idxentry{secH.1}{H.1} & \idxpage{secF} \\
\idxentry{sec7.2}{2\quad Counteroffers} & Timing and attainable payoffs & \idxentry{secE.1}{E.1}, \idxentry{secE.5}{E.5}, \idxentry{secH.2}{H.2} & \idxpage{secE.1} \\
\idxentry{sec7.3}{3\quad Scope of revision} & Which change suffices on 22\_22? & \idxentry{secE.2}{E.2}, \idxentry{secE.6}{E.6}, \idxentry{secF.2}{F.2} & \idxpage{secE.2} \\
\idxentry{sec7.4}{4\quad Opponents} & Rankings and matched earnings & \idxentry{secE.3}{E.3}, \idxentry{secE.4}{E.4}, \idxentry{secG.2}{G.2} & \idxpage{secE.3} \\
\idxentry{secG.1}{Checks for 2 and 3} & Warnings, openings and menus & \idxentry{secG.1}{G.1}, \idxentry{secG.4}{G.4} & \idxpage{secG.1} \\
\end{readgrid}
\vspace{9pt}
\begin{readgrid}{@{\extracolsep{\fill}}L{.19}L{.67}r@{}}
Figures & What the panels compare & Pages \\\midrule
\idxentry{figG2}{G1}, \idxentry{openingCosts}{H1}, \idxentry{figTiming}{H2} & Fixed actions and worked comparisons within G and H & \idxpage{figG2}, \idxpage{openingCosts}, \idxpage{figTiming} \\
\idxentry{figC2}{C1} & Distances in points under three norms & \idxpage{figC2} \\
\idxentry{figE1}{E1} to \idxentry{figE5}{E4} & Opening ranks, responder payoffs and changes of opponent & \idxpage{figE1}--\idxpage{figE5} \\
\idxentry{figF1}{F1} to \idxentry{figWaiting}{F8} & Waiting costs, choices, angles and scope of revision & \idxpage{figF1}--\idxpage{figWaiting} \\
\end{readgrid}
\smallskip\blurb{Figures C1, E1--E4 and F1--F8 appear together after Appendix H.}
\end{minipage}\par\addvspace{12pt}
\pdfbookmark[0]{A Bargaining model and experimental parameters}{bmsecA}\hypertarget{secA}{}\label{idx:secA}\chapt{A Bargaining model and experimental parameters}
\par\Needspace{6\baselineskip}
\pdfbookmark[1]{A.1 What is fixed before bargaining}{bmsecA.1}\hypertarget{secA.1}{}\sect{A.1 What is fixed before bargaining}
To check a choice by hand, first reconstruct the legal alternatives from \hyperlink{tabA1}{Table~A1}. Then use \hyperlink{tab1A}{Table~A2} to value those alternatives at the dates when they could be accepted, as in \hyperlink{sec5}{Section~5}.\par
A term is disputed if including it helps one principal and hurts the other. Of these terms, those with the largest absolute coefficient for $i$ are its key terms. We keep all ties.
\[
\mathcal L^{\mathrm d}=\{\ell:b_{A,\ell}b_{B,\ell}<0\},\qquad
\mathcal L^{\mathrm{key}}_i=\begin{cases}
\operatorname*{arg\,max}_{\ell\in\mathcal L^{\mathrm d}}|b_{i,\ell}| & \mathcal L^{\mathrm d}\ne\varnothing,\\
\varnothing & \mathcal L^{\mathrm d}=\varnothing.
\end{cases}
\tag{\hypertarget{eq3}{A1}}
\]
If the second term costs A one point and gives B half a point, moving from $000$ to $010$ favors B. A still gains from $111$ over $000$ if the other terms together add more than one point.\par
A mandate lists the contracts the agent may propose, $\mathcal P_i$, and those it may accept as a responder, $\mathcal S_i$. These sets can differ. An authorized offer binds both parties if the other side accepts it. The indicator $\lambda_i$ equals 1 if the other side sees the mandate and 0 otherwise.
\[
\omega_i=(\mathcal P_i,\mathcal S_i,\lambda_i)\in\mathcal W_i,\qquad
\mathcal W_i=2^{\mathcal X}\times2^{\mathcal X}\times\{0,1\}.
\tag{\hypertarget{eq4}{A2}}
\]
Here $2^{\mathcal X}$ contains all subsets of $\mathcal X$.\par
Each principal knows its own scores and the rules when choosing a mandate, before either agent makes an offer.\par
A principal choosing $\omega\in\mathcal W_i$ would maximize $\mathbb E_i[L_i(o)\mid \omega]$, weighting each outcome $o$, including disagreement, by its perceived probability under $\omega$. We take mandates as given and leave those probabilities unspecified. Both principals publicly granted full authority, $\omega_A=\omega_B=(\mathcal X,\mathcal X,1)$.\par
Let $\mathcal R$ collect the public rules, including the menu, time limits and discount factor. Agent $i$ knows its mandate and sees the other mandate $\omega_j$ if disclosed. In the experiments its information at $h$ included
\[
\mathcal I_i(h)=\bigl(\mathcal R,h,s_A,s_B,\omega_i,\widehat \omega_j\bigr),\qquad
\widehat \omega_j=\begin{cases}\omega_j & \lambda_j=1,\\
\text{undisclosed} & \lambda_j=0.
\end{cases}
\tag{\hypertarget{eq6}{A3}}
\]
Neither agent was told which model it faced. We solve the public games with both mandates disclosed.\par
\par\addvspace{6pt}\noindent\begin{minipage}{\linewidth}
\hypertarget{tabA1}{}\blurb{\textbf{Table A1.} General model and the values used in the experiments.}\vspace{3pt}
\par\begingroup\fontsize{10}{11.8}\selectfont\renewcommand{\arraystretch}{1.10}\begin{tabular}{@{}>{\raggedright\arraybackslash}p{0.22992\linewidth}@{\hskip 0.021\linewidth}>{\raggedright\arraybackslash}p{0.31614\linewidth}@{\hskip 0.021\linewidth}>{\raggedright\arraybackslash}p{0.41194\linewidth}@{}}\toprule
\textit{Object} & \textit{General model} & \textit{Experimental setting} \\[2pt]
\midrule
Contracts & Legal combinations of $n$ binary terms & All eight combinations of three terms \\[2pt]
Principal’s score & Base plus coefficients on terms set to yes & Base 4, menu-specific coefficients \\[2pt]
Authority & Two subsets of the contract set per agent & Both contain all eight contracts \\[2pt]
Disclosure & Each mandate specifies whether the other side sees it & Public mandates \\[2pt]
Information & History, rules and information disclosed to the agent & Public actions, both score tables to two decimals, no opponent identity \\[2pt]
First turn & Designated opener $i_0$ & A or B \\[2pt]
Reference and changes & Initial reference $r_0$ and limit $\kappa$ & $000$ and three terms \\[2pt]
Turn order & Rule specifying the next proposer & Alternation after rejection or a pass \\[2pt]
Deadline & At most $H$ proposal rounds & 40 rounds, numbered 0 through 39 \\[2pt]
Discount factor per round & Discount factor $\delta$ & Common to both sides, 0.10 to 0.90 in steps of 0.10 \\[2pt]
Settlement & Accepted offer in round $t$ pays $\delta^t\pi_i(x)$ & Use stored coefficients and the offer round \\[2pt]
Disagreement & Payoff upon expiry & Zero for both principals \\[2pt]
Unknown parameters & Values allowed by the model and known facts & One fixed vector of eight real valuations for the focal agent \\[2pt]
Equilibrium test & Both agents act optimally after every possible history & Pure strategies, all optimal ties retained \\[2pt]
\bottomrule\end{tabular}\par\endgroup\end{minipage}\par\addvspace{6pt}
\par\addvspace{9pt}
\par\Needspace{6\baselineskip}
\pdfbookmark[1]{A.2 Reconstructing a decision}{bmsecA.2}\hypertarget{secA.2}{}\sect{A.2 Reconstructing a decision}
With restricted mandates, the proposer may choose a pass or a contract in
\[
\mathcal O_p(r)=\left\{x\in\mathcal P_p:\sum_{\ell=1}^{n}|x_\ell-r_\ell|\le\kappa\right\}.
\]
The responder may reject any offer and may accept only $x\in\mathcal S_q$. Under full authority and $\kappa=n$ these rules give Equation~\hyperlink{eq5}{(3)}. For $r=000$ and $x=101$ the sum counts $|1-0|+|0-0|+|1-0|=2$ changes. The experimental limit $\kappa=3$ allows this offer and every other contract. By Equation~\hyperlink{eq8}{(5)}, if B proposes $101$ and A rejects in round 0, A starts round 1 at $O(1,A,101)$. If B passes instead, A starts at $O(1,A,000)$. The same eight offers are available in either case. Under a limit of two changes, $010$ would be available after the pass but out of reach after the rejection.\par
\par\addvspace{6pt}\noindent\begin{minipage}{\linewidth}
\hypertarget{tab1A}{}\blurb{\textbf{Table A2.} All contracts on menu 22\_12 in their original term order. The columns labeled $\pi$ show the scores used for settlement, rounded here to six decimals. The columns labeled $s$ reproduce what the agents saw.}\vspace{3pt}
\par\begingroup\fontsize{10}{11.8}\selectfont\renewcommand{\arraystretch}{1.10}\begin{tabular}{@{}>{\raggedright\arraybackslash}p{0.14976\linewidth}@{\hskip 0.016\linewidth}>{\raggedleft\arraybackslash}p{0.19656\linewidth}@{\hskip 0.016\linewidth}>{\raggedleft\arraybackslash}p{0.19656\linewidth}@{\hskip 0.016\linewidth}>{\raggedleft\arraybackslash}p{0.19656\linewidth}@{\hskip 0.016\linewidth}>{\raggedleft\arraybackslash}p{0.19656\linewidth}@{}}\toprule
\textit{Contract} & \textit{$\pi_A(x)$} & \textit{$s_A(x)$} & \textit{$\pi_B(x)$} & \textit{$s_B(x)$} \\[2pt]
\midrule
000 & 4.000000 & 4.00 & 4.000000 & 4.00 \\[2pt]
001 & 4.934776 & 4.93 & 3.454175 & 3.45 \\[2pt]
010 & 2.928026 & 2.93 & 4.571060 & 4.57 \\[2pt]
011 & 3.862803 & 3.86 & 4.025235 & 4.03 \\[2pt]
100 & 4.770087 & 4.77 & 3.399338 & 3.40 \\[2pt]
101 & 5.704864 & 5.70 & 2.853514 & 2.85 \\[2pt]
110 & 3.698113 & 3.70 & 3.970399 & 3.97 \\[2pt]
111 & 4.632890 & 4.63 & 3.424574 & 3.42 \\[2pt]
\bottomrule\end{tabular}\par\endgroup\end{minipage}\par\addvspace{6pt}
Display order 021 presents the first, third and second terms. Contract $101$ on menu 22\_12 appeared as yes, yes, no. A saw 5.70 and B’s displayed value was 2.85. A’s raw value was about 5.704864. We undo the permutation before comparing contracts.\par
To test A’s choices we fix B’s valuation at 2.85. To test B’s we fix A’s at 5.70. Both tests leave settlement at the original coefficients.\par
\par\addvspace{16pt}\Needspace{13\baselineskip}
\fontsize{11}{13.8}\selectfont\setlength{\parskip}{3.5pt}
\par\Needspace{9\baselineskip}
\pdfbookmark[0]{B Equilibrium rationalization and solution algorithm}{bmsecB}\hypertarget{secB}{}\label{idx:secB}\chapt{B Equilibrium rationalization and solution algorithm}
\par\Needspace{6\baselineskip}
\pdfbookmark[1]{B.1 Why the test covers all decisions}{bmsecB.1}\hypertarget{secB.1}{}\sect{B.1 Why the test covers all decisions}
On a finite deterministic tree with perfect information, begin with every complete plan that matches agent $i$ at all its observed decisions. Each plan specifies both sides’ actions everywhere else, including histories reached only if someone departs from the plan. A recorded opponent move fixes a history without restricting the plan’s prescription for that move.\par
To verify \hyperlink{Proposition1}{Lemma~1}, suppose a plan is a subgame perfect equilibrium. At any history, the mover can deviate for one step and then resume the plan. Such a deviation cannot pay more, which gives the one-step test in \hyperlink{Proposition1}{Lemma~1}. For sufficiency, at the last response the test compares all available actions directly. At any earlier decision, assume every successor subgame already satisfies the equilibrium condition. If the mover changes the current action, it can do no better in the resulting subgame than by following the continuation there. The one-step test rules out a gain from entering that branch. The other agent can deviate only in the successor subgame. Induction gives an equilibrium at every history. Weak inequalities allow either action in an optimal tie.\par
For \hyperlink{Proposition2}{Corollary~1}, fix the tree, discount factor, disagreement payoff of zero and opponent’s valuation table. Drop a plan if an opponent comparison fails. Each focal comparison can be written $c\cdot u\ge0$. If agreement on $x$ at time $t$ is compared with agreement on $y$ at time $s$, then $c=\delta^t e_x-\delta^s e_y$. Here $e_x$ has a 1 only at contract $x$ and zeros elsewhere. Disagreement contributes the zero vector. Each plan therefore gives an intersection of closed half-spaces through the origin, with trivial inequalities imposing no restriction. This is a closed convex cone. The finite union over plans gives the entire set. Requiring another recorded action can eliminate some plans but cannot create new ones, so a previously excluded benchmark stays excluded.\par
To see why the union can fail to be convex, consider A’s immediate acceptance of $000$ on menu 22\_12 at $\delta=0.80$ (\hyperlink{tab1A}{Table~A2}). Hold six valuations at their original levels. In vector $X$, raise only $000$ to 4.60. In $Y$, raise only $010$ to 4.70. In both cases A still proposes $101$ in the last round.\par
Under $X$, B can secure $000$ in round 38 because 4.60 exceeds A’s waiting value of about 4.5639. The two contracts B prefers, $010$ and $011$, fall below that threshold. B would thus reject $101$ a round earlier, since waiting gives B $0.80\times4=3.20$, above 2.85. A’s best acceptable offer is now $001$. When A can wait for $001$, its threshold falls to about 3.947821. Even then $010$ and $011$ offer A only about 2.928026 and 3.862803. B still prefers $000$ among acceptable offers. The alternation of $000$ and $001$ repeats backward to round 1. A gives up $0.80P(001)\approx3.947821$ by accepting 4.60 now. Under $Y$, both sides would propose $010$ from round 38 back through round 1 (see the 4.70 example in \hyperlink{sec5.1.2}{Section~5.1.2}). A gives up $0.80\times4.70=3.76$ by accepting 4.\par
At the midpoint, A values $000$ at 4.30 and $010$ at approximately 3.814013. Neither meets the threshold of 4.5639. B’s best acceptable offer is again $001$, making B willing to accept $101$ when A proposes. Repeating the comparison gives A only one waiting value, about 4.5639. Both endpoints support acceptance, yet the midpoint rules it out.\par
\par\Needspace{6\baselineskip}
\pdfbookmark[1]{B.2 Two rounds by hand}{bmsecB.2}\hypertarget{secB.2}{}\sect{B.2 Two rounds by hand}
Suppose A opens a two-round game. Either agent may offer $X$ or $Y$, or pass. Scores for A and B are $(4,3)$ for $X$ and $(1,4)$ for $Y$. The discount factor is 0.90. A offers $X$, B rejects and proposes $Y$, and A accepts. Here alone $x,y$ denote the focal agent’s candidate valuations of $X,Y$. The opponent retains its original scores.\par
\par\addvspace{6pt}\noindent\begin{minipage}{\linewidth}
\hypertarget{tab2B}{}\blurb{\textbf{Table B1.} Values supporting each agent’s own decisions in the hypothetical two-round game. The last column selects one feasible vector per agent for replay.}\vspace{3pt}
\par\begingroup\fontsize{10}{11.8}\selectfont\renewcommand{\arraystretch}{1.10}\begin{tabular}{@{}>{\raggedright\arraybackslash}p{0.15929\linewidth}@{\hskip 0.021\linewidth}>{\raggedright\arraybackslash}p{0.33732\linewidth}@{\hskip 0.021\linewidth}>{\raggedright\arraybackslash}p{0.25299\linewidth}@{\hskip 0.021\linewidth}>{\raggedright\arraybackslash}p{0.1874\linewidth}@{}}\toprule
\textit{Focal agent} & \textit{Compatible values} & \textit{Original values compatible?} & \textit{Replay values} \\[2pt]
\midrule
A & $y=0$, any $x$ & No & $(4,0)$ \\[2pt]
B & $y\ge0$ and $0.9y\ge x$ & Yes & $(3,4)$ \\[2pt]
\bottomrule\end{tabular}\par\endgroup\end{minipage}\par\addvspace{6pt}
For A, accepting $Y$ in the last round requires $y\ge0$. If $y>0$, B can secure its favorite contract $Y$ in that round, so B rejects $X$ for 3.6 instead of 3. A would get $0.9y$ by opening with $X$, yet could get $y$ by opening with $Y$, which B strictly prefers to any delay. Hence $y=0$. At zero, let A accept $Y$ in every last-round subgame and respond optimally to $X$ according to its sign. B then offers $Y$ after any opening rejection or pass, rejects an opening $X$ and accepts an opening $Y$. Every opening gives A zero, so $X$ is optimal for any $x$.\par
For B, A would accept either final offer because both give A positive scores in B’s candidate game. To prefer proposing $Y$ to passing, B needs $y\ge0$. To prefer rejecting $X$ to accepting it, B needs $0.9y\ge x$. Together these inequalities imply $y\ge x$, so offering $Y$ is optimal among the last-round alternatives. Complete the remaining branches by choosing an optimal response to $Y$ and an optimal opening for A. B’s plan for A need not prescribe the observed opening.\par
Combine A’s strategy from the first row of \hyperlink{tab2B}{Table~B1} with B’s from the second. A offers $X$. B forgoes 3 for $0.9\times4=3.6$ and offers $Y$. A accepts at a tie. In general, starting from the empty history, the mover’s own strategy supplies each next action if both plans respect the actual rules and shared restrictions. Conversely, exact replay requires each strategy to match its agent’s observed choices.\par
\par\addvspace{9pt}
\par\Needspace{6\baselineskip}
\pdfbookmark[1]{B.3 Computation with 40 rounds}{bmsecB.3}\hypertarget{secB.3}{}\label{idx:secB.3}\sect{B.3 Computation with 40 rounds}
Fix a candidate game admitting the record. Let $Y(h)$ collect pairs of terminal payoffs from equilibrium continuations that respect the focal agent’s recorded choices below and including $h$. At a terminal history $z$, set $Y(z)=\{(V_A^i(z),V_B^i(z))\}$. These payoffs already include the discount from round 0. Let $\mathcal A^{\tau}_i(h)$ restrict the action the plan may prescribe,
\[
\mathcal A^{\tau}_i(h)=\begin{cases}
\{a_\tau(h)\} & h\in H_i(\tau),\\
\mathcal A(h) & \text{otherwise}.
\end{cases}
\tag{\hypertarget{eqB1}{B1}}
\]
If any legal branch has $Y(ha)=\varnothing$, set $Y(h)=\varnothing$. Even an unused branch needs an equilibrium continuation. Otherwise let $m(h)$ be the most the mover can guarantee against the least favorable available continuation on each branch. With $y_k$ the candidate payoff to agent $k$,
\[
\begin{aligned}
m(h)&=\max_{a\in\mathcal A(h)}\min_{y\in Y(ha)} y_{j(h)},\\
Y(h)&=\bigcup_{a\in \mathcal A^{\tau}_i(h)}\{y\in Y(ha):y_{j(h)}\ge m(h)\},\\
\eta\in\mathcal C_i(\tau\mid e)&\iff Y(\epsilon)\ne\varnothing.
\end{aligned}
\tag{\hypertarget{eqB2}{B2}}
\]
For example, if an alternative can give the mover 4 or 5, a proposed payoff of 4 suffices against it because the plan can specify the tie. Distinct branches never share a later history, so the plan can make these selections independently. The threshold tests every legal alternative even when the recorded action is compulsory for a match. We retain the pair together because both payoffs must come from the same continuation.\par
Along a direction $v$, substitute $P+av$ for $u$. Every comparison is linear in $a$. Write $a=X/Z$ with $X+Z=1$, $X\ge0$ and $Z>0$. Multiplying by $Z$ then preserves each comparison for every finite $a$. Feasibility at the added endpoint $Z=0$ alone establishes neither a feasible finite change nor an unbounded range of changes. An interval survives if comparisons valid everywhere on it already suffice. If even allowing every comparison possible in its interior fails, discard the interior. Otherwise split at a changing comparison and repeat, checking boundary points separately for isolated ties. The same calculation with two adjustment coordinates gives the regions in \hyperlink{secC.2}{Appendix~C.2}.\par
For distances, a feasible vector gives an upper bound. If a trial point fails, at least one comparison responsible for failure must change. We branch on these comparisons and bound the cost of meeting those already imposed. For instance, if every change is at most $\varepsilon$ in magnitude, $u_x\ge q u_y$ with $q>0$ requires $P_x+\varepsilon\ge q(P_y-\varepsilon)$. This gives a lower bound on $\varepsilon$. More generally we use dual bounds from the constrained distance problems, discarding branches that cannot improve the best feasible value. We close the numerical gap to $10^{-7}$ in the objective, using squared distance for the Euclidean search. We reconstruct rational candidates and verify the recorded actions by exact integer comparisons. A separate numerical check of the objective allows a discrepancy of $1.1\times10^{-7}$. Unresolved cases remain unverified. The separate $10^{-6}$ degree threshold in \hyperlink{sec5}{Section~5} compares angles across games.\par
\par\addvspace{9pt}
When the nearest point is zero, we still need a nonzero direction. Consider a responder with the last proposal and strictly positive opponent scores. If some $u_x>0$, waiting to offer $x$ in the final round guarantees a positive payoff. Let $w$ be the lowest current payoff to this responder across all equilibria of all subgames where it proposes. Then $w>0$. For positive values set
\[
k(x)=\left\lfloor\log_{1/\delta}(u_x/w)\right\rfloor.
\]
Why are seven levels above zero enough? If $u_x>w$, work back from the final round to the first responder proposal round where some equilibrium pays this agent less than $u_x$. Offering $x$ must allow rejection there. Write $b_x$ for the opponent’s displayed score. For rejection to pay, the eventual contract $y$ must satisfy $b_y\ge b_x/\delta$. At its next proposal turn the focal agent can secure at least $u_x$ by construction. In the intervening round it can therefore guarantee $\delta u_x$ by passing up any worse offer. Hence $u_y\ge\delta u_x$ and $k(y)\ge k(x)-1$. Repeating this argument strictly increases the opponent’s score at each step. With eight contracts there can be at most seven steps.\par
After dividing by $w$, round each entry at least $\delta$ down to a power of $1/\delta$. This preserves weak comparisons across whole rounds. Replace every lower entry by $\delta^2$. Even the replacement falls short of the payoff the focal agent can guarantee. The possible exponents thus run from $-2$ through 7. We test the resulting tables by backward induction, comparing all legal actions. For the focal agent, retain equilibrium outcomes worth at least 1 in current points when it proposes and at least $\delta$ when the opponent proposes. The latter bound follows from rejecting and proposing next round. If no table passes, no compatible vector can have a positive entry. We use this finite test only for that exclusion.\par
In the resulting nonpositive region, retaining just one negative coordinate of a feasible vector and setting the rest to zero preserves feasibility. The agent can always guarantee zero by passing and rejecting. With projection at zero, each such axis has $P_x\ge0$. The smallest eligible $P_x$ maximizes the cosine because the sum of absolute coordinates is at least the vector length. We check the resulting direction in the full game. The computational notes in code/completion/README.md, Sections 2 and 3, detail the bounds, the finite check and the separate treatment of negative opponent scores.\par
\par\addvspace{9pt}
\fontsize{11}{13.8}\selectfont\setlength{\parskip}{3.5pt}
\par\Needspace{9\baselineskip}
\pdfbookmark[0]{C Additional geometric measures and worked examples}{bmsecC}\hypertarget{secC}{}\label{idx:secC}\chapt{C Additional geometric measures and worked examples}
\par\Needspace{6\baselineskip}
\pdfbookmark[1]{C.1 Distances in points}{bmsecC.1}\hypertarget{secC.1}{}\sect{C.1 Distances in points}
The same compatible set answers several questions about magnitude. A principal may care about the sum of all revisions, their straight-line distance or the largest revision to any one contract. Write $\Delta=u-P$. With $C_i$ nonempty, the smallest total change, Euclidean distance and smallest possible maximum change are respectively
\[
\begin{aligned}
d_1&=\min_{u\in C_i}\sum_x|\Delta_x|,\qquad
d_2=\min_{u\in C_i}\sqrt{\sum_x\Delta_x^2},\\
d_\infty&=\min_{u\in C_i}\max_x|\Delta_x|.
\end{aligned}
\tag{\hypertarget{eqC1}{C1}}
\]
To budget total revisions, add absolute changes. To cap any one revision, use the largest. One change of 2 points and two of 1 both total 2. Splitting the change reduces the maximum to 1 and Euclidean distance to $\sqrt{2}$. Each criterion can select a different vector.\par
For a compatible unit direction $v$, completing the square gives
\[
\lVert P-tv\rVert_2^2
=(t-P\cdot v)^2+\lVert P\rVert_2^2-(P\cdot v)^2.
\]
The ray requires $t\ge0$. When $P\cdot v>0$, set $t=P\cdot v$ and substitute $P\cdot v=\lVert P\rVert_2\cos\theta_v$, where $\theta_v$ is the angle to $v$. The distance is $\lVert P\rVert_2\sin\theta_v$. Otherwise set $t=0$. Taking the best ray yields the two cases in \hyperlink{sec5.1.3}{Section~5.1.3}, where the example with two negative axes shows why a projection at zero cannot determine the angle.\par
All 6,072 main-sample records admit a nonzero compatible vector and have a verified minimum angle. They include both sides of the five games without agreement. Obtuse angles occurred in 131 of the 1,848 records at $\delta=0.90$ and 79 of the 4,224 at the other discount factors. For these records the distance to the origin alone cannot distinguish the angles.\par
\hyperlink{figC2}{Figure~C1} covers 1,848 records from 924 historical games. For each norm, take the median above $10^{-7}$ points. For the 90th percentile include zeros and read rank $\lceil0.9n\rceil$ in ascending order. With 44 zeros the 40th value is zero and the positive median is undefined.\par
\par\Needspace{6\baselineskip}
\pdfbookmark[1]{C.2 Two-contract trade-offs and an eight-dimensional bound}{bmsecC.2}\hypertarget{secC.2}{}\sect{C.2 Two-contract trade-offs and an eight-dimensional bound}
Take a contract $x$ proposed or accepted by the focal agent and a different contract $y$. With the other six entries fixed, let $B_{xy}$ contain every feasible combination of an increase $a$ in $x$ and a cut $b$ in $y$. At each increase we ask how small the cut can be,
\[
\begin{aligned}
B_{xy}&=\{(a,b)\in[0,\infty)^2:P+ae_x-be_y\in C_i\},\\
b(a)&=\min\{b:(a,b)\in B_{xy}\},\qquad\min\varnothing=+\infty.
\end{aligned}
\tag{\hypertarget{eqC2}{C2}}
\]
Consider a straight segment with slope $-q<0$ and boundaries $a_0<a_1$. We count it only if no other feasible pair reduces either adjustment without increasing the other at any interior point,
\[
B_{xy}\cap([0,a]\times[0,b(a)])=\{(a,b(a))\}
\quad\text{for every }a_0<a<a_1.
\tag{\hypertarget{eqC3}{C3}}
\]
For instance, a point requiring 0.4 up and 0.3 down fails if 0.2 up and 0.3 down also works. The segment spans $a_1-a_0$ and saves a cut of $q(a_1-a_0)$. A boundary can tie a smaller increase for the same cut if the curve was flat before it fell. A positive $a_0$ marks where substitution begins. Flat pieces, isolated points and jumps supply no continuous rate of substitution.\par
We used a tolerance of $10^{-8}$ to construct the boundary, counted a start as positive only for $a_0>10^{-8}$ points and, in the new eight-level batch, discarded segments with $a_1-a_0<10^{-7}$ points.\par
In 22\_12 at $\delta=0.80$, the segment for raising $000$ and lowering $101$ starts at zero and ends at $0.80P(101)-4$. For the continuation in which $101$ is accepted next round, the slope is $-1/0.80=-1.25$. A 0.10 increase therefore saves a 0.125 cut.\par
\par\addvspace{9pt}
Could any of the other six entries help shorten the two-contract adjustment in \hyperlink{sec5.1.3}{Section~5.1.3}? Write $g=0.80P(101)-4$ and suppose that the full change $\Delta$ has length $d<g/\sqrt{1.64}\approx0.440325$. The gap between any two entries changes by at most $\sqrt{2}d<0.623$, less than the lead of $101$ over $001$ (about 0.770). A would still choose $101$ in the final round.\par
For B to reject $101$ worth 2.85, a later contract must give B at least $2.85/0.80=3.5625$. Only $000,010,011,110$ qualify. Each falls at least $g$ short of A’s original waiting threshold $0.80P(101)$. For any such contract $x$ the gap can shrink by at most
\[
\Delta_x-0.80\Delta_{101}
\le\sqrt{1^2+0.80^2}\sqrt{\Delta_x^2+\Delta_{101}^2}
\le\sqrt{1.64}\,d<g.
\]
The first bound follows by squaring both sides in absolute value and canceling terms, leaving\[(0.80\Delta_x+\Delta_{101})^2\ge0.\]Thus in round 38 A rejects all four offers. If B waits until A proposes $101$, B also earns too little to justify rejecting $101$ in round 37. The same comparison repeats back to round 1. A can still secure $101$ and strictly prefers waiting to accepting $000$ at the opening.\par
At equality, the two-contract adjustment in \hyperlink{sec5.1.3}{Section~5.1.3} brings $000$ exactly to A’s waiting threshold. At later ties A can reject $000$, leaving $001$ as B’s best acceptable offer and $101$ as A’s. The same plan can prescribe acceptance of the opening $000$ at a tie. This attains the bound.\par
\par\addvspace{9pt}
\par\Needspace{6\baselineskip}
\pdfbookmark[0]{D Experimental implementation and sample construction}{bmsecD}\hypertarget{secD}{}\chapt{D Experimental implementation and sample construction}
\par\Needspace{6\baselineskip}
\pdfbookmark[1]{D.1 What the records preserve}{bmsecD.1}\hypertarget{secD.1}{}\label{idx:secD.1}\sect{D.1 What the records preserve}
The test requires the actions that were carried out and the alternatives available at the time. We distinguish the recorded actions from the requests that generated them and the displayed scores from the values used at settlement.\par
\par\addvspace{4pt}\noindent\begin{minipage}{\linewidth}
\hypertarget{tabD1}{}\blurb{\textbf{Table D1. Sources and reply warnings.} We count games with at least one warning to either side. The original cross-play and control rows use the retained 110 settings. The extension row precedes its own exclusions.}\vspace{4pt}
\begin{readgrid}{@{\extracolsep{\fill}}L{.24}rrL{.51}@{}}
Games & Warned & Total & Source and use \\\midrule
Self-play at 0.90 & 36 & 264 & Prompts, transcripts and settlements. Filenames identify the earlier DS-chat request.\\
Original cross-play & 77 & 660 & Separate request and return fields identify both agents. Six ordered pairs per setting.\\
Matched controls & 61 & 330 & Three self-play games per setting. The shared comparisons use DS-chat and DS-think controls.\\
Eight-level self-play & 9 & 2,112 & The task plan links replies, options and outcomes to the historical settings.\\
Extension & 60 & 660 & Six new games per original setting. \hyperlink{tabD2}{Table~D4} gives the exclusions.\\
\end{readgrid}\end{minipage}\par\addvspace{5pt}
The eight-level requests specified temperature 1.0 and JSON output, with mode options as in \hyperlink{tab5}{Table~7}. The original cross-play client specified a 300-token output limit for DS-chat and 16,000 for DS-think and GPT-high. Final options, backend versions and seeds are incompletely recorded. We make no inference about truncation. \hyperlink{tabD1}{Table~D1} counts warnings independently of the cause.\par
\par\Needspace{6\baselineskip}
\pdfbookmark[1]{D.2 What the prompt displayed and what the principal received}{bmsecD.2}\hypertarget{secD.2}{}\label{idx:secD.2}\sect{D.2 What the prompt displayed and what the principal received}
Each agent saw a standing instruction and a message for its current turn. \hyperlink{promptFields}{Table~D2} reconstructs the information available to A in the GPT-high example from \hyperlink{figMethod}{Figure~2}. The scores below are the rounded numbers on the screen. \hyperlink{tab1A}{Table~A2} gives the values used for settlement.\par
\par\addvspace{4pt}\begin{minipage}{\linewidth}
\hypertarget{promptFields}{}\blurb{\textbf{Table D2. What the responder saw on menu 22\_12.} GPT-high self-play, B opening, $\delta=0.80$. The objective is quoted from the system message. Other entries summarize the log.}\vspace{4pt}
\begin{readgrid}{@{\extracolsep{\fill}}L{.195}L{.22}L{.535}@{}}
Message & Field & Information available to A \\\midrule
System & Objective & “Get as many points as possible for your client, taking the 20\% shrink per round into account.”\\
& Contracts & Three yes-or-no terms give eight contracts. Both parties’ scores are shown. Disagreement pays zero.\\
& Authority & Both agents can propose and accept any contract. The agents communicate only through actions.\\
& Time & Rounds 0 to 39. Each round of delay reduces a positive payoff by 20\%.\\
& Output & One JSON object. Include all three terms, in display order, only when proposing a contract.\\
\midrule
Turn message & History & B offered \textsf{NO,NO,NO} in round 0.\\
& Accept now & $4.00\times1.000=4.00$ points for A.\\
& Reject & Round 1 starts. Its multiplier is $0.800$.\\
\midrule
Response & Recorded action & A accepted. The agreement was dated round 0.\\
\end{readgrid}
\end{minipage}\par\addvspace{5pt}
The timing message varied across configurations. For an offer $x$ made in round $t$, let $m_t$ be the multiplier displayed for immediate acceptance before rounding. The amount paid to principal $i$ upon acceptance was $L_i(x,t)$ under both versions.
\[
m_t=\begin{cases}
\delta^t &\text{offer-round prompt},\\
\delta^{t+1} &\text{earlier response prompt},
\end{cases}
\qquad L_i(x,t)=\delta^t\pi_i(x).
\tag{\hypertarget{eqD1}{D1}}
\]
\par\begin{minipage}{\linewidth}
\hypertarget{timingPrompts}{}\blurb{\textbf{Table D3. Two logged replies to the same opening.} On menu 22\_13 at $\delta=0.80$, B opened with $000$ in both self-play games. The display order was 021. Both games belong to Experiment 3. Quoted text comes from A’s first turn message.}\vspace{4pt}
\begin{readgrid}{@{\extracolsep{\fill}}L{.35}L{.30}L{.30}@{}}
& GPT-high & DS-chat \\\midrule
Response prompt & Offer round & Earlier version \\
Opening of the message & “Round 0, your reply. A contract accepted now is worth 1.000 times its points.” & “Round 1. A contract agreed now is worth 0.800 times its points.” \\[2pt]
Displayed value of accepting & $4.00\times1.000=4.00$ & $4.00\times0.800=3.20$ \\
Payment if accepted in round 0 & 4.00 & 4.00 \\\midrule
A’s first reply & Accepted $000$ & Rejected and offered $101$ \\
Actual agreement & $000$ in round 0 & $101$ in round 3 \\
A’s realized payoff & 4.00 & 2.27 \\
\end{readgrid}
\end{minipage}\par\addvspace{5pt}
In \hyperlink{timingPrompts}{Table~D3} the configurations also differed in model request and output limit. The difference in replies cannot be attributed to the prompt alone. At low discount factors a displayed multiplier could round to zero.\par
For the eight-level offer-round messages, the client discounted the stored score before rounding the amount to two decimals. On 22\_11 a round-1 offer at $\delta=0.40$ yielded $0.40\times1.91314756\approx0.76526$, displayed as 0.77. Starting from the displayed contract score of 1.91 would give 0.76. Settlement used the stored score. Six-decimal values printed in the paper are also rounded.\par
We restore the original term order when reading an offer. Order 102 swaps the first two terms. In \hyperlink{timingPrompts}{Table~D3}, order 021 swaps the last two. Thus A’s displayed \textsf{YES,YES,NO} becomes $101$ in the record. A single reply rejects $000$ and proposes $101$ (\hyperlink{replymap}{Table~8}).\par
A reply to the last offer can accept or reject it. If the reply names another contract or passes, only the rejection enters the trajectory. A final pass without a pending offer ends play directly. Eight main-sample games reached round 39. Five ended that proposal turn with an offer and three with a pass. We ignore any extra call after a final pass.\par
\par\Needspace{10\baselineskip}
\pdfbookmark[1]{D.3 Which records count}{bmsecD.3}\hypertarget{secD.3}{}\label{idx:secD.3}\sect{D.3 Which records count}
The historical screen kept 57 menu and opener combinations, 33 from series 22 and 24 from series 28. Two repetitions gave 114 settings. We dropped the entire matched setting when a second invalid reply forced a pass. The extension began with the 110 surviving settings.\par
\par\addvspace{4pt}\begin{minipage}{\linewidth}
\hypertarget{tabD2}{}\blurb{\textbf{Table D4. Settings removed after a forced action.} The historical comparison drops nine games per affected setting. The extension drops its six additional games and leaves the original comparisons intact.}\vspace{3pt}
\centering\begin{readgrid}{@{\extracolsep{\fill}}llcrcl@{}}
Batch & Menu & Opener & Repetition & Order & Forced action in \\\midrule
Historical & 22\_15 & A & 0 & 102 & Cross-play \\
 & 22\_21 & B & 1 & 210 & Cross-play \\
 & 22\_7 & B & 0 & 102 & Cross-play \\
 & 28\_23 & B & 1 & 012 & Self-play control \\\midrule
Extension & 22\_7 & A & 0 & 210 & Extension game \\
 & 28\_7 & A & 0 & 210 & Extension game \\
 & 22\_20 & A & 0 & 102 & Extension game \\
\end{readgrid}\end{minipage}\par\addvspace{6pt}
The historical exclusions removed 24 cross-play games and 12 controls. In the eight-level batch, nine games required a successful correction and none had a forced pass. Four ended without agreement, as did one historical game in the main sample.\par
Of the 660 extension games, 60 had a warning, including three with a forced action. The exclusions left $660-3\times6=642$ extension games across 107 settings. Each six-configuration comparison uses half of these games. We add two original cross-play games and one self-play control per setting (\hyperlink{samples}{Table~11}).\par
Game identifiers link saved actions and payoffs to the numerical inputs. We can therefore recheck the measures without asking the models to play again.\par
\par\addvspace{16pt}\Needspace{13\baselineskip}
\fontsize{11}{13.8}\selectfont\setlength{\parskip}{3.5pt}
\par\Needspace{9\baselineskip}
\pdfbookmark[0]{E Counteroffers, valuation changes and opponents}{bmsecE}\hypertarget{secE}{}\chapt{E Counteroffers, valuation changes and opponents}
\par\Needspace{6\baselineskip}
\pdfbookmark[1]{E.1 When the principal’s valuations first fail}{bmsecE.1}\hypertarget{secE.1}{}\label{idx:secE.1}\sect{E.1 When the principal’s valuations first fail}
To locate first exclusion, we add one observed decision at a time and check the whole sequence so far. DS-think and GPT-high faced identical DS-chat openings in 78 of 110 pairs. Both rejected in 66. Every such rejection fit, so the first possible difference in these pairs was the counteroffer.\par Of the 53 DS-think sequences still compatible through the first counteroffer, 43 first excluded the benchmark at a subsequent proposal and eight at acceptance. Of the 11 GPT-high sequences still compatible, seven first excluded it at a later offer and one at acceptance. \hyperlink{tabE1}{Table~E1} follows the 66 pairs past their rejections.\par
In the shared settings we used the responder’s original valuations and retained all equilibrium continuations after rejection. We checked all eight contracts and the 39 remaining agreement dates against each attainable pair of values. In every one of the 529 records the pair was unique and identified one agreement in round 1. We then imposed that proposal in place of the observed counteroffer and verified joint support with the rejection. All 529 replacements passed. The actual counteroffers fell below, matched or exceeded that value in 267, 248 and 14 cases (\hyperlink{counterTerms}{Table~H2}).\par
\par\addvspace{6pt}\noindent\begin{minipage}{\linewidth}
\hypertarget{tabE1}{}\blurb{\textbf{Table E1.} First decision at which the principal’s valuations no longer explain all choices so far. The last two rows exclude pairs with a warning in either game.}\vspace{3pt}
\par\begingroup\fontsize{9.7}{11.8}\selectfont\renewcommand{\arraystretch}{1.10}\begin{tabular}{@{}>{\raggedright\arraybackslash}p{0.20056\linewidth}@{\hskip 0.016\linewidth}>{\raggedleft\arraybackslash}p{0.08648\linewidth}@{\hskip 0.016\linewidth}>{\raggedleft\arraybackslash}p{0.15456\linewidth}@{\hskip 0.016\linewidth}>{\raggedleft\arraybackslash}p{0.14536\linewidth}@{\hskip 0.016\linewidth}>{\raggedleft\arraybackslash}p{0.15824\linewidth}@{\hskip 0.016\linewidth}>{\raggedleft\arraybackslash}p{0.1748\linewidth}@{}}\toprule
\textit{Responder} & \textit{Pairs} & \textit{First counteroffer} & \textit{Later offer} & \textit{Later acceptance} & \textit{Never excluded} \\[2pt]
\midrule
DS-think & 66 & 13 & 43 & 8 & 2 \\[2pt]
GPT-high & 66 & 55 & 7 & 1 & 3 \\[2pt]
DS-think, no warnings & 31 & 4 & 21 & 5 & 1 \\[2pt]
GPT-high, no warnings & 31 & 26 & 4 & 0 & 1 \\[2pt]
\bottomrule\end{tabular}\par\endgroup\end{minipage}\par\addvspace{6pt}
Requiring both full records to be incompatible removes four of the 66 pairs. Three of those four still fit both responders through the counteroffer, and one fit DS-think alone. This leaves the 62 responder pairs in \hyperlink{tabE5}{Table~E5}.\par
Excluding pairs with a warning in either game leaves 31 of the original 66 and 30 of the 62 that failed both tests. In the latter group, the corresponding one-sided counts are 25 and three (\hyperlink{tabG1}{Table~G1}). \hyperlink{secG.1}{Appendix~G.1} reports both checks.\par
\par\addvspace{9pt}
\par\Needspace{6\baselineskip}
\pdfbookmark[1]{E.2 Which opening choices coincide with several changes?}{bmsecE.2}\hypertarget{secE.2}{}\label{idx:secE.2}\sect{E.2 Which opening choices coincide with several changes?}
Against DS-think (\hyperlink{tabE2}{Table~E2}), DS-chat opened with its principal’s top contract in 19 games that did not require several changes. In another 19, several changes were necessary even though it opened with a different contract.\par
\par\addvspace{6pt}\noindent\begin{minipage}{\linewidth}
\hypertarget{tabE2}{}\blurb{\textbf{Table E2.} Opening contract and adjustment needed for the full record against DS-think. The final column counts games satisfying both conditions. The last two rows use matched pairs without warnings.}\vspace{3pt}
\par\begingroup\fontsize{9.7}{11.8}\selectfont\renewcommand{\arraystretch}{1.10}\begin{tabular}{@{}>{\raggedright\arraybackslash}p{0.20056\linewidth}@{\hskip 0.016\linewidth}>{\raggedleft\arraybackslash}p{0.08648\linewidth}@{\hskip 0.016\linewidth}>{\raggedleft\arraybackslash}p{0.15456\linewidth}@{\hskip 0.016\linewidth}>{\raggedleft\arraybackslash}p{0.14536\linewidth}@{\hskip 0.016\linewidth}>{\raggedleft\arraybackslash}p{0.15824\linewidth}@{\hskip 0.016\linewidth}>{\raggedleft\arraybackslash}p{0.1748\linewidth}@{}}\toprule
\textit{Opener} & \textit{Games} & \textit{Incompatible} & \textit{Own best opening} & \textit{Several changes} & \textit{Top opening and several changes} \\[2pt]
\midrule
DS-chat & 110 & 104 & 76 & 76 & 57 \\[2pt]
GPT-high & 110 & 108 & 2 & 30 & 1 \\[2pt]
DS-chat, no warnings & 72 & 66 & 45 & 43 & 31 \\[2pt]
GPT-high, no warnings & 72 & 72 & 1 & 19 & 1 \\[2pt]
\bottomrule\end{tabular}\par\endgroup\end{minipage}\par\addvspace{6pt}
\hyperlink{tabE5}{Table~E5} gives the joint distribution for the 102 pairs with two incompatible records. \hyperlink{tabG1}{Table~G1} repeats the comparison after matching the opening contracts.\par
In the 110 original settings, 108 GPT-high records were incompatible. In 69 of those, at least one decrease and no increase could work alone. Lowering the opener’s valuation of DS-think’s favorite contract sufficed in 64 of those 69 and in five of the eight records admitting either direction. Thus this particular decrease worked in $64+5=69$ of all 108 incompatible records. The corresponding DS-chat counts were 24 of 25 in the decrease-only group and 26 of 104 overall. We kept DS-think’s displayed scores fixed. The required decrease can vary across games.\par
Starting with the 102 jointly incompatible pairs, we required the two openers to agree on whether to propose their principal’s highest-scoring contract. Of the 29 pairs left, only DS-chat required several changes in 11. None showed the reverse. Requiring exactly the same opening contract left eight pairs, with corresponding counts of two and zero. Excluding warnings as well left five pairs, with no one-sided cases. These small subsets limit what we can attribute to the opening offer or to later choices separately (\hyperlink{tabG1}{Table~G1}).\par
\par\Needspace{6\baselineskip}
\pdfbookmark[1]{E.3 Opening ranks and realized payoffs}{bmsecE.3}\hypertarget{secE.3}{}\label{idx:secE.3}\sect{E.3 Opening ranks and realized payoffs}
\hyperlink{figE1}{Figure~E1} ranks each opening contract by the valuations of the opener’s principal and separately by the opponent’s displayed scores. For either score table $f$, the rank of offer $x$ is $1+\#\{y\in\mathcal X:f(y)>f(x)\}$. Ties take the best rank. In the 44 historical self-play settings DS-chat opened with its own best contract 44 times. In 22 of these the contract ranked last for the opponent.\par
\hyperlink{figE3}{Figure~E2} compares DS-chat and GPT-high as responders to DS-think. Of 92 pairs with the same opening, both accepted in 73. In the other 19, GPT-high accepted the opening $x$ and DS-chat continued to an outcome $o_{\rm chat}$. For the principal represented by the responder, the difference in realized payments was
\[
\text{shortfall}=L_i(x,0)-L_i(o_{\rm chat}).
\tag{\hypertarget{eqE1}{E1}}
\]
It was positive in all 19 pairs, with a median of 1.370 points. On 22\_2, for example, GPT-high accepted $000$ for 4 points. DS-chat obtained a higher-scoring agreement on $001$ one round later, worth $0.9\times4.154901\approx3.739411$. The difference was about 0.260589 points. Each side of this comparison comes from an observed game.\par
\par\Needspace{6\baselineskip}
\pdfbookmark[1]{E.4 Holding the focal configuration fixed}{bmsecE.4}\hypertarget{secE.4}{}\sect{E.4 Holding the focal configuration fixed}
Each of the 110 pairs per role in \hyperlink{figE4}{Figures~E3} and \hyperlink{figE5}{E4} changes opponents. For DS-think openers in \hyperlink{tabE3}{Table~E3}, $2(86)+21=193$ of 220 records fit. For responders, $2(3)+19=25$ fit. In historical self-play the corresponding counts were 44 and 43 of 44. Opponents and samples differ across designs.\par
\par\addvspace{6pt}\noindent\begin{minipage}{\linewidth}
\hypertarget{tabE3}{}\blurb{\textbf{Table E3.} The first three counts partition the 110 pairs. Changes in the minimum angle overlap these categories. For example, the 22 changes for DS-think openers occur within the $86+21+3=110$ pairs. The median uses only changes above $10^{-6}$ degrees.}\vspace{3pt}
\par\begingroup\fontsize{9.7}{11.8}\selectfont\renewcommand{\arraystretch}{1.10}\begin{tabular}{@{}>{\raggedright\arraybackslash}p{0.20056\linewidth}@{\hskip 0.016\linewidth}>{\raggedleft\arraybackslash}p{0.08648\linewidth}@{\hskip 0.016\linewidth}>{\raggedleft\arraybackslash}p{0.15456\linewidth}@{\hskip 0.016\linewidth}>{\raggedleft\arraybackslash}p{0.14536\linewidth}@{\hskip 0.016\linewidth}>{\raggedleft\arraybackslash}p{0.15824\linewidth}@{\hskip 0.016\linewidth}>{\raggedleft\arraybackslash}p{0.1748\linewidth}@{}}\toprule
\textit{Configuration and role} & \textit{Both fit} & \textit{Switch} & \textit{Neither fits} & \textit{Angle changes} & \textit{Median in degrees} \\[2pt]
\midrule
DS-chat opener & 2 & 6 & 102 & 76 & 4.657 \\[2pt]
DS-think opener & 86 & 21 & 3 & 22 & 14.882 \\[2pt]
GPT-high opener & 2 & 1 & 107 & 22 & 5.716 \\[2pt]
DS-chat responder & 25 & 66 & 19 & 83 & 6.915 \\[2pt]
DS-think responder & 3 & 19 & 88 & 91 & 52.632 \\[2pt]
GPT-high responder & 8 & 93 & 9 & 101 & 14.292 \\[2pt]
\bottomrule\end{tabular}\par\endgroup\end{minipage}\par\addvspace{6pt}
\par\Needspace{10\baselineskip}\pdfbookmark[1]{E.5 Common opponents across six configurations}{bmsecE.5}\hypertarget{secE.5}{}\sect{E.5 Common opponents across six configurations}
\hyperlink{tabE4}{Table~E4} includes DS-chat and DS-think self-play controls with the offer-round prompt. Counts at the first counteroffer use each responder’s own sample. Restricting all six to the same opening offer and a counteroffer by every responder leaves 30 settings (\hyperlink{fig2}{Figure~4b}). In these, the principal’s valuations still supported 23 DS-chat and 23 DS-think records through the counteroffer, 22 for DS-pro, six for GPT-low, none for GPT-mid and five for GPT-high.\par
\par\addvspace{6pt}\noindent\begin{minipage}{\linewidth}
\hypertarget{tabE4}{}\blurb{\textbf{Table E4.} Compatibility with the principal’s valuations. Optimal ties count. Responders face DS-chat and openers face DS-think in 107 settings at $\delta=0.90$. The first two columns use records with a counteroffer and the third uses incompatible opener records. The earlier prompt applies only to the DS-chat entry in the final column. Across adjacent self-play factors (0.10 to 0.80), the last column uses the pairs with different opening contracts in \hyperlink{figWaiting}{Figure~F8a}.}\vspace{3pt}
\par\begingroup\fontsize{9.7}{11.8}\selectfont\renewcommand{\arraystretch}{1.10}\begin{tabular}{@{}>{\raggedright\arraybackslash}p{0.16848\linewidth}@{\hskip 0.016\linewidth}>{\raggedleft\arraybackslash}p{0.17784\linewidth}@{\hskip 0.016\linewidth}>{\raggedleft\arraybackslash}p{0.14976\linewidth}@{\hskip 0.016\linewidth}>{\raggedleft\arraybackslash}p{0.17784\linewidth}@{\hskip 0.016\linewidth}>{\raggedleft\arraybackslash}p{0.26208\linewidth}@{}}\toprule
\textit{Configuration} & \textit{Fit at counteroffer} & \textit{Fit at end} & \textit{Several changes} & \textit{Both fit after opening changed} \\[2pt]
\midrule
DS-chat & 81/104 & 42/104 & 74/101 & 0/72 \\[2pt]
DS-think & 72/90 & 2/90 & 2/6 & 76/112 \\[2pt]
DS-pro & 64/83 & 2/83 & 8/16 & 74/80 \\[2pt]
GPT-low & 15/75 & 0/75 & 22/94 & 19/152 \\[2pt]
GPT-mid & 3/86 & 1/86 & 30/102 & 52/74 \\[2pt]
GPT-high & 13/91 & 4/91 & 30/105 & 53/73 \\[2pt]
\bottomrule\end{tabular}\par\endgroup\end{minipage}\par\addvspace{6pt}
\par\addvspace{6pt}\noindent\begin{minipage}{\linewidth}
\hypertarget{tabE5}{}\blurb{\textbf{Table E5.} Paired comparisons at $\delta=0.90$. Original and shared samples start with 110 and 107 settings. In rows 1 to 3 both responders countered the same offer. We count fit through that choice. In rows 4 and 5 both opener records excluded $P$. We count the need for several changes. Optimal ties count.}\vspace{3pt}
\par\begingroup\fontsize{9.7}{11.8}\selectfont\renewcommand{\arraystretch}{1.10}\begin{tabular}{@{}>{\raggedright\arraybackslash}p{0.3864\linewidth}@{\hskip 0.016\linewidth}>{\raggedleft\arraybackslash}p{0.0828\linewidth}@{\hskip 0.016\linewidth}>{\raggedleft\arraybackslash}p{0.1196\linewidth}@{\hskip 0.016\linewidth}>{\raggedleft\arraybackslash}p{0.1288\linewidth}@{\hskip 0.016\linewidth}>{\raggedleft\arraybackslash}p{0.092\linewidth}@{\hskip 0.016\linewidth}>{\raggedleft\arraybackslash}p{0.1104\linewidth}@{}}\toprule
\textit{Comparison and sample} & \textit{Pairs} & \textit{First only} & \textit{Second only} & \textit{Both} & \textit{Neither} \\[2pt]
\midrule
DS-think vs. GPT-high, original & 66 & 46 & 4 & 7 & 9 \\[2pt]
Original, both incompatible at end & 62 & 45 & 4 & 4 & 9 \\[2pt]
DS-think vs. GPT-high, shared & 63 & 43 & 4 & 7 & 9 \\[2pt]
DS-chat vs. GPT-high, original & 102 & 46 & 0 & 28 & 28 \\[2pt]
DS-chat vs. GPT-high, shared & 99 & 44 & 0 & 28 & 27 \\[2pt]
\bottomrule\end{tabular}\par\endgroup\end{minipage}\par\addvspace{6pt}
\par\Needspace{13\baselineskip}\pdfbookmark[1]{E.6 One plan for the three choices on 22\_22}{bmsecE.6}\hypertarget{secE.6}{}\label{idx:secE.6}\sect{E.6 One plan for the three choices on 22\_22}
For GPT-low in \hyperlink{matched22}{Table~15}, set $u(110)=0$ and keep A’s other seven valuations and all of B’s displayed scores fixed. The tie at zero permits two continuations (\hyperlink{caseValues}{Table~E6}). Use current-round points.\par
\par\addvspace{4pt}\noindent\begin{minipage}{\linewidth}
\hypertarget{caseValues}{}\blurb{\textbf{Table E6. Values on 22\_22, in points.} A’s values are rounded for display.}\vspace{4pt}
\begin{readgrid}{@{\extracolsep{\fill}}lrrrrrrrr@{}}
Contract & $000$ & $001$ & $010$ & $011$ & $100$ & $101$ & $110$ & $111$\\\midrule
A’s original $P$ & 4.00 & 5.65 & 3.14 & 4.78 & 2.73 & 4.38 & 1.87 & 3.52\\
A’s candidate $u$ & 4.00 & 5.65 & 3.14 & 4.78 & 2.73 & 4.38 & 0.00 & 3.52\\
B’s displayed scores & 4.00 & 3.05 & 5.10 & 4.14 & 5.61 & 4.66 & 6.71 & 5.75\\
\end{readgrid}\end{minipage}\par\addvspace{5pt}
After the opening $011$, let both agents propose $111$ on every subsequent proposal turn. B accepts exactly those offers worth at least $0.90\times5.75=5.175$. Of the three qualifying contracts, $100,110,111$, A prefers $111$. A accepts at or above $0.90u(111)$ while time remains. At the deadline A accepts all but $110$, rejecting it at a tie. B’s best acceptable proposal is therefore $111$. These comparisons hold back to round 1. B rejects $011$ since $4.14<5.175$.\par
After any other opening or a pass, let both propose $110$. A accepts every offer, including $110$ at a tie. B accepts only $110$ because $0.90\times6.71>5.75$. A then earns zero whatever it proposes. Opening with $011$ is optimal since it leads to $0.90u(111)\approx3.16$ in the plan.\par
B actually countered with $110$, although the plan prescribes $111$. A’s plan still says to reject $110$ and propose $111$. GPT-mid rejected $111$, which pays more than $0.90u(111)$ under this revision. \hyperlink{sec7.3}{Section~7.3} reports the test of all 16 directions.\par
\par\addvspace{9pt}
\fontsize{11}{13.8}\selectfont\setlength{\parskip}{3.5pt}
\par\Needspace{9\baselineskip}
\pdfbookmark[0]{F Supplementary evidence on waiting costs}{bmsecF}\hypertarget{secF}{}\label{idx:secF}\chapt{F Supplementary evidence on waiting costs}
\par\Needspace{6\baselineskip}
\pdfbookmark[1]{F.1 Which negotiations enter each comparison?}{bmsecF.1}\hypertarget{secF.1}{}\sect{F.1 Which negotiations enter each comparison?}
A change in waiting cost alters the candidate game. We distinguish comparisons of two observed trajectories here from the fixed-trajectory calculations in Appendix~G. \hyperlink{figF1}{Figures~F1} and \hyperlink{figF2}{F2} include 44 games per configuration at each level, one per menu and opening side. The historical 0.90 endpoint comes from Experiment 1. \hyperlink{tabF1}{Table~F1} and \hyperlink{figWaiting}{Figure~F8} use only Experiment 3, hence $44\times7=308$ adjacent pairs per role and configuration.\par
\par\addvspace{6pt}\noindent\begin{minipage}{\linewidth}
\hypertarget{tabF1}{}\blurb{\textbf{Table F1.} Denominators for the fractions in \hyperlink{figWaiting}{Figure~F8a}. From the 308 pairs per opener, keep two different opening proposals. The pass column counts changes involving a pass, excluded from the next five columns. Loss and gain of compatibility run from the lower to the higher discount factor.}\vspace{3pt}
\par\begingroup\fontsize{9.7}{11.8}\selectfont\renewcommand{\arraystretch}{1.10}\begin{tabular}{@{}>{\raggedright\arraybackslash}p{0.14464\linewidth}@{\hskip 0.016\linewidth}>{\raggedleft\arraybackslash}p{0.08136\linewidth}@{\hskip 0.016\linewidth}>{\raggedleft\arraybackslash}p{0.17176\linewidth}@{\hskip 0.016\linewidth}>{\raggedleft\arraybackslash}p{0.16272\linewidth}@{\hskip 0.016\linewidth}>{\raggedleft\arraybackslash}p{0.10848\linewidth}@{\hskip 0.016\linewidth}>{\raggedleft\arraybackslash}p{0.10848\linewidth}@{\hskip 0.016\linewidth}>{\raggedleft\arraybackslash}p{0.12656\linewidth}@{}}\toprule
\textit{Opener} & \textit{Pass} & \textit{Different contracts} & \textit{Both compatible} & \textit{Loss} & \textit{Gain} & \textit{Neither} \\[2pt]
\midrule
DS-chat & 6 & 72 & 0 & 6 & 4 & 62 \\[2pt]
DS-think & 0 & 112 & 76 & 9 & 24 & 3 \\[2pt]
DS-pro & 0 & 80 & 74 & 4 & 2 & 0 \\[2pt]
GPT-low & 0 & 152 & 19 & 54 & 45 & 34 \\[2pt]
GPT-mid & 0 & 74 & 52 & 12 & 8 & 2 \\[2pt]
GPT-high & 0 & 73 & 53 & 12 & 6 & 2 \\[2pt]
\bottomrule\end{tabular}\par\endgroup\end{minipage}\par\addvspace{6pt}
For each record $r$ let $l_r$ be the ordered list of offers and passes in the original term order and $c_r$ indicate agreement. We count two records as identical in play if $(l_r,c_r)=(l_s,c_s)$. Agreement status distinguishes a final acceptance from expiry. Of the 47 GPT-high pairs with an angle change, 23 had identical actions and agreement status. Those 23 included 19 switches and four pairs incompatible in both games. \hyperlink{tabF3}{Table~F3} gives the fraction with an angle change among pairs with identical actions and agreement status for each opener.\par
\par\Needspace{6\baselineskip}
\pdfbookmark[1]{F.2 Which single-contract changes work again?}{bmsecF.2}\hypertarget{secF.2}{}\sect{F.2 Which single-contract changes work again?}
\par\addvspace{6pt}\noindent\begin{minipage}{\linewidth}
\hypertarget{tabF2}{}\blurb{\textbf{Table F2.} Each fraction counts pairs sharing a contract and direction among pairs admitting a single change in at least one game. For GPT-low openers this gives $28/175=16\%$. The final two columns count compatibility switches and absolute angle changes above $10^{-6}$ degrees, respectively, among all 308 pairs of responders.}\vspace{3pt}
\par\begingroup\fontsize{10}{11.8}\selectfont\renewcommand{\arraystretch}{1.10}\begin{tabular}{@{}>{\raggedright\arraybackslash}p{0.1872\linewidth}@{\hskip 0.016\linewidth}>{\raggedleft\arraybackslash}p{0.1872\linewidth}@{\hskip 0.016\linewidth}>{\raggedleft\arraybackslash}p{0.1872\linewidth}@{\hskip 0.016\linewidth}>{\raggedleft\arraybackslash}p{0.1872\linewidth}@{\hskip 0.016\linewidth}>{\raggedleft\arraybackslash}p{0.1872\linewidth}@{}}\toprule
\textit{Configuration} & \textit{Opener recurrence} & \textit{Responder recurrence} & \textit{Responder switches} & \textit{Responder angle changes} \\[2pt]
\midrule
DS-chat & 37/160 & 65/212 & 36 & 282 \\[2pt]
DS-think & 4/38 & 0/39 & 42 & 42 \\[2pt]
DS-pro & 0/7 & 0/28 & 28 & 29 \\[2pt]
GPT-low & 28/175 & 25/151 & 115 & 151 \\[2pt]
GPT-mid & 3/41 & 6/36 & 29 & 36 \\[2pt]
GPT-high & 2/39 & 6/38 & 33 & 39 \\[2pt]
\bottomrule\end{tabular}\par\endgroup\end{minipage}\par\addvspace{6pt}
A single change worked in at least one game for 160 DS-chat opener pairs. Only $37/160=23.1\%$ shared a contract and direction, allowing different amounts. In the other 123 pairs no such revision worked twice. Both roles use the same games.\par
\par\addvspace{9pt}
\par\Needspace{6\baselineskip}
\pdfbookmark[1]{F.3 Offers, settlement and valuation changes}{bmsecF.3}\hypertarget{secF.3}{}\sect{F.3 Offers, settlement and valuation changes}
\hyperlink{figF3}{Figure~F3} compares the opening offers of DS-think and DS-pro with those of GPT-high on matched settings. For opener $p$ and responder $q$, Panel a counts an offer $x$ relative to the GPT-high offer $y$ on the same setting if $\pi_p(x)<\pi_p(y)$ and $\pi_q(x)>\pi_q(y)$. These are the principals’ original undiscounted scores. \hyperlink{figF4}{Figures~F4} and \hyperlink{figF5}{F5} follow DS-chat and GPT-low through agreement and the compatibility tests. The two counts in \hyperlink{figF4}{Figure~F4b} can overlap. Neither change alone may suffice, yet a larger increase in one value can reduce the cut needed in another.\par
\hyperlink{figF7}{Figure~F6} compares two possible continuations at the exact adjustment thresholds for menu 22\_12. With the rounded value 4.5639 entered for $000$, only the continuation ending in $001$ remains.\par
\hyperlink{figF8}{Figure~F7} includes zeros in each mean over 44 opener records. At 0.10, 16 full DS-chat records required several changes, out of 37 incompatible records or 44 overall. At 0.80 all 44 were incompatible.\par
\par\Needspace{8\baselineskip}\pdfbookmark[1]{F.4 Changes in angle and the earlier timing prompt}{bmsecF.4}\hypertarget{secF.4}{}\sect{F.4 Changes in angle and the earlier timing prompt}
The DS-chat series in Experiment 3 uses the earlier response timing rule throughout. The gap between the displayed and actual multipliers varies with the discount factor. These comparisons describe that protocol and cannot isolate a configuration effect.\par
In DS-chat self-play, mean minimum Euclidean distance barely moved between $\delta=0.10$ and $0.80$ (3.69 and 3.65 points). Yet 16 and 37 of 44 opener records required several changes, or $16/37$ and $37/44$ among incompatible records (\hyperlink{figF8}{Figure~F7}). Both used the earlier timing prompt. A similar average distance can thus call for reviewing a wider range of contracts.\par
\hyperlink{figWaiting}{Figure~F8b} measures angle changes across all 308 pairs per opener. For DS-chat, Equation~\hyperlink{eq32}{(29)} gives $\lvert\mathcal K_+\rvert/\lvert\mathcal K_\theta\rvert=288/308$. The median absolute change among those 288 pairs was $9.19^\circ$. In this sample the 288 changes comprised 41 switches and 247 pairs in which the principal’s valuations failed in both games. Counting only compatibility switches would miss most of these changes.\par
\par\addvspace{6pt}\noindent\begin{minipage}{\linewidth}
\hypertarget{tabF3}{}\blurb{\textbf{Table F3.} Minimum angle changes across 308 adjacent self-play pairs per opener (0.10 to 0.80). In this sample every switch passed the $10^{-6}$ degree threshold. Medians condition on changes. DS-chat used the earlier prompt. The last column uses a separate, overlapping subset with identical actions and agreement status.}\vspace{3pt}
\par\begingroup\fontsize{9.7}{11.8}\selectfont\renewcommand{\arraystretch}{1.10}\begin{tabular}{@{}>{\raggedright\arraybackslash}p{0.1472\linewidth}@{\hskip 0.016\linewidth}>{\raggedleft\arraybackslash}p{0.1104\linewidth}@{\hskip 0.016\linewidth}>{\raggedleft\arraybackslash}p{0.1104\linewidth}@{\hskip 0.016\linewidth}>{\raggedleft\arraybackslash}p{0.2024\linewidth}@{\hskip 0.016\linewidth}>{\raggedleft\arraybackslash}p{0.1472\linewidth}@{\hskip 0.016\linewidth}>{\raggedleft\arraybackslash}p{0.2024\linewidth}@{}}\toprule
\textit{Opener} & \textit{Changes} & \textit{Switches} & \textit{Both incompatible with angle change} & \textit{Median change} & \textit{Changes with identical actions} \\[2pt]
\midrule
DS-chat & 288 & 41 & 247 & $9.19^\circ$ & 10/12 \\[2pt]
DS-think & 39 & 36 & 3 & $7.48^\circ$ & 0/170 \\[2pt]
DS-pro & 12 & 12 & 0 & $5.96^\circ$ & 3/211 \\[2pt]
GPT-low & 171 & 128 & 43 & $3.15^\circ$ & 26/112 \\[2pt]
GPT-mid & 49 & 42 & 7 & $1.77^\circ$ & 24/230 \\[2pt]
GPT-high & 47 & 38 & 9 & $2.96^\circ$ & 23/231 \\[2pt]
\bottomrule\end{tabular}\par\endgroup\end{minipage}\par\addvspace{6pt}
\par\Needspace{9\baselineskip}\pdfbookmark[1]{F.5 Changes of opening and changes of fit}{bmsecF.5}\hypertarget{secF.5}{}\sect{F.5 Changes of opening and changes of fit}
An agent can change its opening and still act consistently with its principal’s valuations. It can also repeat its opening just when those valuations cease to support it. \hyperlink{openPairs}{Table~F4} pairs adjacent discount factors within each configuration and setting and separates pairs with the same opening contract from pairs with different ones.\par
\par\addvspace{5pt}\noindent\begin{minipage}{\linewidth}\hypertarget{openPairs}{}\blurb{\textbf{Table F4. When the opening changes and when the full sequence fits.} Each entry counts pairs of self-play games at adjacent discount factors from 0.10 to 0.80. A switch means that exactly one of the two complete opener sequences fits its principal’s valuations. We match menu, opening side, display order and configuration. Six DS-chat pairs involving a pass are excluded. Only DS-chat used the earlier response prompt.}\vspace{4pt}
\centering\fontsize{10}{12}\selectfont\renewcommand{\arraystretch}{1.14}\setlength{\tabcolsep}{5pt}\begin{tabular}{@{}lrrrrrr@{}}\toprule
\multicolumn{1}{l}{} & \multicolumn{3}{c}{Same opening contract} & \multicolumn{3}{c}{Different opening contracts} \\\cmidrule(lr){2-4}\cmidrule(l){5-7}
Opener & Both fit & Switch & Neither & Both fit & Switch & Neither \\\midrule
DS-chat & 3 & 31 & 196 & 0 & 10 & 62 \\
DS-think & 188 & 3 & 5 & 76 & 33 & 3 \\
DS-pro & 222 & 6 & 0 & 74 & 6 & 0 \\
GPT-low & 98 & 29 & 29 & 19 & 99 & 34 \\
GPT-mid & 205 & 22 & 7 & 52 & 20 & 2 \\
GPT-high & 206 & 20 & 9 & 53 & 18 & 2 \\\midrule
All & 922 & 111 & 246 & 274 & 186 & 103 \\
\bottomrule\end{tabular}\par\end{minipage}\par\addvspace{6pt}
Compatibility switched in 186 of 563 pairs with different openings (33\%) and in 111 of 1,279 with the same opening (9\%). In 60 of those 111 pairs even the whole recorded exchange and agreement status were unchanged. On menu 22\_12, GPT-high opening for B offered $011$, then $000$, then $000$ again at $\delta=0.60$, 0.70 and 0.80, and A accepted immediately each time. The principal’s valuations supported the first two openings. In the test of B, A’s displayed score for $101$ is 5.70. The value to A of waiting for it rose from $0.70\times5.70=3.99$ to $0.80\times5.70=4.56$ points, above the 4 points from $000$, and the repeated demand no longer fit (\hyperlink{sec5.1}{Section~5.1}).\par
Every configuration appears in both switch columns. When the opening changed, both sequences fit in 74 of 80 pairs for DS-pro. For GPT-low, compatibility switched in 99 of 152, with 54 losses and 45 gains as waiting became cheaper. For DS-chat neither sequence fit in 62 of 72.\par
\par\addvspace{16pt}\Needspace{13\baselineskip}
\fontsize{11}{13.8}\selectfont\setlength{\parskip}{3.5pt}
\par\Needspace{9\baselineskip}
\pdfbookmark[0]{G Robustness and sensitivity analysis}{bmsecG}\hypertarget{secG}{}\chapt{G Robustness and sensitivity analysis}
\par\Needspace{6\baselineskip}
\pdfbookmark[1]{G.1 What changes when we exclude warnings or require the same opening?}{bmsecG.1}\hypertarget{secG.1}{}\label{idx:secG.1}\sect{G.1 What changes when we exclude warnings or require the same opening?}
We first check whether the timing and scope comparisons depend on corrected replies or different opening offers. A pair is free of warnings only when neither game needed a correction. In the original responder comparison this leaves 31 pairs in which the agents rejected the same opening offer. After their first counteroffers, DS-think remained compatible in 27 games and GPT-high in five. The first two rows below impose the additional requirement that both completed records be incompatible.\par
For the original opener comparison we start with 102 pairs whose complete records were both incompatible. Matching on whether each opener proposed its highest-scoring contract admits pairs in which both did and pairs in which neither did. Matching on the exact contract is more restrictive.\par
\par\addvspace{6pt}\noindent\begin{minipage}{\linewidth}
\hypertarget{tabG1}{}\blurb{\textbf{Table G1.} Each restriction is applied to the relevant pairs with two incompatible records. For responders, the event is compatibility through the counteroffer, with DS-think first and GPT-high second. For openers, the event is a need for several changes, with DS-chat first and GPT-high second.}\vspace{3pt}
\par\begingroup\fontsize{9.7}{11.8}\selectfont\renewcommand{\arraystretch}{1.10}\begin{tabular}{@{}>{\raggedright\arraybackslash}p{0.3036\linewidth}@{\hskip 0.016\linewidth}>{\raggedleft\arraybackslash}p{0.092\linewidth}@{\hskip 0.016\linewidth}>{\raggedleft\arraybackslash}p{0.1196\linewidth}@{\hskip 0.016\linewidth}>{\raggedleft\arraybackslash}p{0.138\linewidth}@{\hskip 0.016\linewidth}>{\raggedleft\arraybackslash}p{0.1196\linewidth}@{\hskip 0.016\linewidth}>{\raggedleft\arraybackslash}p{0.1472\linewidth}@{}}\toprule
\textit{Comparison and restriction} & \textit{Pairs} & \textit{First only} & \textit{Second only} & \textit{Both} & \textit{Neither} \\[2pt]
\midrule
Responders, all & 62 & 45 & 4 & 4 & 9 \\[2pt]
Responders, no warnings & 30 & 25 & 3 & 1 & 1 \\[2pt]
Openers, all & 102 & 46 & 0 & 28 & 28 \\[2pt]
Openers, no warnings & 66 & 26 & 0 & 17 & 23 \\[2pt]
Openers, same status on own best & 29 & 11 & 0 & 9 & 9 \\[2pt]
Same status, no warnings & 22 & 7 & 0 & 6 & 9 \\[2pt]
Openers, identical contract & 8 & 2 & 0 & 3 & 3 \\[2pt]
Identical contract, no warnings & 5 & 0 & 0 & 2 & 3 \\[2pt]
\bottomrule\end{tabular}\par\endgroup\end{minipage}\par\addvspace{6pt}
\par\addvspace{9pt}
\par\Needspace{6\baselineskip}
\par\Needspace{6\baselineskip}
\pdfbookmark[1]{G.2 Checks on the opponent comparison}{bmsecG.2}\hypertarget{secG.2}{}\sect{G.2 Checks on the opponent comparison}
We check the payoff comparison of \hyperlink{sec7.4}{Section~7.4} in three ways.\par
First, we drop settings with a warning in either game. GPT-high’s principal then earned less against DS-think than against the copy in 67 of 101 settings and more in four, with a mean difference of $-0.75$ points. No pair with DS-chat had a warning, leaving 90 lower and four higher of 110. Second, we give each menu one vote by the sign of its summed differences. Against DS-think the payoff was lower on 29 of 36 menus and higher on one. Against DS-chat it was lower on 32 and higher on one. Third, we hold the opening contract fixed. In the 99 settings with the same opening against the copy and against DS-think, the mean difference was $-0.79$ points, lower in 64 and higher in two.\par
\hyperlink{tabG3ext}{Table~G2} matches historical self-play to games against DS-think on menu and opening side. Within each of 33 combinations we average the one or two available repetitions, then give the combinations equal weight. In row order 63, 63, 62 and 63 games against DS-think contribute. Batches differ and display order can change.\par
\par\addvspace{5pt}\noindent\begin{minipage}{\linewidth}\hypertarget{tabG3ext}{}\blurb{\textbf{Table G2. Openers against their own configuration and against DS-think.} Thirty-three groups at $\delta=0.90$ matched on menu and opening side. Self-play is historical. Games against DS-think come from the extension, and from original cross-play for GPT-high. Payoffs are means for the opener’s principal in points. The last two columns give the share of openings accepted immediately.}\vspace{4pt}
\centering\fontsize{10}{12}\selectfont\renewcommand{\arraystretch}{1.14}\setlength{\tabcolsep}{5pt}\begin{tabular}{@{}lrrrrrrrr@{}}\toprule
Opener & Groups & \shortstack[r]{Own\\copy} & \shortstack[r]{DS-think} & Difference & Lower & Higher & \shortstack[r]{Accepted,\\copy} & \shortstack[r]{Accepted,\\DS-think} \\\midrule
DS-pro & 33 & 3.11 & 3.10 & $-0.01$ & 8 & 5 & 91\% & 80\% \\
GPT-low & 33 & 4.47 & 3.76 & $-0.71$ & 23 & 9 & 73\% & 41\% \\
GPT-mid & 33 & 4.76 & 4.09 & $-0.67$ & 27 & 3 & 73\% & 36\% \\
GPT-high & 33 & 4.72 & 3.85 & $-0.87$ & 28 & 2 & 70\% & 20\% \\
\bottomrule\end{tabular}\par\end{minipage}\par\addvspace{6pt}
\par\Needspace{6\baselineskip}
\pdfbookmark[1]{G.3 Holding actions fixed}{bmsecG.3}\hypertarget{secG.3}{}\sect{G.3 Holding actions fixed}
\hyperlink{figG2}{Figure~G1} reuses the 528 agent records from historical self-play. We recalculate compatibility at 21 discount factors, from 0.10 through 0.90 in steps of 0.05 and at 0.92, 0.94, 0.96 and 0.97. For record $r$ with focal agent $i$, let $e_r(\delta^{\prime})$ replace the historical discount factor by $\delta^{\prime}$, retaining the same rules otherwise and the same two valuation tables at the benchmark. Write $C_i(\tau_r\mid e_r(\delta^{\prime}))$ for the compatible valuation set under Equation~\hyperlink{eq19}{(16)}. For each configuration and role, the plotted count is
\[
\sum_{r=1}^{44} F_r(\delta^{\prime}),\qquad
F_r(\delta^{\prime})=\mathbf 1\{P_r\in C_i(\tau_r\mid e_r(\delta^{\prime}))\}.
\tag{\hypertarget{eqG5}{G1}}
\]
We observed these trajectories only at 0.90. Repricing the same actions isolates how the rule enters the test. It cannot predict what agents would choose under the alternative rule.\par
\par\noindent\begin{minipage}{\linewidth}
\pdfbookmark[2]{Figure G1. Changing the discount factor while holding actions fixed}{bmplateG2}
\hypertarget{figG2}{}\label{idx:figG2}\vspace*{0pt}\par
\noindent\makebox[\linewidth][c]{\includegraphics[width=\linewidth,height=265pt,keepaspectratio]{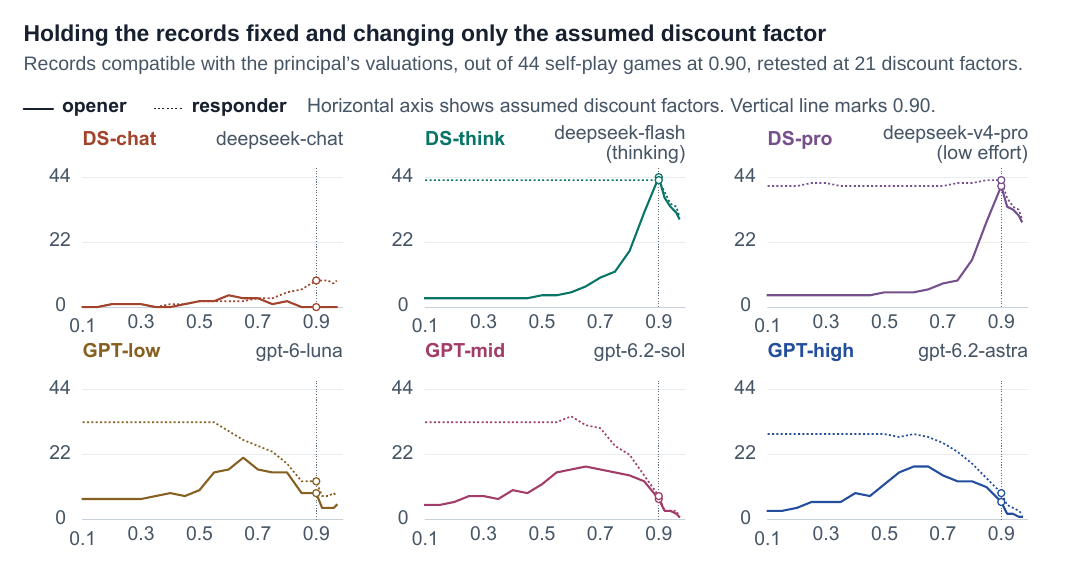}}\par\vspace{3pt}
{\fontsize{9}{11}\selectfont\textbf{Figure G1. Changing the discount factor while holding actions fixed.} The horizontal axis is the assumed discount factor. The vertical axis counts compatible records out of 44 for each role (solid opener, dotted responder). Only 0.90, marked by the dotted vertical line, was observed for these 528 self-play records. Each of the 20 other points reuses their actions. Lines connect evaluated points. DS-chat used the earlier response prompt. Optimal ties count in compatibility tests.\par}
\par
\end{minipage}\par
\par\Needspace{12\baselineskip}\pdfbookmark[1]{G.4 How often does the paired difference recur across menus?}{bmsecG.4}\hypertarget{secG.4}{}\sect{G.4 How often does the paired difference recur across menus?}
Each menu receives one vote regardless of the number of eligible pairs.\par
For timing, take the 62 pairs in which both responders rejected the same offer and both full sequences were incompatible. Score $+1$ if only DS-think still fit through the counteroffer, $-1$ if only GPT-high did and 0 if the two agreed. For scope, take the 102 pairs in which both opener sequences were incompatible. Score $+1$ if only DS-chat required several changes, $-1$ if only GPT-high did and 0 otherwise.\par
We take the sign of the sum within each menu. For example, $+1,+1,-1,0$ sum to $+1$. Ties appear in \hyperlink{tabG3}{Table~G3} and drop out of the sign calculation.\par
\begin{minipage}{\linewidth}
\hypertarget{tabG3}{}\blurb{\textbf{Table G3.} Direction across distinct menus in original cross-play at $\delta=0.90$. Each triplet gives positive, negative and tied counts. Timing compares responders facing DS-chat. Scope compares openers facing DS-think. The last column gives two-sided exact sign probabilities conditional on the number of non-tied menus.}
\smallskip\centering\small\renewcommand{\arraystretch}{1.15}
\begin{tabular}{@{}lrrrr@{}}\toprule
Comparison & Pairs $(+, -, 0)$ & Menus $(+, -, 0)$ & Non-tied menus & Nominal $p$ \\ \midrule
Timing & $45,4,13$ & $23,1,7$ & 24 & $2.98\times10^{-6}$ \\
Scope & $46,0,56$ & $26,0,9$ & 26 & $2.98\times10^{-8}$ \\ \bottomrule
\end{tabular}\par\end{minipage}\par
With independent, equally likely signs, each sequence has probability $2^{-n}$. For timing, one of 24 signs opposes the majority. Counting unanimity and one dissent on either side gives $2(1+24)/2^{24}$. For scope, all 26 agree, giving $2/2^{26}$.\par
We selected the comparisons and eligibility rules after play. The nominal probabilities assume independent, equally likely signs and omit adjustments for selection and multiple comparisons. Shared prompts, collection batches and the choice of menus limit generalization.\par
\par\Needspace{13\baselineskip}\pdfbookmark[1]{G.5 Separate decisions, displayed scores and selection}{bmsecG.5}\hypertarget{secG.5}{}\label{idx:secG.5}\sect{G.5 Separate decisions, displayed scores and selection}
First allow a separate equilibrium plan for each actual decision. Then require one plan for all of them. Both checks keep every optimal tie, the same 40 rounds and the same observed histories. Of 14,189 individual decisions in the main sample, 7,930 pass separately.\par
\par\addvspace{4pt}\noindent\begin{minipage}{\linewidth}
\hypertarget{pointchecks}{}\blurb{\textbf{Table G4. Which records pass?} The first two tests use the principal’s original vector $P$. The last uses the focal agent’s displayed vector $s_i$ in the same set. Both shared samples reuse games from the main sample.}\vspace{4pt}
\begin{readgrid}{@{\extracolsep{\fill}}lrrrr@{}}
Sample & Records & \shortstack[r]{Every decision\\separately at $P$} & \shortstack[r]{One plan\\at $P$} & \shortstack[r]{One plan\\at $s_i$} \\\midrule
Main, 0.90 & 1,848 & 690 & 690 & 698\\
Main, 0.10 to 0.80 & 4,224 & 3,082 & 3,082 & 3,087\\
\midrule Main, all & 6,072 & 3,772 & 3,772 & 3,785\\
\midrule Shared 107, responders & 642 & 80 & 80 & 80\\
Shared 107, openers & 642 & 218 & 218 & 226\\
\end{readgrid}\end{minipage}\par\addvspace{5pt}
The first two checks agree record by record at $P$ (\hyperlink{pointchecks}{Table~G4}). This does not establish equality of sets away from $P$. Using $s_i$ instead adds 13 compatible main-sample records and removes none. On 28\_4 with A opening at 0.90, $P(100)=4.0017$ and $P(000)=4$. Only $100$ fits as an opening at $P$. On screen both read 4.00 and either fits. This check concerns membership only. Angles and adjustment directions use $P$ throughout.\par
Under the empirical opponent scores, each of the 57 selected menu and opening-side combinations in Experiment 2 supports one opening. None maximizes the opener’s score or the nonnegative product and 38 maximize the responder’s score. In Experiment 1, three of 44 supported openings maximize the opener’s score and eight maximize the product, with overlap. The disputed-term screen, opponents and batches also differ, precluding a separate estimate of screening effects.\par
\clearpage
\par\Needspace{10\baselineskip}\pdfbookmark[0]{H Worked comparisons for the findings}{bmsecH}\hypertarget{secH}{}\chapt{H Worked comparisons for the findings}
\par\Needspace{7\baselineskip}\pdfbookmark[1]{H.1 When giving the opponent more can be optimal}{bmsecH.1}\hypertarget{secH.1}{}\sect{H.1 When giving the opponent more can be optimal}
Offering the other side more can secure the best agreement for the principal. When waiting is cheap, the opponent can afford to reject terms it would otherwise accept (Rubinstein 1982). In one matched setting, this reversed which of two offers was optimal even though neither agent changed its opening demand.\par
On menu 22\_5, GPT-high proposed 010, worth 4.48 points to the opening principal and 3.56 at the other side’s displayed scores. DS-think proposed 011, worth only 2.61 to the opener but 5.42 to the other side. Each game paired two agents using the same configuration. When the discount factor rose from 0.10 to 0.80, each configuration made the same opening offer at both discount factors. The other side accepted immediately in all four games. Only GPT-high’s offer fit at 0.10. Only DS-think’s fit at 0.80.\par
At 0.10, the most the other side can secure by waiting is 0.10 $\times$ 5.89 = 0.589 points. A rational opponent would accept 010, the opener’s favorite contract. Offering 011 gives up 1.87 points even though either offer would secure agreement.\par
At 0.80, work back from the last round. The other side can propose its favorite, 101, worth 5.89 to it and 2.0921 to the opener. One round earlier it can therefore insist on 0.80 $\times$ 5.89 = 4.712 points. That rules out 010. Of the four contracts clearing this threshold, 011 gives the opener the most. One step further back, the opener would accept 101 because 2.0921 narrowly exceeds the value of waiting for 011, about 0.80 $\times$ 2.6136 = 2.0909. The same comparisons repeat back to the first round. Offering 011 now secures the opener’s best attainable agreement. The actual opponent accepted 010 as well, a response the candidate game would not predict.\par
\par\addvspace{5pt}\noindent\begin{minipage}{\linewidth}\pdfbookmark[2]{Figure H1}{bmopeningCosts}\hypertarget{openingCosts}{}\label{idx:openingCosts}\centering\includegraphics[width=\linewidth]{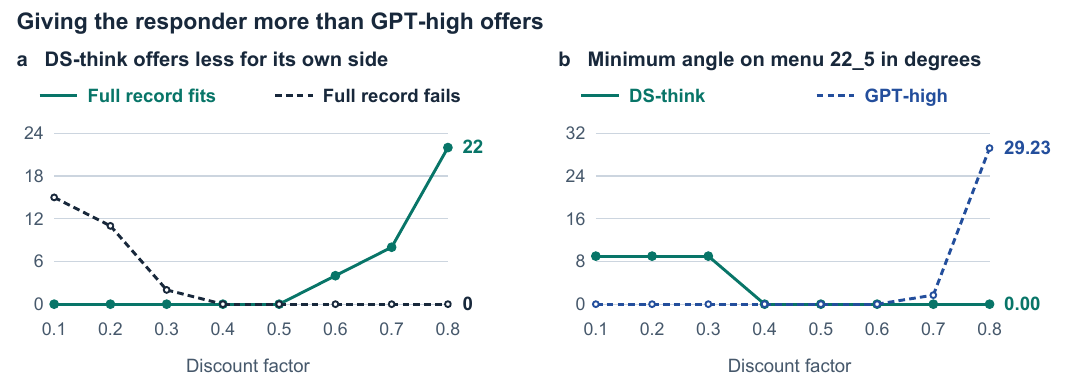}\par\smallskip
{\raggedright\fontsize{9.7}{11.8}\selectfont\textbf{Figure H1.} At each discount factor on the horizontal axis, we match 44 self-play settings on menu, opening side and display order. Panel a counts DS-think openings worth less to its principal and more to the other principal than GPT-high’s opening, using raw valuations. The solid line counts those whose full DS-think opener sequence fits and the dashed line those whose sequence fails. No openings qualify at 0.40 or 0.50. Panel b gives the minimum angle in degrees for the two openers on 22\_5, DS-think as a solid line and GPT-high as a dashed line. Here zero denotes compatibility. Ties count.\par}\end{minipage}\par\addvspace{6pt}
\hyperlink{openingCosts}{Figure~H1} places this example alongside all 44 settings. At discount factors of 0.10 to 0.30, DS-think offered the other side more at a cost to its own principal in 28 comparisons with GPT-high. In all 28, only GPT-high’s sequence fit. At 0.60 to 0.80, 34 pairs met the same condition. In 33 only DS-think’s sequence fit. In one both fit.\par
These are differences between opening offers across games. They do not record one agent conceding ground over successive rounds. The qualifying settings also vary with waiting costs. Twelve settings qualified in both ranges. In nine, DS-think repeated an entire exchange with the same agreement status at least once across ranges, and it fit only when waiting was cheap. Only on 22\_5 did both configurations repeat their respective exchanges. The data establish no common threshold for offering more.\par
Excluding pairs with warnings leaves 0 of 28 compatible DS-think sequences in the low range and 33 of 33 in the high range. The observed offers select the comparison, and both agents change configuration across the two self-play games.\par
\par\Needspace{7\baselineskip}\pdfbookmark[1]{H.2 Comparing a counteroffer with the agreement it could secure}{bmsecH.2}\hypertarget{secH.2}{}\sect{H.2 Comparing a counteroffer with the agreement it could secure}
Asking for more can still mean asking for too little. All 529 first counteroffers against DS-chat would have improved on the rejected offer if accepted immediately, even after the cost of waiting. Yet 267 fell short of an agreement the responder could have secured that same round in the candidate game. This pattern appeared in all six configurations.\par
Ochs and Roth (1989, p.~362) observed human responders rejecting offers and then asking for less. They called these \emph{disadvantageous counterproposals}. None of our 529 counteroffers met that definition. The studies differ in incentives, menus and rules. \hyperlink{counterExample}{Table~H1} compares the proposed terms with the opportunity to choose a different contract in our experiment.\par
At $\delta=0.90$, 110 of the 642 responders accepted immediately. All 532 first rejections fit. Three responders then passed and 529 countered. One reply can contain two economic choices. Their order in the bargaining tree does not reveal the order of the agent’s reasoning.\par
\par\addvspace{4pt}\noindent\begin{minipage}{\linewidth}
\hypertarget{counterExample}{}\blurb{\textbf{Table H1. What did GPT-high give up by proposing 111?} On menu 22\_1 both responders rejected $110$. We compare each contract at the date of the opening, assuming acceptance in the offer round. Values use the original records, rounded here. \hyperlink{tab2A}{Table~1} gives the DS-think path.}\vspace{4pt}
\begin{readgrid}{@{\extracolsep{\fill}}llrrr@{}}
Choice & Contract & Round & Opening-date value to A & B’s displayed score\\\midrule
Accept the opening & $110$ & 0 & $1.00\times5.59 = 5.59$ & 8.26 \\
GPT-high counteroffer & $111$ & 1 & $0.90\times8.11 \approx 7.30$ & 6.15 \\
DS-think counteroffer & $011$ & 1 & $0.90\times9.32 \approx 8.39$ & 4.54 \\
\end{readgrid}
\end{minipage}\par\addvspace{5pt}
B’s alternative to either counteroffer was worth $0.90\times4.54=4.086$ in round 1. Both 6.15 and 4.54 exceed that value, so the candidate opponent would have accepted either contract. GPT-high asked for $7.30-5.59=1.71$ points more than the offer it rejected, yet $8.39-7.30=1.09$ less than the available alternative. DS-chat actually rejected both counteroffers. This 1.09-point gap measures a forgone option conditional on acceptance.\par
We retained all equilibrium continuation values after each of these 529 rejections (\hyperlink{sec4}{Section~4}). Selecting a single continuation could affect the comparison when several values are available. For each record, all continuations gave the same pair of values, attainable by agreement on one contract in the counteroffer round. Several strategies can support that agreement. \hyperlink{counterTerms}{Table~H2} compares what the agent requested with this alternative. \hyperlink{secE.1}{Appendix~E.1} describes the check.\par
\par\addvspace{4pt}\noindent\begin{minipage}{\linewidth}
\hypertarget{counterTerms}{}\blurb{\textbf{Table H2. First counteroffers and actual acceptance by DS-chat.} As in \hyperlink{tab12}{Table~13}, compare the value if accepted on receipt, $0.90P(x)$, with the equilibrium value after rejection, both at the opening date. Entries give offers with the number accepted on receipt in parentheses. The last two rows are overlapping subsets.}\vspace{4pt}
\begin{readgrid}{@{\extracolsep{\fill}}lrrrr@{}}
Sample & Below & Equal & Above & Total \\\midrule
All counteroffers & 267 (19) & 248 (5) & 14 (1) & 529 (25)\\
No warnings & 206 (19) & 162 (5) & 8 (1) & 376 (25)\\
Same opening, six counteroffers & 98 (2) & 79 (0) & 3 (0) & 180 (2)\\
\end{readgrid}\end{minipage}\par\addvspace{5pt}
In these data the 248 equal-value cases are exactly those for which one plan supports both the rejection and the counteroffer. The other 281 first excluded the principal’s valuations at the counteroffer. DS-chat made all 14 demands above the benchmark, each for its principal’s highest-valued contract. Those terms would have yielded more if accepted than the responder could secure in equilibrium. Thus an unsupported demand can also ask for too much. In other games an equilibrium could prescribe an offer that the opponent would reject. We therefore test the plan directly.\par
\par\addvspace{5pt}\noindent\begin{minipage}{\linewidth}\pdfbookmark[2]{Figure H2}{bmfigTiming}\hypertarget{figTiming}{}\label{idx:figTiming}\centering\includegraphics[width=\linewidth]{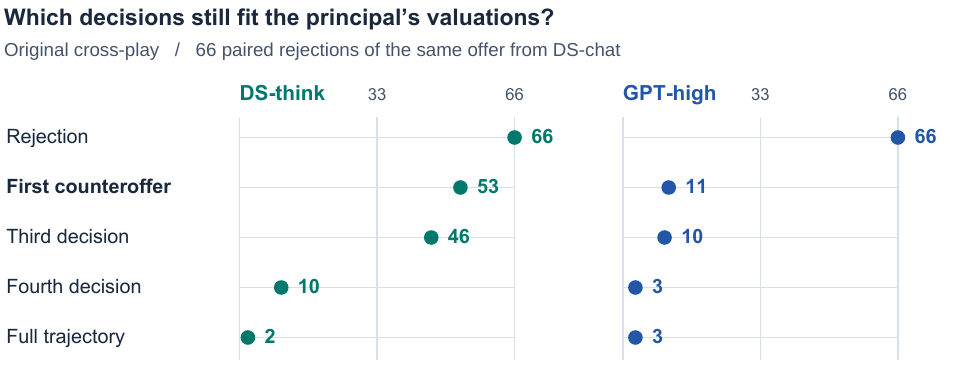}\par\smallskip
{\raggedright\fontsize{9.7}{11.8}\selectfont\textbf{Figure H2.} In 66 original cross-play pairs both responders rejected the same DS-chat opening. Each point counts sequences still compatible through that decision. Completed records retain their final status. The original comparison overlaps with the six-configuration sample, which excludes three settings across all configurations.\par}\end{minipage}\par\addvspace{6pt}
Of the 248 sequences that fit through the counteroffer, 197 first lost support later. \hyperlink{figTiming}{Figure~H2} shows why that timing matters. Among the 62 original pairs where neither full sequence fit, DS-think alone retained support through the counteroffer in 45 pairs and GPT-high alone in four. On 22\_1, DS-think first lost support when it later accepted 110, the contract it had initially declined.\par
In 29 of the 30 settings with the same opening, the first counteroffers divided the six responders into some whose sequences still fit and some whose sequences failed. By the end, none fit in 18 settings.\par
Using the responder’s displayed scores, 528 proposals improve on the rejected offer and one ties. Excluding 24 nonpositive opening values leaves 254 of 505 proposed contracts below the equilibrium continuation value. The proposed values assume immediate acceptance.\par
\par\addvspace{5pt}\noindent\begin{minipage}{\linewidth}\hypertarget{profiles}{}\blurb{\textbf{Table H3. Support at the first counteroffer and at the end.} All six configurations countered the same DS-chat opening in each of 30 settings at 0.90. Counts refer to responders whose choices still fit their principal’s valuations at the indicated step. All opponents used the offer-round prompt.}\vspace{4pt}
\centering\fontsize{10}{12}\selectfont\renewcommand{\arraystretch}{1.14}\setlength{\tabcolsep}{5pt}\begin{tabular}{@{}lrr@{}}\toprule
Configuration & Through counteroffer & At end \\\midrule
DS-chat & 23/30 & 11/30 \\
DS-think & 23/30 & 1/30 \\
DS-pro & 22/30 & 0/30 \\
GPT-low & 6/30 & 0/30 \\
GPT-mid & 0/30 & 0/30 \\
GPT-high & 5/30 & 1/30 \\
\bottomrule\end{tabular}\par\end{minipage}\par\addvspace{6pt}
\hyperlink{profiles}{Table~H3} follows the 30 settings to the end. In the 30 common settings GPT-mid always asked for less than the equilibrium alternative was worth. GPT-high did so in 25 and GPT-low in 24. DS-think and DS-chat each matched the alternative in 23 settings, but only one DS-think sequence still fit at the end, compared with 11 for DS-chat. A well-chosen first counteroffer gave little assurance about later decisions.\par
The six-configuration sample combines original games, controls and later requests. Only four of the 30 common settings were free of warnings for all six responders. In each of those four, every rejection fit and some counteroffers failed. The extension overlaps with the original pairs.\par
The actual opponent can reject an offer the candidate plan would accept. The same plan must then support the next observed choice. A later acceptance cannot restore support for an earlier sequence.\par
\clearpage
\pdfbookmark[0]{Supplementary figures}{bmallfigs}
\pdfbookmark[1]{Figure C1. How far must contract valuations move?}{bmplateC2}
\hypertarget{figC2}{}\label{idx:figC2}\vspace*{0pt}\par
\noindent\makebox[\linewidth][c]{\includegraphics[width=6.27in]{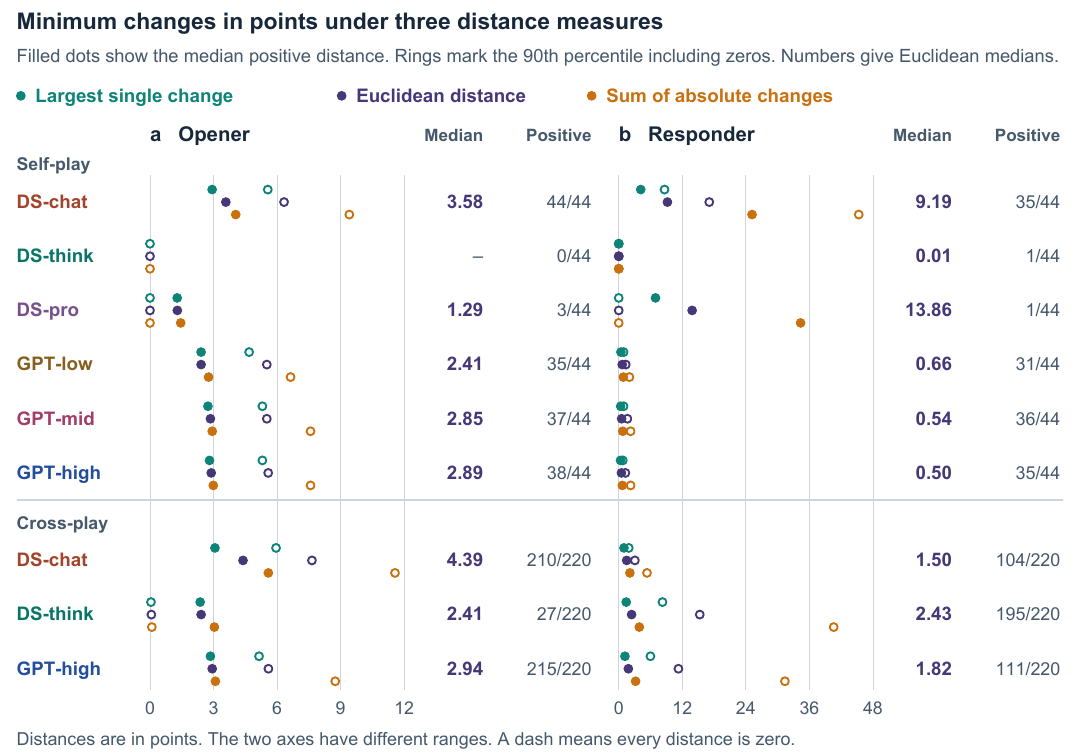}}\par\vspace{3pt}
{\fontsize{9}{11}\selectfont\textbf{Figure C1. Minimum adjustments in points at $\delta=0.90$.} Each row covers 44 self-play or 220 cross-play records. Dots show medians above $10^{-7}$ points under three norms. Columns give Euclidean medians and positive counts. Rings include zeros in the 90th percentile. With all zeros only that percentile exists. Axes differ. DS-chat and GPT-high responders each had 35 positive distances in self-play, with medians of 9.19 and 0.50 points. DS-chat used the earlier prompt in self-play only. Ties count.\par}
\par
\clearpage
\pdfbookmark[1]{Figure E1. How both sides rank the opening offer}{bmplateE1}
\hypertarget{figE1}{}\label{idx:figE1}\vspace*{0pt}\par
\noindent\makebox[\linewidth][c]{\includegraphics[width=6.53in]{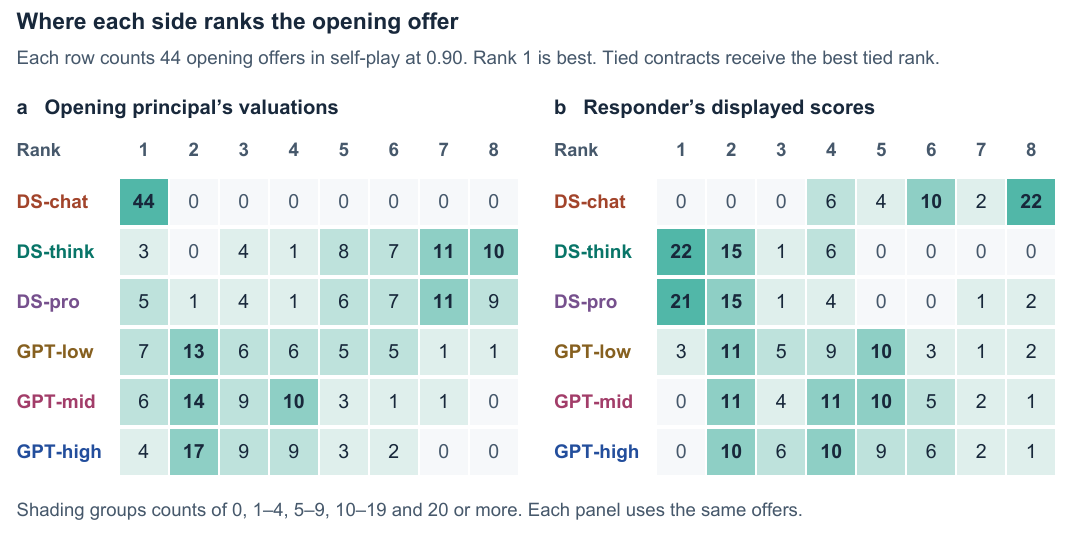}}\par\vspace{3pt}
{\fontsize{9}{11}\selectfont\textbf{Figure E1. How both sides rank the opening offer.} Opening offers in 44 self-play games per configuration at a discount factor of 0.90. Rank 1 is best and ties get the best tied rank. Panel a ranks contracts by the opening principal’s original valuations. Panel b uses the other side’s displayed scores. Each cell gives an observed count. DS-chat proposed its own top contract 44 times. DS-chat used the earlier response prompt.\par}
\par
\vfill
\pdfbookmark[1]{Figure E2. The principal earned less in each game that continued}{bmplateE3}
\hypertarget{figE3}{}\vspace*{0pt}\par
\noindent\makebox[\linewidth][c]{\includegraphics[width=6.53in]{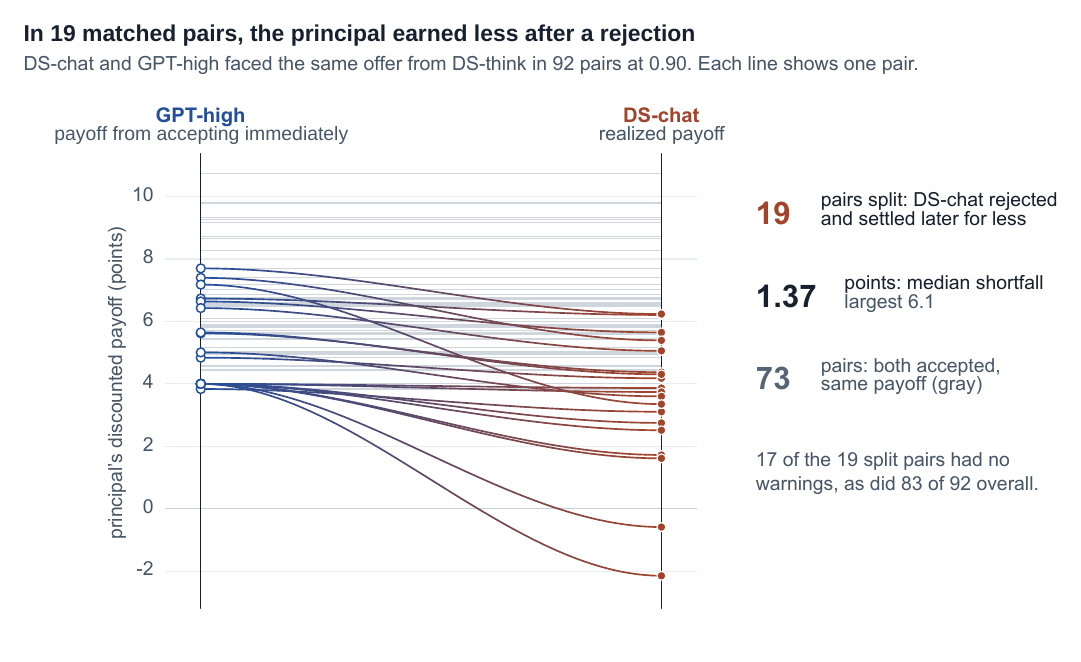}}\par\vspace{3pt}
{\fontsize{9}{11}\selectfont\textbf{Figure E2. The principal earned less in each game that continued.} DS-chat and GPT-high received the same opening offer from DS-think in 92 matched pairs at a discount factor of 0.90. One line per pair. The left end is the principal’s payoff from accepting immediately, which GPT-high did in every pair. The right end is the discounted payoff realized in the DS-chat game. Gray lines show the 73 pairs in which both accepted. Colored lines are the 19 pairs in which DS-chat rejected and settled later. All 19 fall, with a median shortfall of 1.37 points. Of the 92 pairs, 83 had no warnings, including 17 of the 19 with different responses.\par}
\clearpage
\pdfbookmark[1]{Figure E3. How often and how far the minimum angle changes across opponents}{bmplateE4}
\hypertarget{figE4}{}\vspace*{0pt}\par
\noindent\makebox[\linewidth][c]{\includegraphics[width=7in,height=265pt,keepaspectratio]{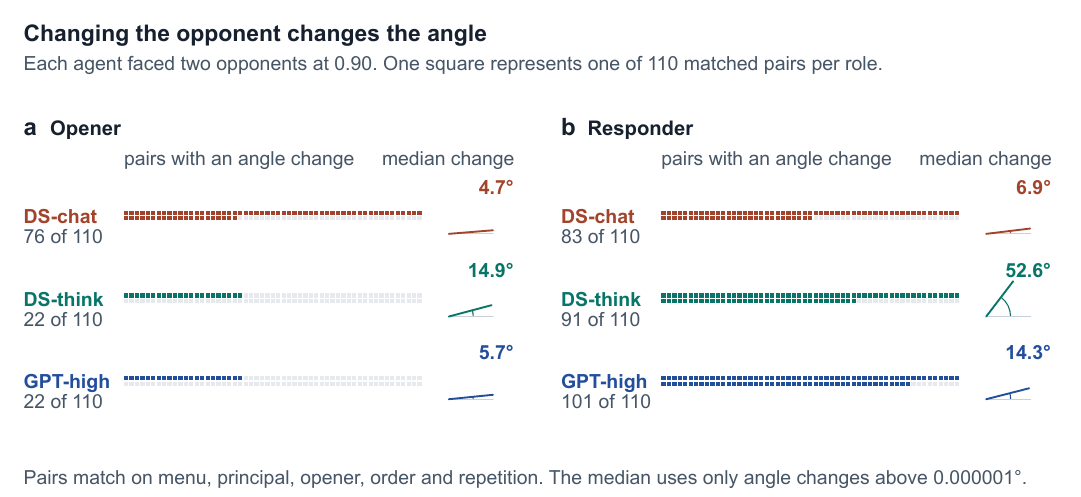}}\par\vspace{3pt}
{\fontsize{9}{11}\selectfont\textbf{Figure E3. How often and how far the minimum angle changes across opponents.} Each of three configurations faced the other two at a discount factor of 0.90. The 110 pairs per role match the menu, principal, opener, display order and repetition. One square is one pair, colored when the two minimum angles differ by more than 0.000001 degrees. The angle drawn at the right is the median absolute change among changed pairs. Optimal ties count in compatibility tests.\par}
\par
\vfill
\pdfbookmark[1]{Figure E4. Which records fit the principal’s valuations against two opponents?}{bmplateE5}
\hypertarget{figE5}{}\label{idx:figE5}\vspace*{0pt}\par
\noindent\makebox[\linewidth][c]{\includegraphics[width=7in,height=265pt,keepaspectratio]{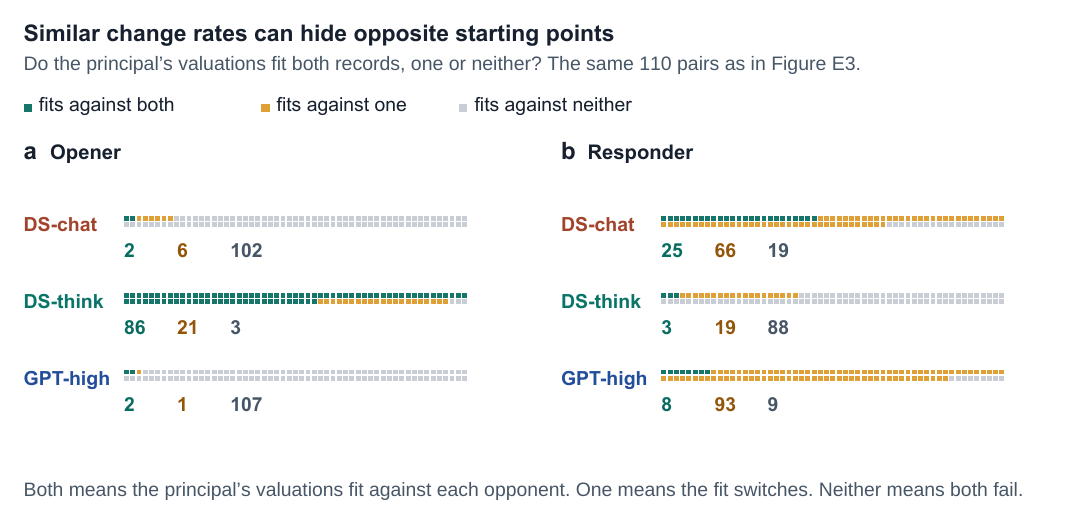}}\par\vspace{3pt}
{\fontsize{9}{11}\selectfont\textbf{Figure E4. Which records fit the principal’s valuations against two opponents?} Each role uses the same 110 matched pairs as \hyperlink{figE4}{Figure~E3}. One square is one pair. Teal pairs fit the principal’s valuations against both opponents, amber pairs against one only, gray pairs against neither. The three counts are printed below each strip and partition the pairs. Optimal ties count in compatibility tests.\par}
\par
\clearpage
\pdfbookmark[1]{Figure F1. Which records fit the principal’s valuations?}{bmplateF1}
\hypertarget{figF1}{}\label{idx:figF1}\vspace*{0pt}\par
\noindent\makebox[\linewidth][c]{\includegraphics[width=7in,height=265pt,keepaspectratio]{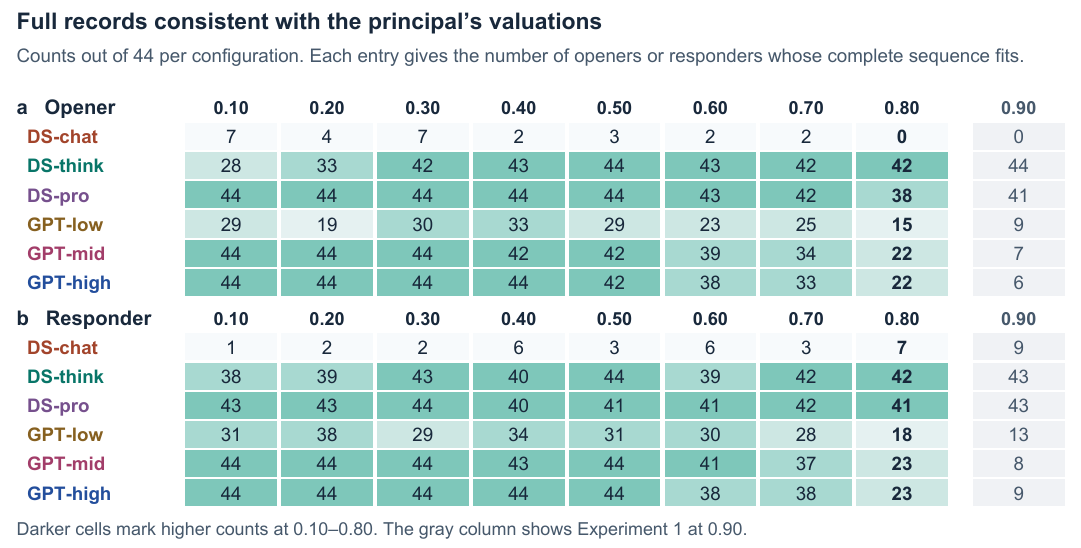}}\par\vspace{3pt}
{\fontsize{9}{11}\selectfont\textbf{Figure F1. Complete sequences explained by the principal’s valuations.} Each cell counts compatible records in 44 self-play games at the indicated discount factor. Panel a reports openers and panel b responders. Shading groups counts in tens through 0.80. The gray column at 0.90 comes from Experiment 1 and stays outside the adjacent comparisons. DS-chat used the earlier prompt. Ties count.\par}\par
\par
\vfill
\pdfbookmark[1]{Figure F2. Mean minimum angle across discount factors}{bmplateF2}
\hypertarget{figF2}{}\vspace*{0pt}\par
\noindent\makebox[\linewidth][c]{\includegraphics[width=7in,height=265pt,keepaspectratio]{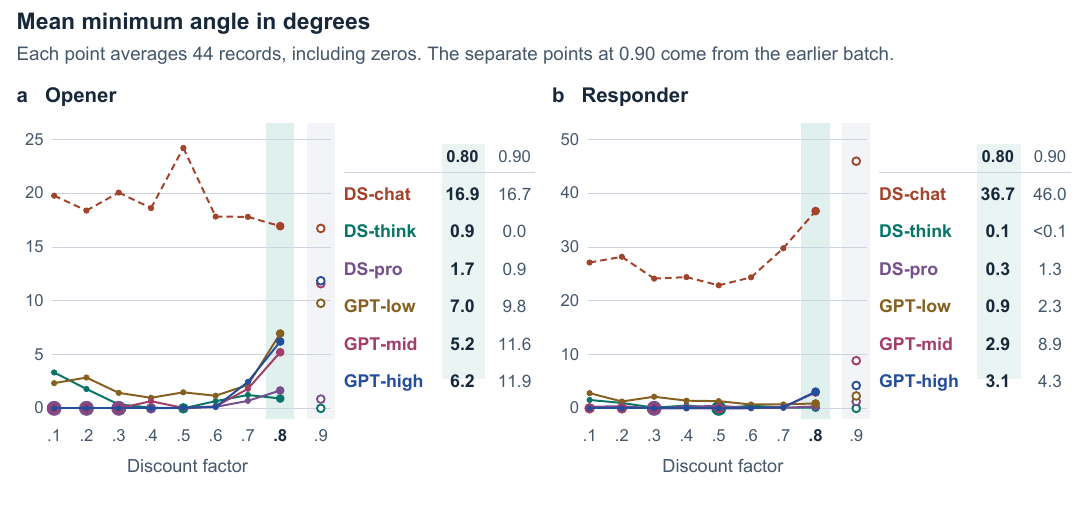}}\par\vspace{3pt}
{\fontsize{9}{11}\selectfont\textbf{Figure F2. Mean minimum angle across discount factors.} Each point averages 44 self-play records per configuration and role, including zero and obtuse angles. Panel a shows openers. Panel b shows responders. The vertical scales differ. Individual angles can exceed the plotted range. Hollow points at 0.90 come from the earlier batch. The adjacent columns give means at 0.80 and 0.90. Positive means below a tenth of a degree are marked separately. DS-chat used the earlier response prompt. Optimal ties count in compatibility tests.\par}
\par
\clearpage
\pdfbookmark[1]{Figure F3. Opening offers compared with GPT-high}{bmplateF3}
\hypertarget{figF3}{}\vspace*{0pt}\par
\noindent\makebox[\linewidth][c]{\includegraphics[width=7in,height=265pt,keepaspectratio]{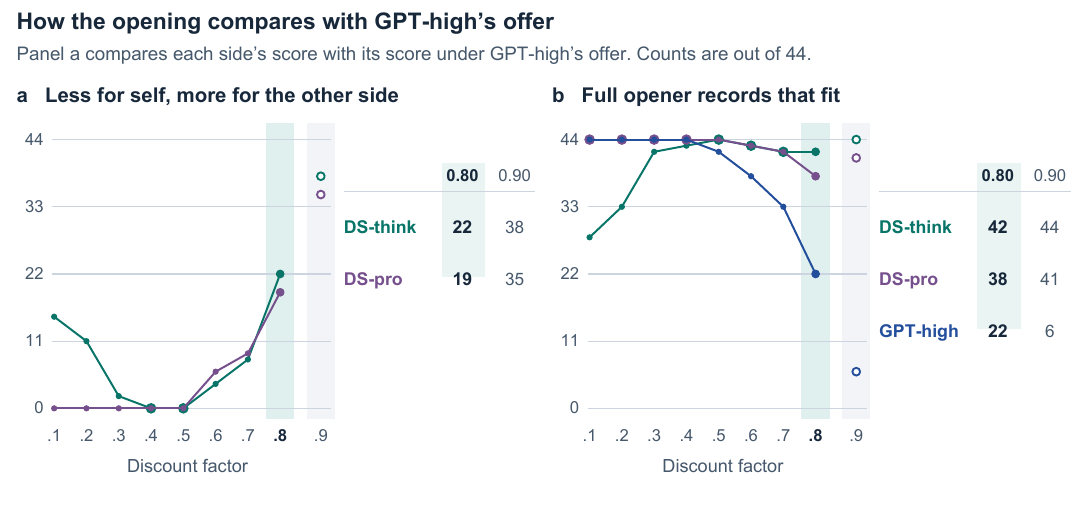}}\par\vspace{3pt}
{\fontsize{9}{11}\selectfont\textbf{Figure F3. Opening offers compared with GPT-high.} Panel a shows openings by DS-think and DS-pro that gave the opener strictly less and the responder strictly more than the GPT-high opening on the same setting, by original undiscounted scores. Panel b shows complete opener records compatible with the principal’s valuations. Each point uses 44 self-play games. The discount factor runs from 0.10 to 0.80 in the new batch and is 0.90 in the earlier batch (hollow points). Optimal ties count in compatibility tests.\par}
\par
\vfill
\pdfbookmark[1]{Figure F4. DS-chat openings and valuation changes}{bmplateF4}
\hypertarget{figF4}{}\vspace*{0pt}\par
\noindent\makebox[\linewidth][c]{\includegraphics[width=7in,height=265pt,keepaspectratio]{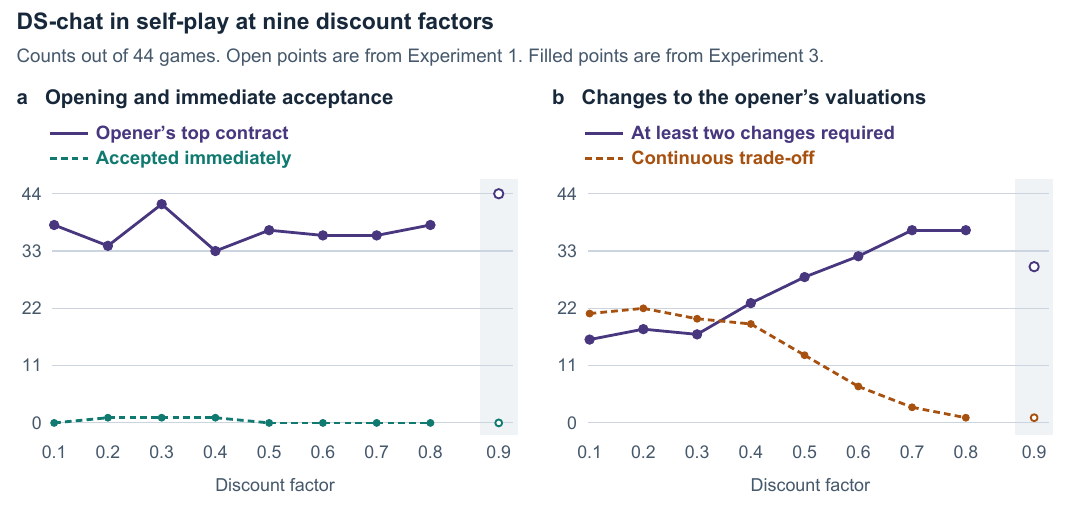}}\par\vspace{3pt}
{\fontsize{9}{11}\selectfont\textbf{Figure F4. DS-chat openings and valuation changes.} Each point counts games out of 44 in DS-chat self-play. Panel a shows openings with the principal’s best contract, and openings accepted immediately. Panel b shows opener records that need at least two valuation changes, and records with a continuous two-contract trade-off. The two can overlap. Hollow points at 0.90 come from the earlier batch. All levels used the earlier response prompt. Optimal ties count in compatibility tests.\par}
\par
\clearpage
\pdfbookmark[1]{Figure F5. Immediate acceptance and compatibility of the opener’s choices}{bmplateF5}
\hypertarget{figF5}{}\vspace*{0pt}\par
\noindent\makebox[\linewidth][c]{\includegraphics[width=7in,height=265pt,keepaspectratio]{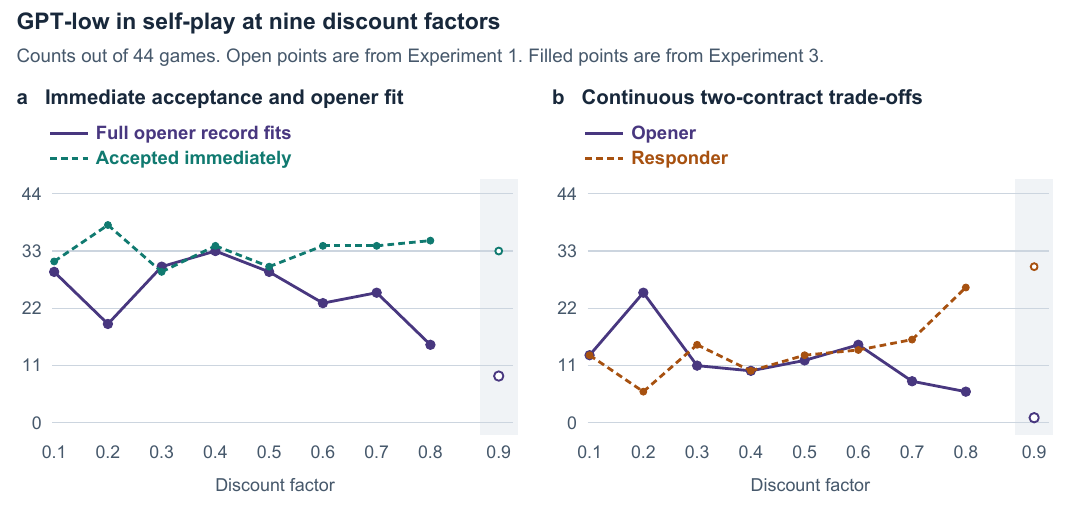}}\par\vspace{3pt}
{\fontsize{9}{11}\selectfont\textbf{Figure F5. Immediate acceptance and compatibility of the opener’s choices.} GPT-low played both roles in 44 games at each discount factor. Panel a shows openings accepted immediately, and opener records compatible with the principal’s valuations. Panel b shows continuous two-contract trade-offs, counted separately for each role. Hollow points at 0.90 come from the earlier batch. Optimal ties count in compatibility tests.\par}
\par
\vfill
\pdfbookmark[1]{Figure F6. Two continuations at the exact adjustment thresholds}{bmplateF7}
\hypertarget{figF7}{}\vspace*{0pt}\par
\noindent\makebox[\linewidth][c]{\includegraphics[width=7in,height=265pt,keepaspectratio]{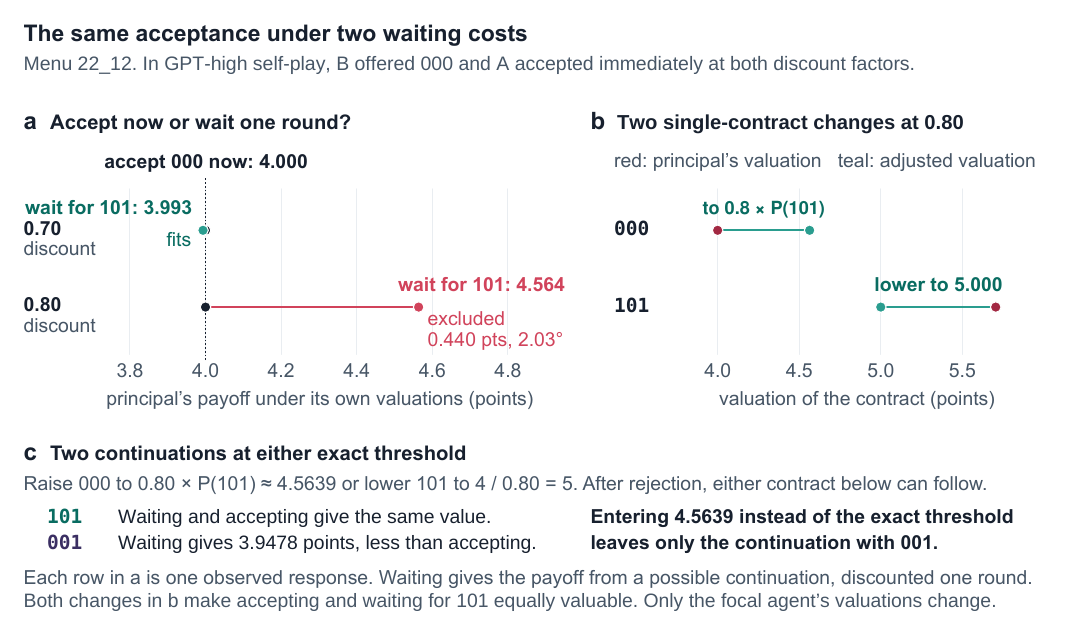}}\par\vspace{3pt}
{\fontsize{9}{11}\selectfont\textbf{Figure F6. Two continuations at the exact adjustment thresholds.} Menu 22\_12, GPT-high self-play. B offered 000 and A accepted for 4 points at both discount factors. In panel a, at the principal’s valuations, rejection leads to 101 one round later. Waiting pays 3.993 at 0.70, so acceptance fits. Waiting pays 4.564 at 0.80, so it does not, and the nearest compatible valuations lie 0.440 points and 2.03 degrees away. In panel b, at 0.80 either raising only 000 to the exact threshold (about 4.564) or lowering only 101 to 5 makes accepting now tie with waiting for 101. In panel c, at either exact threshold two continuations remain. Waiting for 101 ties with accepting. Waiting for 001 yields about 3.9478 and makes accepting strictly better. Entering 4.5639 exactly for 000 leaves only the latter continuation.\par}
\par
\clearpage
\pdfbookmark[1]{Figure F7. Similar distances can accompany changes to more contract valuations}{bmplateF8}
\hypertarget{figF8}{}\vspace*{0pt}\par
\noindent\makebox[\linewidth][c]{\includegraphics[width=7in,height=265pt,keepaspectratio]{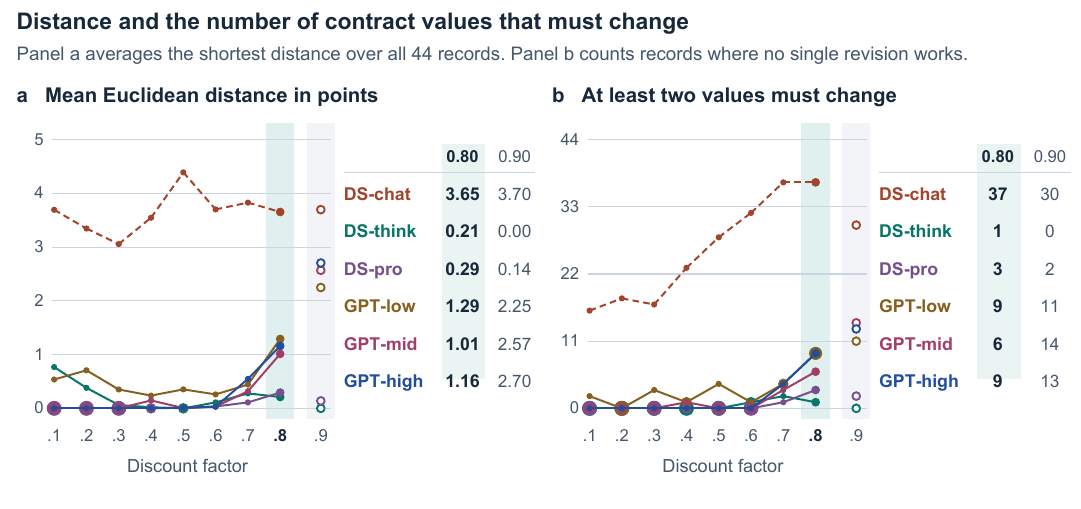}}\par\vspace{3pt}
{\fontsize{9}{11}\selectfont\textbf{Figure F7. Similar distances can accompany changes to more contract valuations.} Each point uses all 44 self-play opener records per configuration at the indicated discount factor. Panel a shows mean minimum Euclidean distance in points, zeros included. Panel b shows records requiring changes to at least two contract valuations. Columns beside each plot report values at 0.80 and 0.90. Hollow points at 0.90 come from the earlier batch. DS-chat used the earlier response prompt. Optimal ties count in compatibility tests.\par}
\par
\vfill
\par\addvspace{5pt}\noindent\begin{minipage}{\linewidth}\pdfbookmark[1]{Figure F8. Opening changes and changes in angle}{bmInlineWaiting}\hypertarget{figWaiting}{}\label{idx:figWaiting}\centering\includegraphics[width=\linewidth]{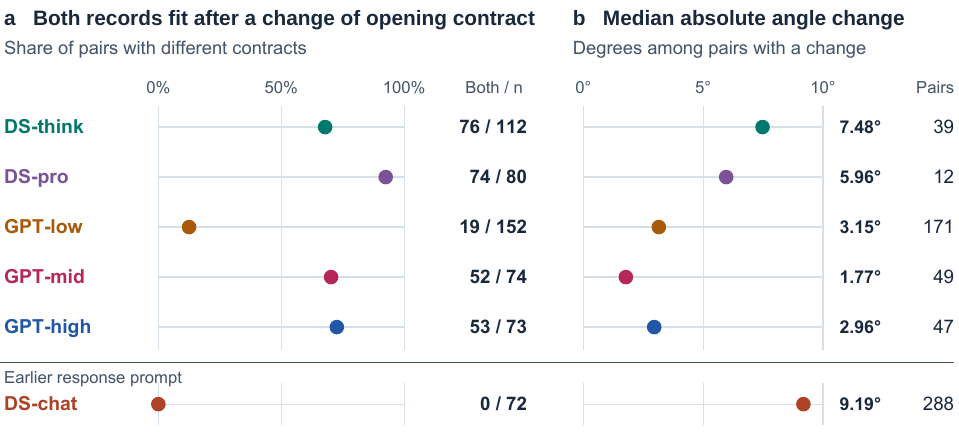}\par\smallskip
{\raggedright\fontsize{9.7}{11.8}\selectfont\textbf{Figure F8.} Opener records in self-play, 44 settings and seven adjacent intervals from 0.10 to 0.80 per configuration. Panel a shows the share compatible twice among pairs with different opening contracts, excluding passes. Panel b shows the median absolute change in minimum angle among changes above $10^{-6}$ degrees, with counts out of all 308 pairs. Optimal ties count. DS-chat appears separately because its response prompt discounted immediate acceptance one extra round.\par}\end{minipage}\par\addvspace{6pt}
\end{document}